\documentclass[fleqn,10pt]{SelfArx} 

\definecolor{color1}{RGB}{0,0,90} 
\definecolor{color2}{RGB}{0,20,20} 

\usepackage{hyperref} 
\hypersetup{hidelinks,colorlinks,breaklinks=true,urlcolor=color2,citecolor=color1,linkcolor=color1,bookmarksopen=false,pdftitle={Title},pdfauthor={Author},urlcolor=blue}

\usepackage{graphicx}
\usepackage[square]{natbib}
\usepackage{amsmath}
\usepackage{multirow}
\usepackage{subcaption}
\usepackage{pdflscape}
\usepackage[final]{pdfpages}

\usepackage{graphicx}
\usepackage{natbib}
\usepackage{amsmath}
\usepackage{amsfonts}
\usepackage{multirow}
\usepackage{array}
\usepackage{tikz}
\usetikzlibrary{calc,3d}
\newsavebox{\geobox}
\newcommand{\fitbox}{\ifdim\wd\geobox>\linewidth\resizebox{\linewidth}{!}{\usebox{\geobox}}\else\usebox{\geobox}\fi}

\DeclareMathOperator{\atan}{atan}

\usepackage{mathtools,amssymb,lipsum}

\usepackage{cuted}
\usepackage{boondox-calo}

\usepackage{calligra}

\DeclareMathAlphabet{\mathcalligra}{T1}{calligra}{m}{n} \DeclareFontShape{T1}{calligra}{m}{n}{<->s*[2.2]callig15}{}

\newcommand{\n}[1]{\mathrm{#1}}

\JournalInfo{~} 
\Archive{~} 

\PaperTitle{Review of analytical magnetic field demagnetization tensors and factors for various geometries} 

\Authors{Rasmus Bjørk} 
\affiliation{\textit{Department of Energy Conversion and Storage, Technical University of Denmark - DTU, DK-2800 Kgs. Lyngby, Denmark}} 
\affiliation{*\textbf{Corresponding author}: rabj@dtu.dk} 

\newcommand{\keywordname}{Keywords} 

\Abstract{In this review we collect the known analytical magnetic field expressions, formulated through the demagnetization tensor, for various geometries with a uniform magnetization. We also review demagnetization factors for these geometries. We present the demagnetization tensor for the 2D geometries of the circle, ellipse and rectangle, and the 3D geometries of the sphere, spheroid, ellipse, tetrahedron, polyhedron, rectangular prism, cylinder, elliptic cylinder, cylindrical tile, circular piece, ring, torus, cone, hemisphere and spherical cap. We also consider averaged demagnetization tensor between two bodies. All analytical expressions are validated numerically. }

\begin{document}

\flushbottom 

\maketitle 


\thispagestyle{empty} 

\section{Introduction}
Magnetic fields are fundamental in nature. Additionally, they are used in a large variety of both scientific and technological applications such as permanent magnet motors and generators, magnetic gears and bearings and nuclear magnetic resonance (NMR) and magnetic resonance imaging (MRI) systems. 

The magnetic field generated by a permanent magnet or a current is often calculated using a finite element method (FEM) approach, which is limited in precision and speed by the fineness of the finite element mesh. However, for objects with a uniform magnetization, such as a permanent magnet, the magnetic field can often be calculated analytically, with the field depending only on the magnetization and the shape of the geometric object.

In this review we collect the known analytical magnetic field expressions for various geometries with a uniform magnetization, such as circles, rectangles, prisms, spheres, ellipsoids, cylinders, polyhedron and various segments of these. We also review volumetric field averages, known the demagnetization factors, for these geometries.

\subsection{Magnetostatics}
We consider an object where there are no free currents, as is the case for permanent magnets. This means that the magnetic field, $\mathbf{H}$, is irrotational. We consider a single uniformly magnetized body with volume $V$ and surface $\delta S$. In the whole space, the magnetic field from this body can be expressed as the gradient of a scalar field, termed the magnetic scalar potential, $\phi$, as
\begin{equation}
\mathbf{H} = -\nabla\phi~.\label{Eq.scalar_potential}
\end{equation}

To express the magnetic scalar potential as a function of the magnetization, $\mathbf{M}$, which is what generates the field, we employ the relation between the magnetic field, $\mathbf{H}$, the magnetic flux density, $\mathbf{B}$, and the magnetization, $\mathbf{M}$, which is
\begin{equation}
\mathbf{B} = \mu_0(\mathbf{H}+\mathbf{M})\label{Eq.constitutive}
\end{equation}
where $\mu_0$ is the vacuum permeability.

Inserting this relation in Eq. \eqref{Eq.scalar_potential}, taking the divergence and using Gauss's law for magnetism, $\nabla\cdot\mathbf{B}=0$, we obtain the Poisson equation for the magnetic scalar potential
\begin{equation}
-\nabla\cdot(\mu_0\nabla\phi)=-\nabla\cdot(\mu_0\mathbf{M})~.\label{Eq.Poisson}
\end{equation}

Noting that the magnetization is assumed to be nonzero only within the body, the above equation must satisfy the following condition on the surface $\delta S$ of the body,
\begin{equation}
\mathbf{n}\cdot[-\nabla\phi]_{\delta S}=\mathbf{n}\cdot\mathbf{M}~.\label{Eq.Poisson_boundary}
\end{equation}
Here the outward normal on the surface $\delta S$ is denoted by $\mathbf{n}$ and $[-\nabla\phi]_{\delta S}$ is the jump of the vector field $\mathbf{H}=-\nabla\phi$ across $\delta S$. Comparing to electrostatics one can identify the volume and surface \emph{equivalent magnetic charge} densities $\rho_M=-\nabla\cdot\mathbf{M}$ and $\sigma=\mathbf{n}\cdot\mathbf{M}$, respectively.

We here consider a body with homogeneous magnetization throughout, i.e. $\mathbf{M}$ is constant in $V$. This means that $\rho_M=0$ and the magnetic scalar potential is produced only by the surface charge density $\sigma=\mathbf{n}\cdot\mathbf{M}$. The solution to Poisson's equation is then given by \cite{Jackson}
\begin{equation}
\phi(\mathbf{r})=\frac{1}{4\pi}\oint_{\delta S}\frac{\mathbf{n}(\mathbf{r}')\cdot\mathbf{M}}{|\mathbf{r}-\mathbf{r}'|}\,dS'~.\label{Eq.potential_integral}
\end{equation}
We note that the above equation has two sets of coordinates. The coordinates marked with a $'$ are the coordinates of the surface that creates the magnetic field, whereas the non-marked coordinates are those of the point at which the field is evaluated. Once the magnetic scalar potential has been determined, the magnetic field can be determined from Eq. \eqref{Eq.scalar_potential}. In the above integral we take the constant of integration to be zero, corresponding to a gauge of zero, equivalent to $\phi\xrightarrow[\mathbf{r} \to \infty]{} 0$.

As the magnetization is constant across the surface, and thus does not depend on $\mathbf{r}'$, it can be moved outside the integral in Eq. \eqref{Eq.potential_integral} and we get
\begin{equation}
\phi(\mathbf{r})=\frac{1}{4\pi}\oint_{\delta S}\frac{\mathbf{n}(\mathbf{r}')}{|\mathbf{r}-\mathbf{r}'|}\,dS'\cdot\mathbf{M}~,\label{Eq.potential_integral_vector}
\end{equation}
where it is understood that the integral is of each component of the normal vector. As was noted by Bj{\o}rk and by James et al. \cite{Bjoerk_2025,James_2026}, this is the magnetic scalar potential in vector notation, which can be reformulated as
\begin{equation}
\phi(\mathbf{r})=\boldsymbol{\Psi}(\mathbf{r})\cdot\mathbf{M}~,
\label{Eq.demag_vector}
\end{equation}
where the demagnetization vector $\boldsymbol{\Psi}(\mathbf{r})$ was introduced. This contains all the geometric information necessary for calculating the magnetic scalar potential and subsequently the magnetic field.

The magnetic field is obtained as the negative gradient of Eq. \eqref{Eq.potential_integral_vector}. As the gradient operator and the integration are with respect to different sets of coordinates, the order of these is interchangeable, and as the magnetization is constant it can be moved outside the integral. The magnetic field at a point in space, $\mathbf{r}=(x,y,z)$, is thus given by the product of the demagnetization tensor and the magnetization of the body as
\begin{equation}
\begin{aligned}
\mathbf{H}(\mathbf{r}) &= -\mathbb{N}(\mathbf{r})\mathbf{M}\\
N_{ij}(\mathbf{r}) &= \frac{\partial\Psi_j}{\partial r_i}=\frac{1}{4\pi}\oint_{\delta S}n_j(\mathbf{r}')\frac{\partial}{\partial r_i}\frac{1}{|\mathbf{r}-\mathbf{r}'|}\,dS'
\end{aligned}
\label{Eq.pointwise_demag_tensor}
\end{equation}
where $r_i$ is the $i$-th coordinate of the field point, $i=x,y,z$, and $n_j$ is the $j$-th component of $\mathbf{n}(\mathbf{r}')$, i.e. the demagnetization tensor is the derivative of the elements of the demagnetization vector. We remark that Eq. \eqref{Eq.pointwise_demag_tensor} gives the field both inside and outside the body. Here $\mathbb{N}$ is the point demagnetization tensor \cite{Moskowitz_1966}, which is a symmetric $3\times3$ tensor with elements that depend on the location of the point at which the field is evaluated, but also on the geometry of the body generating the field. Its trace is $1$ for field points inside the body and $0$ outside \cite{Moskowitz_1966}.

If a magnetic field is applied to a sample, this is added to the field of Eq. \eqref{Eq.pointwise_demag_tensor} as
\begin{equation}
\mathbf{H}(\mathbf{r}) = \mathbf{H}_0 -\mathbb{N}(\mathbf{r})\mathbf{M}
\end{equation}
where $\mathbf{H}_0$ is the magnetic field applied to the sample and is assumed uniform over space.

Because the point demagnetization tensor depends only on the geometry of the source and the relative location of the field evaluation point, it can be analytically computed for a range of different geometrical objects, as detailed in this review.  

It is also of significant interest to determine the average magnetic field across a volume, $\langle\mathbf{H}(\mathbf{r})\rangle_V$. The volume average of Eq. \eqref{Eq.pointwise_demag_tensor} is given by 
\begin{equation}
\langle\mathbf{H}(\mathbf{r})\rangle_V = -\mathbb{N}_V \mathbf{M} 
\end{equation}
where the tensor is found as
\begin{eqnarray}
    \mathbb{N}_V=\frac{1}{V}\int_V\mathbb{N}dV
    \label{Eq.average_demag_tensor}
\end{eqnarray}
In the case where the average is performed over the body which itself generates the field, i.e. a magnetic sample investigated, the volume average of the demagnetization tensor is denoted by $\mathbb{N}_V=\mathbb{D}$ and is termed the magnetometric demagnetizing tensor. When the average is instead taken over a second body that receives the field of the first, $\mathbb{N}_V$ divided by the volume of the first body is termed the magnetometric tensor field \cite{Beleggia_2005b}. 

Finally, the ballistic or fluxmetric demagnetization factor is a quantity that is often used in magnetometry, defined as the ratio of the average demagnetizing field to the average magnetization over the mid-plane cross section $S$ of the sample perpendicular to the magnetization \cite{Chen_1991,Moskowitz_1966},
\begin{equation}
N_f = -\frac{1}{M^2 S}\int_S\mathbf{H}\cdot\mathbf{M}\,dS~.
\label{Eq.fluxmetric}
\end{equation}
Unlike the magnetometric factors, the fluxmetric factors are not the elements of a properly defined tensor \cite{Moskowitz_1966}, but they are the quantities measured with a coil wound around the middle of a sample. 

The structure of this review is as follows. We consider each geometrical object, for which the point demagnetization tensor is known, individually, starting with 2D geometric objects followed by 3D geometric objects. For each geometric object we report the known expressions for the point demagnetization tensor and the demagnetization vector, followed by subsections giving the magnetometric and fluxmetric demagnetization factors and finally subsections discussing the magnetic field generated by an object with a susceptibility, i.e. a linear magnetization, if these are known. After all geometric objects have been reported, special objects such as the Halbach cylinder are discussed, as well as demagnetization factors of periodic systems etc. However, before looking at the individual geometries we first review some general aspects of demagnetization tensors.

\subsection{Notation and special functions}
\label{Sec.Notation}
Many of the expressions reviewed below contain elliptic integrals. We use the parameter convention of Abramowitz and Stegun \cite{Abramowitz_1964}, which is also that of most numerical libraries, e.g. those of MATLAB and Mathematica, and write the complete elliptic integrals of the first, second and third kind as
\begin{eqnarray}
K(m) &=& \int_0^{\pi/2}\frac{d\theta}{\sqrt{1-m\sin^2\theta}} \nonumber\\
E(m) &=& \int_0^{\pi/2}\sqrt{1-m\sin^2\theta}\,d\theta \nonumber\\
\Pi(n|m) &=& \int_0^{\pi/2}\frac{d\theta}{(1-n\sin^2\theta)\sqrt{1-m\sin^2\theta}}
\label{Eq.elliptic_complete}
\end{eqnarray}
and the incomplete integrals with the amplitude $\varphi$ as first argument,
\begin{eqnarray}
F(\varphi|m) &=& \int_0^{\varphi}\frac{d\theta}{\sqrt{1-m\sin^2\theta}} \nonumber\\
E(\varphi|m) &=& \int_0^{\varphi}\sqrt{1-m\sin^2\theta}\,d\theta \nonumber\\
\Pi(\varphi;n|m) &=& \int_0^{\varphi}\frac{d\theta}{(1-n\sin^2\theta)\sqrt{1-m\sin^2\theta}}
\label{Eq.elliptic_incomplete}
\end{eqnarray}
so that $K(m)=F(\pi/2|m)$, with the complementary parameter denoted $m'=1-m$. Expressions quoted from references have been converted to the above notation.

\subsection{Properties of the demagnetization tensor}
\label{Sec.Properties}
The magnetic field of a uniformly magnetized body is the gradient of the scalar potential of the magnetic surface charge $\sigma=\mathbf{M}\cdot\mathbf{n}$, and the components of the point demagnetization tensor is therefore also given by the surface integral \cite{Schloemann_1962}
\begin{equation}
\begin{aligned}
N_{ij}(\mathbf{r}) &= \frac{1}{4\pi}\oint_{\delta S}\frac{(r_i'-r_i)\,n_j(\mathbf{r}')}{|\mathbf{r}'-\mathbf{r}|^3}\,dS'\\
&= -\frac{1}{4\pi}\frac{\partial^2}{\partial r_i\partial r_j}\int_V\frac{dV'}{|\mathbf{r}-\mathbf{r}'|}
\end{aligned}
\label{Eq.N_surface_integral}
\end{equation}
where $\mathbf{r}$ is the field point with Cartesian components $r_i$, $\mathbf{r}'$ is the source point on the surface $\delta S$ with components $r_i'$, $\mathbf{n}(\mathbf{r}')$ is the outward normal at the source point, and the second form, which follows from the divergence theorem, shows that the tensor is, apart from the factor $-1/4\pi$, the Hessian of the Newtonian potential of the uniformly charged body \cite{Moskowitz_1966,Soliverez_1981}. The following properties of the point demagnetization tensor were established by Schl\"omann \cite{Schloemann_1962} and by Moskowitz and Della Torre \cite{Moskowitz_1966}.
\begin{itemize}
\item The tensor is symmetric, $N_{ij}=N_{ji}$, at every point, as is evident from the Hessian form of Eq. \eqref{Eq.N_surface_integral}.
\item Its trace is unity inside the body and zero outside. This sum rule, first proven by Schl\"omann \cite{Schloemann_1962}, follows from the fact that the trace of Eq. \eqref{Eq.N_surface_integral} is $1/4\pi$ times the solid angle subtended by the surface \cite{Moskowitz_1966}. It is also valid for bodies with any number of holes, and it allows one of the diagonal elements to be obtained from the other two.
\item The magnetometric tensor $\mathbb{D}$ inherits the symmetry and the unit trace, $D_x+D_y+D_z=1$. In addition its diagonal elements are non-negative, since \cite{Moskowitz_1966,Brown_1962}
\begin{equation}
D_{kk} = \frac{1}{VM^2}\int_\n{all\,space}H^2\,dV\geq0
\end{equation}
where $\mathbf{H}$ is the field for a magnetization along $k$, and which follows from $\int\mathbf{H}\cdot\mathbf{B}\,dV=0$ over all space. We remark that Eqs. 29 and 30 of Moskowitz and Della Torre \cite{Moskowitz_1966} are printed without the factor $1/V$, and Eq. 5 of the same reference, the fluxmetric factor of Eq. \eqref{Eq.fluxmetric}, without the factor $1/S$. 
\item For a body of arbitrary shape five independent elements of $\mathbb{D}$ must be known, as the sixth follows from the trace rule. The tensor can be diagonalized, and the eigenvalues $\lambda_1+\lambda_2+\lambda_3=1$ are the magnetometric demagnetization factors of the Brown--Morrish equivalent ellipsoid \cite{Brown_1957,Morrish_1965,Moskowitz_1966}, i.e. the ellipsoid with the same volume and the same demagnetizing energy for all magnetization directions \cite{Beleggia_2006b}. Its axis ratios $b/a$ and $c/a$ are those for which the ellipsoid factors of Sec. \ref{Sec.Ellipsoid} equal the three eigenvalues, and its size then follows from the volume $V=4\pi abc/3$. A consequence noted by Moskowitz and Della Torre \cite{Moskowitz_1966} is that a uniformly magnetized Stoner--Wohlfarth particle of any shape has only two stable magnetization states in the nondegenerate case, i.e. if the smallest eigenvalue is single. If the two smallest eigenvalues are equal the particle has an easy plane, and it has no shape anisotropy only if $\mathbb{D}=\mathbb{I}/3$.
\item The averaged tensor $\mathbb{N}_V$ between two different bodies, Eq. \eqref{Eq.average_demag_tensor}, is symmetric and depends on the shapes of the two bodies and on their relative displacement $\mathbf{q}$, with $\mathbb{N}_V(\mathbf{q})=\mathbb{N}_V(-\mathbf{q})$ when both bodies are centrosymmetric. Multiplied by the receiving volume it is reciprocal under an exchange of the two bodies, $V_2\mathbb{N}_V^{(1\rightarrow2)}=V_1\mathbb{N}_V^{(2\rightarrow1)}$. Since the trace of the point tensor is the shape function of the generating body, the trace of $\mathbb{N}_V$ is the fraction of the receiving volume that overlaps with the generating body, i.e. unity for the self term and zero for non-overlapping bodies.
\item As long as the magnetization is uniform within an object in question, the point demagnetization tensor of a hollow geometry is simply that of the full geometry minus that of the hollow.

\end{itemize}

\subsection{Symmetry}
\label{Sec.Symmetry}
Moskowitz and Della Torre \cite{Moskowitz_1966} transformed the magnetometric tensor under the rotations that leave the body invariant and proved two theorems that fix its form for symmetric bodies. Note that these symmetry theorems concern the magnetometric tensor $\mathbb{D}$, i.e. the tensor averaged over the volume of the body itself, whereas the point tensor $\mathbb{N}(\mathbf{r})$ is in general not diagonal, except at points of special symmetry such as the symmetry axis.
\begin{enumerate}
\item If a body has an $n$-fold rotational symmetry axis with $n\geq3$, then the tensor is isotropic in the plane perpendicular to that axis, $D_{xx}=D_{yy}$ and $D_{xy}=0$. If $n\geq2$, there is no coupling between the axial and the transverse directions, $D_{xz}=D_{yz}=0$.
\item If a body has $n\geq3$ rotational symmetry about more than one axis, the tensor is fully isotropic, $\mathbb{D}=\mathbb{I}/3$, and the body has no shape anisotropy.
\end{enumerate}
The first theorem applies to all prisms with regular polygonal cross section, to the cylinder and to regular pyramids and cones, for which the tensor is $\mathrm{diag}(D_1,D_1,D_2)$ with $D_2=1-2D_1$, so that a single factor characterizes the body. Rectangular and elliptic prisms, with $n=2$, have a diagonal tensor with three different factors, with the principal axes along the three edge directions, as shown directly by Rhodes and Rowlands \cite{Rhodes_1954} for the rectangular block. The second theorem applies to the cube, the regular tetrahedron and all other Platonic and Archimedean solids, so that these have the same demagnetizing energy as the sphere, $\mathbb{D}=\mathbb{I}/3$ \cite{Rhodes_1954,Beleggia_2003}. Sakurai et al. \cite{Sakurai_2007} extended this analysis to all 32 crystallographic point groups using Neumann's principle. Bodies with a single $n\geq3$ axis can also be magnetostatically isotropic for one particular aspect ratio, where $D_1=D_2=1/3$. This is e.g. the case for the cylinder with a length to diameter ratio of $0.9065$, as discussed subsequently. 

\subsection{The Fourier space approach}
\label{Sec.Fourier}
An alternative to the surface integral of Eq. \eqref{Eq.N_surface_integral} is the Fourier space formulation introduced by Beleggia and De Graef \cite{Beleggia_2003}, which is particularly useful for bodies with curved surfaces. Here, the body is described by its shape function, $\Theta(\mathbf{r})$, equal to unity inside and zero outside, whose Fourier transform is the shape amplitude
\begin{equation}
\mathcal{D}(\mathbf{k}) = \int_V e^{-i\mathbf{k}\cdot\mathbf{r}}\,d^3r
\label{Eq.shape_amplitude}
\end{equation}
with $\mathcal{D}(0)=V$. Since the Poisson equation for the scalar potential becomes algebraic in Fourier space, the demagnetization tensor field has the remarkably simple Fourier representation \cite{Beleggia_2003}
\begin{equation}
\begin{aligned}
N_{ij}(\mathbf{k}) &= \mathcal{D}(\mathbf{k})\frac{k_ik_j}{k^2}\\
N_{ij}(\mathbf{r}) &= \frac{1}{8\pi^3}\int\mathcal{D}(\mathbf{k})\frac{k_ik_j}{k^2}e^{i\mathbf{k}\cdot\mathbf{r}}\,d^3k
\end{aligned}
\label{Eq.N_fourier}
\end{equation}
from which the trace rule follows immediately, since $\sum_ik_i^2/k^2=1$ and the inverse transform of $\mathcal{D}(\mathbf{k})$ is the shape function. For a magnetization $\mathbf{M}=M_0\hat{\mathbf{m}}$ the scalar potential and the field are 
\begin{eqnarray}
\phi(\mathbf{k})&=&-iM_0\mathcal{D}(\mathbf{k})(\hat{\mathbf{m}}\cdot\mathbf{k})/k^2\nonumber \\
\mathbf{H}(\mathbf{k})&=&-M_0\mathcal{D}(\mathbf{k})(\hat{\mathbf{m}}\cdot\mathbf{k})\mathbf{k}/k^2
\end{eqnarray}
in the convention of Eq. \eqref{Eq.shape_amplitude} \cite{Durhuus_2025}. The magnetostatic self-energy and the magnetometric tensor are obtained without inverting the transform, as \cite{Beleggia_2003}
\begin{eqnarray}
E_\n{m} &=& \frac{\mu_0M_0^2}{16\pi^3}\int\frac{|\mathcal{D}(\mathbf{k})|^2}{k^2}(\hat{\mathbf{m}}\cdot\mathbf{k})^2\,d^3k \nonumber\\
D_{ij} &=& \frac{1}{8\pi^3V}\int\frac{|\mathcal{D}(\mathbf{k})|^2}{k^2}k_ik_j\,d^3k
\label{Eq.D_fourier}
\end{eqnarray}
where the integrals extend over all of reciprocal space with $d^3k=dk_xdk_ydk_z$ and $8\pi^3=(2\pi)^3$ is the normalization of the inverse transform, so that the demagnetization factors of any body with a known shape amplitude reduce to a single integral of its squared modulus. The shape amplitude is known in closed form for the sphere, $\mathcal{D}=4\pi R^2j_1(kR)/k$, the ellipsoid, $\mathcal{D}=4\pi abc\,j_1(\kappa)/\kappa$ with $\kappa=\sqrt{a^2k_x^2+b^2k_y^2+c^2k_z^2}$, the rectangular prism, $\mathcal{D}=V\,\mathrm{sinc}(ak_x)\mathrm{sinc}(bk_y)\mathrm{sinc}(ck_z)$ with $\mathrm{sinc}\,x=\sin x/x$, the cylinder, $\mathcal{D}=2V\,\mathrm{sinc}(Lk_z)J_1(k_\perp R)/(k_\perp R)$, as well as for the ring, any polyhedron, hemisphere, spherical sector, truncated paraboloid and spherically capped cone, where the last four are given as series \cite{Beleggia_2003,Tandon_2004,Beleggia_2006,Phatak_2011,Durhuus_2025}. 
The real space tensor can then be obtained by a numerical inverse fast Fourier transform.

The same formalism gives the average tensor between two different bodies, Eq. \eqref{Eq.average_demag_tensor} \cite{Beleggia_2005b}. For a generating body with shape amplitude $\mathcal{D}_1$ and a receiving body with shape amplitude $\mathcal{D}_2$ and volume $V_2$, whose centres are displaced by the vector $\mathbf{q}$ in real space, it is
\begin{equation}
N_{V,ij}(\mathbf{q}) = \frac{1}{8\pi^3V_2}\int\mathcal{D}_1(\mathbf{k})\mathcal{D}_2^*(\mathbf{k})\frac{k_ik_j}{k^2}e^{i\mathbf{k}\cdot\mathbf{q}}\,d^3k
\label{Eq.NV_fourier}
\end{equation}
where the complex conjugate arises because the average over the receiving body is a correlation rather than a convolution, $\int_{V_2}e^{i\mathbf{k}\cdot\mathbf{r}}\,d^3r=\mathcal{D}_2^*(\mathbf{k})$, and the interaction energy of the two uniformly magnetized bodies is $E=\mu_0V_2\,\mathbf{M}_1\cdot\mathbb{N}_V(\mathbf{q})\cdot\mathbf{M}_2$, a generalized dipole--dipole interaction. 

\subsection{Simple estimates of the demagnetization factors}
\label{Sec.Estimates}
Several of the exact expressions reviewed below involve elliptic integrals or sums, and simple estimates are useful when preparing an experiment. Bahl \cite{Bahl_2021} proposed estimating the magnetometric demagnetization factor along a given direction as the projected area of the body perpendicular to that direction divided by the sum of the projected areas in the three Cartesian directions.

For a rectangular prism with sides $2a$, $2b$ and $2c$, an ellipsoid with semi-axes $j$, $k$ and $l$, and a cylinder with radius $r$ and length $d$ these are
\begin{eqnarray}
D_a^\n{prism} &=& \frac{bc}{ab+bc+ca}\nonumber\\
D_l^\n{ellipsoid} &=& \frac{jk}{jk+kl+lj}\nonumber\\
D_\n{axial}^\n{cylinder} &=& \frac{\pi r^2}{\pi r^2+4rd}\nonumber\\
D_\n{transverse}^\n{cylinder} &=& \frac{2rd}{\pi r^2+4rd}
\label{Eq.projection}
\end{eqnarray}
with the remaining factors given by permutation. These estimates reproduce the limits of infinite plates and rods and give $1/3$ for the cube and the sphere, and a comparison with finite element calculations for one thousand prisms and ellipsoids and 86 cylinders showed that the estimates deviate from the computed factors by up to about $0.02$ for prisms, $0.04$ for ellipsoids and $0.03$ for cylinders, where the deviations are differences in the value of the factor itself rather than relative errors \cite{Bahl_2021}. The same estimate for the square rod and a similar one for the cylinder were given earlier by Sato and Ishii \cite{Sato_1989}. 

\section{2D geometries}
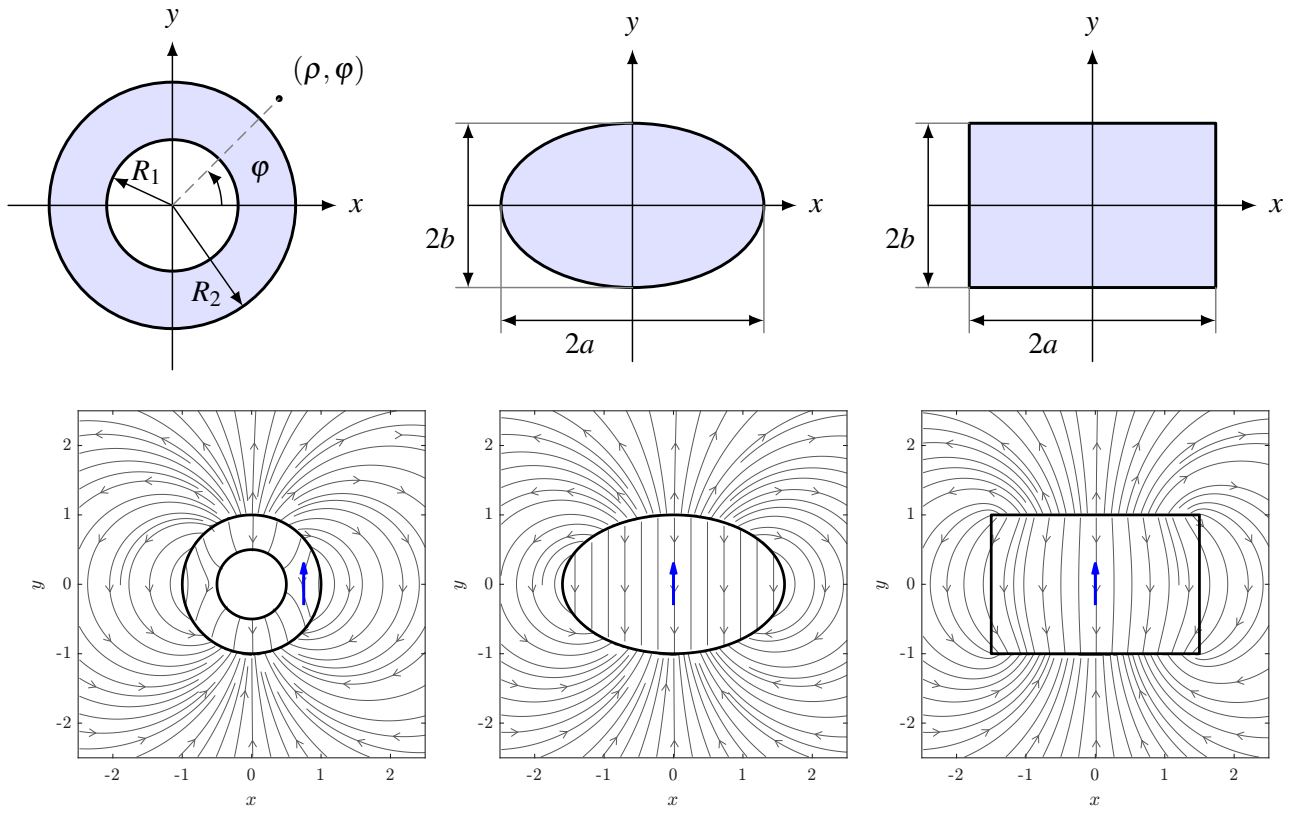
\begin{figure}[!ht]
\centering
\begin{lrbox}{\geobox}
\begin{tikzpicture}[>=latex,scale=0.78,font=\footnotesize,line cap=round,line join=round]
\fill[blue!12,even odd rule] (0,0) circle (1.5) (0,0) circle (0.8);
\draw[thick] (0,0) circle (1.5);
\draw[thick] (0,0) circle (0.8);
\draw[->] (-2.0,0) -- (2.0,0) node[right] {$x$};
\draw[->] (0,-2.0) -- (0,2.0) node[above] {$y$};
\draw[->] (0,0) -- (155:0.8) node[pos=0.42,above=-1pt] {$R_1$};
\draw[->] (0,0) -- (-55:1.5) node[pos=0.74,below left=-3pt] {$R_2$};
\fill (1.3,1.3) circle (1.2pt) node[above right] {$(\rho,\varphi)$};
\draw[densely dashed,gray] (0,0) -- (1.3,1.3);
\draw[->] (0.6,0) arc (0:45:0.6);
\node at (21:1.14) {$\varphi$};
\begin{scope}[xshift=5.6cm]
\filldraw[thick,fill=blue!12] (0,0) ellipse (1.6 and 1.0);
\draw[->] (-2.0,0) -- (2.0,0) node[right] {$x$};
\draw[->] (0,-1.9) -- (0,1.9) node[above] {$y$};
\draw[gray] (-1.6,0) -- (-1.6,-1.55) (1.6,0) -- (1.6,-1.55);
\draw[<->] (-1.6,-1.4) -- (1.6,-1.4) node[pos=0.3,below] {$2a$};
\draw[gray] (0,-1.0) -- (-2.15,-1.0) (0,1.0) -- (-2.15,1.0);
\draw[<->] (-2.0,-1.0) -- (-2.0,1.0) node[pos=0.3,left] {$2b$};
\end{scope}
\begin{scope}[xshift=11.2cm]
\filldraw[thick,fill=blue!12] (-1.5,-1.0) rectangle (1.5,1.0);
\draw[->] (-2.0,0) -- (2.0,0) node[right] {$x$};
\draw[->] (0,-1.9) -- (0,1.9) node[above] {$y$};
\draw[gray] (-1.5,-1.0) -- (-1.5,-1.55) (1.5,-1.0) -- (1.5,-1.55);
\draw[<->] (-1.5,-1.4) -- (1.5,-1.4) node[pos=0.3,below] {$2a$};
\draw[gray] (-1.5,-1.0) -- (-2.15,-1.0) (-1.5,1.0) -- (-2.15,1.0);
\draw[<->] (-2.0,-1.0) -- (-2.0,1.0) node[pos=0.3,left] {$2b$};
\end{scope}
\end{tikzpicture}
\end{lrbox}\fitbox\\[6pt]
\hspace*{\fill}\includegraphics[width=0.31\linewidth]{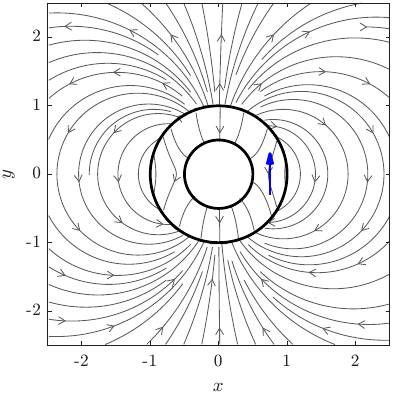}\hspace*{\fill}\includegraphics[width=0.31\linewidth]{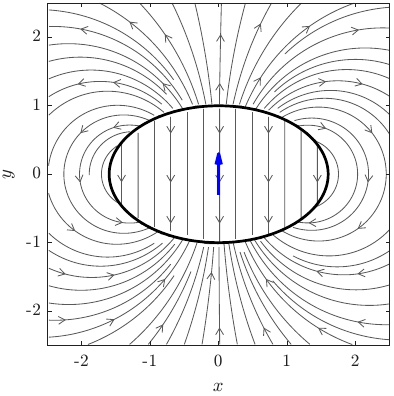}\hspace*{\fill}\includegraphics[width=0.31\linewidth]{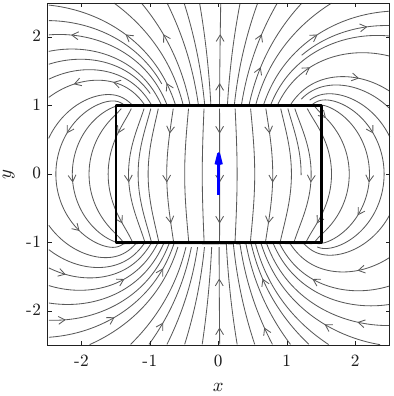}\hspace*{\fill}
\caption{Top, cross sections of the two-dimensional geometries. Left, the circular cylinder of radius $R_2$ and the hollow cylinder with inner radius $R_1$, with the polar coordinates $(\rho,\varphi)$ of the observation point. Middle, the elliptic cylinder with axes $2a$ and $2b$. Right, the rectangular bar with sides $2a$ and $2b$. The magnetization may point in any direction in the plane. Bottom, field lines of $\mathbf{H}$ for a magnetization along $y$, indicated by the arrow, for the hollow cylinder with $R_1/R_2=1/2$, the elliptic cylinder with $a/b=8/5$ and the rectangle with $a/b=3/2$, computed from Eqs. \eqref{Eq.2D_hollow_tensor}, \eqref{Eq.2D_ellipse}, \eqref{Eq.2D_ellipse_real} and \eqref{Eq.2D_rectangle_tensor}. The field vanishes in the bore of the hollow cylinder and is uniform inside the elliptic cylinder.}
\label{Fig.2D}
\end{figure}

In the following we consider geometries in 2D for which the demagnetization tensor is analytically known in real space. These geometries correspond to geometries that have an infinite length and are the circle, i.e. infinitely long cylinder, ellipse, i.e. infinitely long elliptic cylinder, and rectangle, i.e. infinitely long prism. These are shown in Fig. \ref{Fig.2D}. For all these geometries a magnetization along the axis produces no magnetic charges and no field, so that the whole third column of the demagnetization tensor vanishes, $N_{xz}=N_{yz}=N_{zz}=0$, and by the symmetry so does the third row, $N_{zx}=N_{zy}=0$, i.e. a magnetization in the plane produces no axial field either.

\subsection{Circle i.e. infinitely long cylinder}
\label{Sec.2D_circle}
Consider an infinitely long circular cylinder of radius $R$ with its axis along $z$, described in the cylindrical coordinates $(\rho,\varphi)$, i.e. a circle. For a transverse magnetization, $\mathbf{M}=M\hat{\mathbf{x}}$, the surface charge $\sigma=M\cos\varphi$ on the circle produces the classical two-dimensional dipole field \cite{Caciagli_2018,PratCamps_2012}
i.e. a uniform field $\mathbf{H}=-\mathbf{M}/2$ inside the circle, which holds for any transverse magnetization. This means that the demagnetization tensor is
\begin{eqnarray}
\mathbb{N}_\n{inside} &=& \left[ \begin{array}{ccc}
1/2 & 0 & 0 \\
0 & 1/2 & 0 \\
0 & 0 & 0
\end{array} \right]\nonumber\\
\mathbb{N}_\n{outside} &=& -\dfrac{R^2}{2\rho^4}\left[\begin{array}{ccc}x^2-y^2 & 2xy & 0\\ 2xy & y^2-x^2 & 0\\ 0&0&0\end{array}\right]
\label{Eq.2D_cylinder_tensor}
\end{eqnarray}
The corresponding demagnetization vector of Eq. \eqref{Eq.demag_vector} is
\begin{eqnarray}
\boldsymbol{\Psi}_\n{inside} &=& \frac{1}{2}\left[\begin{array}{c} x\\ y\\ 0\end{array}\right]\nonumber\\
\boldsymbol{\Psi}_\n{outside} &=&\frac{R^2}{2\rho^2}\left[\begin{array}{c} x\\ y\\ 0\end{array}\right]
\label{Eq.2D_cylinder_potential}
\end{eqnarray}
i.e. the potential of a two-dimensional dipole, or line dipole, of moment $\pi R^2\mathbf{M}$ per unit length outside the circle. The two-dimensional Halbach cylinder, in which the magnetization rotates with the azimuthal angle, is treated in Sec. \ref{Sec.Halbach}.

Consider next a uniformly magnetized hollow cylinder, i.e. an infinitely long ring with inner radius $R_1$ and outer radius $R_2$. We call the area $\rho<R_1$ the bore, the area $R_1<\rho<R_2$ the ring and $\rho>R_2$ the outside. The tensor is the difference of the tensors of Eq. \eqref{Eq.2D_cylinder_tensor} for two solid cylinders with radii $R_2$ and $R_1$,

\begin{eqnarray}
\mathbb{N}_\n{bore} &=& 0 \nonumber\\
\mathbb{N}_\n{ring} &=& \dfrac{1}{2\rho^4}\nonumber\\
&&\left[\begin{array}{ccc}\rho^4+R_1^2(x^2-y^2) & 2R_1^2xy & 0\\ 2R_1^2xy & \rho^4-R_1^2(x^2-y^2) & 0\\ 0&0&0\end{array}\right] \nonumber\\
\mathbb{N}_\n{outside} &=& -\dfrac{R_2^2-R_1^2}{2\rho^4}\left[\begin{array}{ccc}x^2-y^2 & 2xy & 0\\ 2xy & y^2-x^2 & 0\\ 0&0&0\end{array}\right]
\label{Eq.2D_hollow_tensor}
\end{eqnarray}
The field vanishes in the bore, where the two uniform fields cancel exactly, and outside the ring is the two-dimensional dipole field of a solid cylinder of the same cross-sectional area $\pi(R_2^2-R_1^2)$ \cite{Peng_2003,Shute_2000,Abele_1993}. If the ring is enclosed in a soft-iron yoke of infinite permeability at $\rho=R_2$, the image of the magnetization produces a uniform field in the bore of magnitude $H=\frac{M}{2}(1-R_1^2/R_2^2)$ parallel to the magnetization \cite{Peng_2003,Abele_1993}.

\subsubsection{Circle, demagnetization factors}
Since the field inside the solid cylinder is uniform, the magnetometric tensor equals the inside tensor of Eq. \eqref{Eq.2D_cylinder_tensor}. For the uniformly magnetized hollow cylinder the $R_1^2$ terms of $\mathbb{N}_\n{ring}$ in Eq. \eqref{Eq.2D_hollow_tensor} vary as $\cos2\varphi$ and $\sin2\varphi$ and average to zero over the ring, so that the solid and the hollow cylinder have the same magnetometric tensor,
\begin{eqnarray}
\mathbb{D} = \left[ \begin{array}{ccc}
1/2 & 0 & 0 \\
0 & 1/2 & 0 \\
0 & 0 & 0
\end{array} \right]~.
\label{Eq.2D_cylinder_D}
\end{eqnarray}
The fluxmetric factor along $x$ or $y$ is $N_f=1/2$ for the solid cylinder, while for the hollow cylinder the average of $N_{xx}$ over the part $R_1<|y|<R_2$ of the plane $x=0$ gives
\begin{eqnarray}
N_f = \frac{1}{2}\left(1-\frac{R_1}{R_2}\right)~.
\label{Eq.2D_hollow_Nf}
\end{eqnarray}

\subsubsection{Circle, linear material}
Prat-Camps et al. \cite{PratCamps_2012} solved the case of a hollow cylinder of arbitrary uniform susceptibility $\chi$ in a transverse applied field $\mathbf{H}_0=H_0\hat{\mathbf{x}}$. The magnetization in the ring is not uniform. The magnetic scalar potential in the three regions is
\begin{eqnarray}
\phi_\n{bore} &=& \mathcal{D}\rho\cos\varphi\nonumber\\
\phi_\n{ring} &=& \left(\mathcal{B}\rho+\frac{\mathcal{C}}{\rho}\right)\cos\varphi\nonumber\\
\phi_\n{out} &=& \left(-H_0\rho+\frac{\mathcal{A}}{\rho}\right)\cos\varphi
\label{Eq.2D_hollow_potential}
\end{eqnarray}
with coefficients
\begin{eqnarray}
\mathcal{A} &=& \frac{H_0R_2^2(R_2^2-R_1^2)\,\chi(\chi+2)}{(\chi+2)^2R_2^2-\chi^2R_1^2}\nonumber\\
\mathcal{B} &=& -\frac{2H_0(\chi+2)R_2^2}{(\chi+2)^2R_2^2-\chi^2R_1^2}\nonumber\\
\mathcal{C} &=& -\frac{2H_0\chi R_1^2R_2^2}{(\chi+2)^2R_2^2-\chi^2R_1^2}\nonumber\\
\mathcal{D} &=& -\frac{4H_0(1+\chi)R_2^2}{(\chi+2)^2R_2^2-\chi^2R_1^2}
\label{Eq.2D_hollow_coefficients}
\end{eqnarray}
so that the field in cylindrical components $(H_\rho,H_\varphi,H_z)$, is
\begin{eqnarray}
\mathbf{H}_\n{bore} &=& -\mathcal{D}\left[\begin{array}{c} \cos\varphi\\[4pt] -\sin\varphi\\[4pt] 0\end{array}\right]\nonumber\\
\mathbf{H}_\n{ring} &=& \left[\begin{array}{c} \left(-\mathcal{B}+\dfrac{\mathcal{C}}{\rho^2}\right)\cos\varphi\\[8pt] \left(\mathcal{B}+\dfrac{\mathcal{C}}{\rho^2}\right)\sin\varphi\\[8pt] 0\end{array}\right]\nonumber\\
\mathbf{H}_\n{out} &=& \left[\begin{array}{c} \left(H_0+\dfrac{\mathcal{A}}{\rho^2}\right)\cos\varphi\\[8pt] \left(-H_0+\dfrac{\mathcal{A}}{\rho^2}\right)\sin\varphi\\[8pt] 0\end{array}\right]
\label{Eq.2D_hollow_field}
\end{eqnarray}
where the bore field is the uniform field $-\mathcal{D}\hat{\mathbf{x}}$, reduced relative to the applied field by the shielding factor $-\mathcal{D}/H_0\leq1$. For a solid cylinder, $R_1\rightarrow0$, the internal field is $2H_0/(\chi+2)$. The magnetometric and fluxmetric factors along the direction of the applied field can be evaluated exactly \cite{PratCamps_2012}
\begin{eqnarray}
D = \frac{1}{2}\left[1-\frac{R_1^2}{R_2^2}\frac{\chi}{\chi+2}\right]\qquad\qquad N_f=\frac{1-\frac{R_1}{R_2}}{2}
\label{Eq.2D_hollow_factors}
\end{eqnarray}
where the fluxmetric factor is independent of the susceptibility. 
The limiting cases are easily computed, including
\begin{eqnarray}
D &=& \frac{1}{2}\left(1-\frac{R_1^2}{R_2^2}\right),\nonumber\\
N_f &=& \frac{1}{2}\left(1-\frac{R_1}{R_2}\right)\qquad\qquad \chi\rightarrow\infty
\label{Eq.2D_hollow_limits}
\end{eqnarray}

\subsection{Ellipse i.e. infinitely long elliptic cylinder}
\label{Sec.2D_ellipse}
Consider an infinitely long cylinder of elliptic cross section with semi-axes $a$ and $b$ along $x$ and $y$, i.e. an ellipse.

The field inside the ellipse is uniform, so that the point tensor inside the ellipse is constant \cite{Osborn_1945},
\begin{eqnarray}
\mathbb{N}_\n{inside} = \frac{1}{a+b}\left[ \begin{array}{ccc}
b & 0 & 0 \\
0 & a & 0 \\
0 & 0 & 0
\end{array} \right]
\label{Eq.2D_ellipse}
\end{eqnarray}
which reduces to the inside tensor of Eq. \eqref{Eq.2D_cylinder_tensor} for the circle. Inside the ellipse the demagnetization vector is
\begin{eqnarray}
\boldsymbol{\Psi}_\n{inside} = \frac{1}{a+b}\left[\begin{array}{c} bx\\ ay\\ 0\end{array}\right]~.
\label{Eq.2D_ellipse_vector_inside}
\end{eqnarray}
The external field follows from the solution of Laplace's equation in the elliptic cylindrical coordinates $\xi$ and $\eta$, defined for $a>b$ by $x=\sqrt{a^2-b^2}\cosh\xi\cos\eta$ and $y=\sqrt{a^2-b^2}\sinh\xi\sin\eta$, where $\xi\geq0$ takes the role of a radial coordinate and $\eta\in[0,2\pi)$ that of an angle. The curves of constant $\xi$ are the ellipses with the same foci $(\pm\sqrt{a^2-b^2},0)$ as the cross section, the curves of constant $\eta$ are the confocal hyperbolae, and the surface of the ellipse is the coordinate line $\tanh\xi_0=b/a$. The potential outside the ellipse is proportional to $e^{-\xi}$ \cite{Shute_2001,Hvozdara_2006}, and matching the potential and the normal component of $\mathbf{B}$ on the surface gives the demagnetization vector outside the ellipse, from which the point tensor follows by Eq. \eqref{Eq.pointwise_demag_tensor}. In Cartesian coordinates the result can be written with the abbreviations
\begin{eqnarray}
p&=&\sqrt{(x^2-y^2-a^2+b^2)^2+4x^2y^2}\nonumber\\
&=&(a^2-b^2)(\cosh2\xi-\cos2\eta)/2\nonumber\\
q&=&\sqrt{(x^2+y^2+p)^2-(a^2-b^2)^2}\nonumber\\
&=&(a^2-b^2)\sinh2\xi
\label{Eq.2D_ellipse_abbrev}
\end{eqnarray}
as
\begin{eqnarray}
\mathbb{N}_\n{outside} &=&
\left[ \begin{array}{ccc}
N_{xx} & -\dfrac{2abxy}{pq} & 0 \\[8pt]
-\dfrac{2abxy}{pq} & -N_{xx} & 0 \\[8pt]
0 & 0 & 0
\end{array} \right]\nonumber\\
N_{xx} &=& \frac{ab}{2p\,(2p+q)}\nonumber\\
&&\biggl[\frac{2(x^2+y^2)\left(2(x^2-y^2)-a^2+b^2\right)}{x^2+y^2+p}\nonumber\\
&&\quad-6(x^2-y^2)+4(a^2-b^2)\biggr]
\label{Eq.2D_ellipse_real}
\end{eqnarray}
and
\begin{eqnarray}
\boldsymbol{\Psi}_\n{outside} &=&
\left[ \begin{array}{c}
\dfrac{2abx}{x^2+y^2+p+q+a^2-b^2} \\[8pt]
\dfrac{2aby}{x^2+y^2+p+q-a^2+b^2} \\[8pt]
0
\end{array} \right]
\label{Eq.2D_ellipse_vector}
\end{eqnarray}
The Cartesian forms of Eqs. \eqref{Eq.2D_ellipse_abbrev} to \eqref{Eq.2D_ellipse_vector} hold for $a<b$ as well, and for $a=b$ they reduce to the outside tensor and vector of the circle, Eqs. \eqref{Eq.2D_cylinder_tensor} and \eqref{Eq.2D_cylinder_potential}. The solution in elliptic coordinates is given by Shute et al. \cite{Shute_2001} for the hollow elliptic cylinder, who also show that for a hollow elliptic cylinder bounded by two confocal ellipses no uniform magnetization yields a field-free cavity, in contrast to the circular ring and to the elliptic ring with a similar, non-confocal hole. 

\subsubsection{Ellipse, demagnetization factors}
Since the field inside the ellipse is uniform, the magnetometric tensor equals the inside tensor of Eq. \eqref{Eq.2D_ellipse} \cite{Osborn_1945},
\begin{eqnarray}
\mathbb{D} = \frac{1}{a+b}\left[ \begin{array}{ccc}
b & 0 & 0 \\
0 & a & 0 \\
0 & 0 & 0
\end{array} \right]
\label{Eq.2D_ellipse_D}
\end{eqnarray}
and the fluxmetric factors along $x$ and $y$ equal the corresponding diagonal elements, $N_f=b/(a+b)$ and $N_f=a/(a+b)$. The factors reduce to those of Eq. \eqref{Eq.2D_cylinder_D} for the circle and are the limits of the factors of the ellipsoid of Sec. \ref{Sec.Ellipsoid} for an infinitely long axis.

\subsubsection{Ellipse, linear material}
Since the elliptic cylinder is a limit of the ellipsoid, a cylinder of linear material with susceptibility $\chi$ in a uniform applied field $\mathbf{H}_0$ is uniformly magnetized, which is the case solved by Hvo\v{z}dara and Kapl\'{i}kov\'{a} \cite{Hvozdara_2006} in elliptic coordinates. The internal field is $\mathbf{H}_0-\mathbb{D}\mathbf{M}$ and the magnetization is $\chi$ times the internal field, so that with the magnetometric tensor of Eq. \eqref{Eq.2D_ellipse_D} the magnetization is
\begin{eqnarray}
\mathbf{M} = \chi\left(\mathbb{I}+\chi\mathbb{D}\right)^{-1}\mathbf{H}_0 = \chi\left[\begin{array}{c} \dfrac{(a+b)H_{0,x}}{a+b+\chi b}\\[8pt] \dfrac{(a+b)H_{0,y}}{a+b+\chi a}\\[8pt] H_{0,z}\end{array}\right]
\label{Eq.2D_ellipse_linear}
\end{eqnarray}
where $\mathbb{I}$ is the identity tensor. The field outside the cylinder is $\mathbf{H}_0-\mathbb{N}_\n{outside}\mathbf{M}$ with the tensor of Eq. \eqref{Eq.2D_ellipse_real}, and the magnetometric and fluxmetric factors are equal to the factors of Eq. \eqref{Eq.2D_ellipse_D} for any $\chi$, as for the ellipsoid. For $a=b$ the in-plane magnetization reduces to that of the solid cylinder of Sec. \ref{Sec.2D_circle}. Besides the solid and the hollow circular cylinder of Sec. \ref{Sec.2D_circle}, the elliptic cylinder is the only two-dimensional body treated here for which the linear problem is solved in closed form for arbitrary $\chi$.

\subsection{Rectangle i.e. infinitely long prism}
\label{Sec.2D_rectangle}
Consider an infinitely long bar of rectangular cross section with sides $2a$ and $2b$ along $x$ and $y$ and infinite along $z$, i.e. a rectangle. The point demagnetization tensor is obtained from the fields of the uniformly charged faces. A magnetization along $y$ charges the faces $y=\pm b$ and gives the column $N_{yy}$, $N_{xy}$ as the superposition of the fields of two uniformly charged strips, a magnetization along $x$ charges the faces $x=\pm a$ and gives $N_{xx}$ by exchanging $x$ with $y$ and $a$ with $b$. The complete in-plane tensor, valid for any direction of the magnetization, follows from the strip fields given by Joseph and Schl\"omann \cite{Joseph_1964} and has the form
\begin{eqnarray}
\mathbb{N} = \left[\begin{array}{ccc} N_{xx} & N_{xy} & 0\\ N_{xy} & N_{yy} & 0\\ 0 & 0 & 0\end{array}\right]
\label{Eq.2D_rectangle_form}
\end{eqnarray}
with the elements
\begin{eqnarray}
N_{xx} &=& \frac{1}{2\pi}\left[\atan\frac{b-y}{a-x}+\atan\frac{b+y}{a-x}\right.\nonumber\\
&&\left.+\atan\frac{b-y}{a+x}+\atan\frac{b+y}{a+x}\right] \nonumber\\
N_{yy} &=& \frac{1}{2\pi}\left[\atan\frac{a-x}{b-y}+\atan\frac{a+x}{b-y}\right.\nonumber\\
&&\left.+\atan\frac{a-x}{b+y}+\atan\frac{a+x}{b+y}\right] \nonumber\\
N_{xy} &=& \frac{1}{4\pi}\left[\ln\frac{(a+x)^2+(b+y)^2}{(a-x)^2+(b+y)^2}\right.\nonumber\\
&&\left.-\ln\frac{(a+x)^2+(b-y)^2}{(a-x)^2+(b-y)^2}\right]~.
\label{Eq.2D_rectangle_tensor}
\end{eqnarray}
The demagnetization vector of Eq. \eqref{Eq.demag_vector} follows by integrating the two-dimensional potential $-\sigma\ln|\mathbf{r}-\mathbf{r}'|/2\pi$ of the surface charge over the two pairs of charged faces. With $X_1=x+a$, $X_2=x-a$, $Y_1=y+b$ and $Y_2=y-b$, it is
\begin{eqnarray}
\boldsymbol{\Psi} &=& \frac{1}{2\pi}\sum_{i=1}^{2}\sum_{j=1}^{2}(-1)^{i+j}\nonumber\\
&&\left[\begin{array}{c} \dfrac{Y_j}{2}\ln\left(X_i^2+Y_j^2\right)+X_i\atan\dfrac{Y_j}{X_i}\\[10pt] \dfrac{X_i}{2}\ln\left(X_i^2+Y_j^2\right)+Y_j\atan\dfrac{X_i}{Y_j}\\[10pt] 0\end{array}\right]
\label{Eq.2D_rectangle_vector}
\end{eqnarray}
valid inside and outside the rectangle. 

\subsubsection{Rectangle, demagnetization factors}
The magnetometric and fluxmetric demagnetizing factors of the rectangle were given by Brown \cite{Brown_1962} and Joseph \cite{Joseph_1967}. They are
\begin{eqnarray}
D_y &=& \frac{1}{2\pi}\left(4\atan\frac{a}{b}-\frac{2a}{b}\ln\frac{a}{b}+\frac{a^2-b^2}{ab}\ln\left(1+\frac{a^2}{b^2}\right)\right) \nonumber\\
N_f &=& \frac{1}{2\pi}\left(4\atan\frac{2a}{b}-\frac{b}{a}\ln\left(1+\frac{4a^2}{b^2}\right)\right)
\label{Eq.2D_rectangle_factors}
\end{eqnarray}
with $D_x=1-D_y$ and $D_z=0$.

\subsubsection{Rectangle, linear material}
For a linear material with susceptibility $\chi$ the magnetization is no longer uniform. For arbitrary $\chi$ no analytical expression exists for the field or for the magnetization, and the demagnetization factors have been obtained numerically by Pardo et al. \cite{Pardo_2002}. For $\chi\rightarrow\infty$ Brown \cite{Brown_1962} obtained the factors in closed form by mapping the exterior of the rectangle conformally onto the exterior of a circle. Chen et al. \cite{Chen_2002} obtained the same expressions and added the case $\chi=-1$. The map gives the surface pole or current density on the rectangle and the factors in closed form, while the field itself is only given through the conformal map, i.e. parametrically in the mapping variable rather than explicitly in $x$ and $y$. In that solution the aspect ratio defines a parameter $m$, with $m'=1-m$, through
\begin{eqnarray}
\frac{b}{a}=\frac{E(m')-mK(m')}{E(m)-m'K(m)}
\label{Eq.2D_bar_modulus}
\end{eqnarray}
with the complete elliptic integrals of Eq. \eqref{Eq.elliptic_complete}, and the factors for a field applied along $y$ are
\begin{eqnarray}
N_f(\chi\rightarrow\infty) &=& E(m)-m'K(m)\nonumber\\
D_y(\chi\rightarrow\infty) &=& \frac{4}{\pi m'}\left[E(m)-m'K(m)\right]\nonumber\\
&&\times\left[E(m')-mK(m')\right]\nonumber\\
D_y(\chi=-1) &=& 1-\frac{4}{\pi m}\left[E(m)-m'K(m)\right]\nonumber\\
&&\times\left[E(m')-mK(m')\right]
\label{Eq.2D_bar_chi}
\end{eqnarray}
while the approximation $N_f(\chi=-1)\approx1-\sqrt{m'}$ is used only for $b/a\geq10$ \cite{Chen_2002}. 

\section{3D geometries}
In three dimensions the ellipsoid, and with it the sphere and the spheroid, is the only body that is uniformly magnetized by a uniform applied field and whose internal demagnetizing field is uniform for a uniform magnetization. For all other bodies the point tensor varies inside the body, and the magnetometric and fluxmetric factors are different averages of it. We treat the bodies in order of decreasing symmetry, starting with the sphere, the spheroid and the ellipsoid, followed by the polyhedra and the rectangular prism, the finite cylinder and the bodies derived from it, the cone and finally the bodies cut from a sphere.

The field-line plots that accompany the geometry figures of this section show $\mathbf{H}$ in a symmetry plane that contains the magnetization, which is indicated by the arrow. They are evaluated from the expressions given in the respective sections, as $\mathbf{H}=-\mathbb{N}\mathbf{M}$ with the point demagnetization tensor or, for the hemisphere and the spherical cap, as $\mathbf{H}=-\nabla(\boldsymbol{\Psi}\cdot\mathbf{M})$ with the demagnetization vector. 

\subsection{Sphere}
\label{Sec.Sphere}
\begin{figure}[!ht]
\centering
\begin{minipage}[c]{0.52\linewidth}\centering
\begin{lrbox}{\geobox}
\begin{tikzpicture}[>=latex,font=\footnotesize,line cap=round,line join=round,
  x={(-0.866cm,-0.211cm)},y={(0.500cm,-0.366cm)},z={(0cm,0.906cm)}]
\def\sphR{1.40}                                      
\def\dimh{2.05}                                      
\pgfmathsetmacro{\sxz}{atan(cos(60)/tan(25))}        
\pgfmathsetmacro{\syz}{atan(sin(60)/tan(25))}        
\coordinate (O) at (0,0,0);
\coordinate (P) at (0.8,4.3,3.5);                    
\fill[blue!12] (O) circle[radius=\sphR cm];
\draw[blue!30!gray!80,very thin] plot[domain={-\sxz}:{180-\sxz},samples=61,variable=\s] ({\sphR*cos(\s)},0,{\sphR*sin(\s)});
\draw[blue!30!gray!80,very thin] plot[domain={-\syz}:{180-\syz},samples=61,variable=\s] (0,{\sphR*cos(\s)},{\sphR*sin(\s)});
\draw plot[domain=-30:150,samples=61,variable=\t] ({\sphR*cos(\t)},{\sphR*sin(\t)},0);
\draw[dashed] plot[domain=150:330,samples=61,variable=\t] ({\sphR*cos(\t)},{\sphR*sin(\t)},0);
\draw[thick] (O) circle[radius=\sphR cm];
\draw[dashed] (O) -- (\sphR,0,0);
\draw[dashed] (O) -- (0,\sphR,0);
\draw[dashed] (O) -- (0,0,\sphR);
\draw[->] (\sphR,0,0) -- (2.45,0,0) node[left]{$x$};
\draw[->] (0,\sphR,0) -- (0,3.25,0) node[right]{$y$};
\draw[->] (0,0,\sphR) -- (0,0,{\dimh+0.75}) node[above]{$z$};
\draw[gray] ({0.866*\sphR},{-0.5*\sphR},0.15) -- ({0.866*\sphR},{-0.5*\sphR},{\dimh+0.2});
\draw[<->] (0,0,\dimh) -- ({0.866*\sphR},{-0.5*\sphR},\dimh) node[midway,above]{$R$};
\draw[densely dashed,gray] (O) -- (P);
\fill (P) circle (1.2pt) node[above right=-1pt]{$\mathbf{r}=(x,y,z)$};
\end{tikzpicture}
\end{lrbox}\fitbox
\end{minipage}\hfill
\begin{minipage}[c]{0.44\linewidth}\centering
\includegraphics[width=\linewidth]{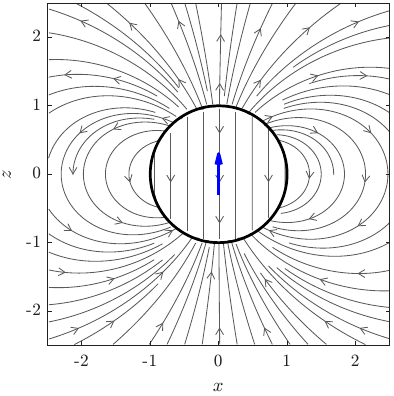}
\end{minipage}
\caption{Left, the uniformly magnetized sphere of radius $R$ and the observation point $\mathbf{r}$. Right, field lines of $\mathbf{H}$ of the sphere magnetized along $z$, which are uniform inside and those of a dipole outside.}
\label{Fig.Sphere}
\end{figure}
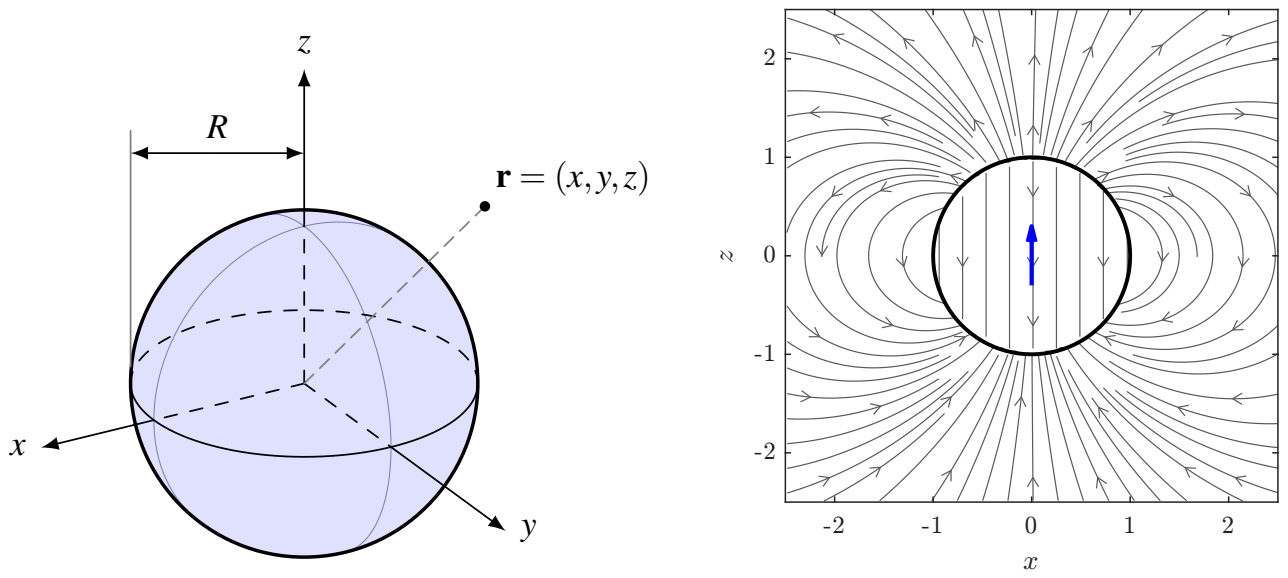

Consider a sphere of radius $R$ centred at the origin, as shown in Fig. \ref{Fig.Sphere}. Inside the sphere, the field is uniform with a demagnetization factor of $1/3$, while outside the sphere the field is the same as that of a point dipole at the centre of the sphere, so that at a point $\mathbf{r}=(x,y,z)$ the point demagnetization tensor is \cite{Newell_1993}
\begin{eqnarray}
\mathbb{N}_\n{inside} &=&
\left[ \begin{array}{ccc}
1/3 & 0 & 0 \\
0 & 1/3 & 0 \\
0 & 0 & 1/3
\end{array} \right]
\label{Eq.Sphere_inside}
\end{eqnarray}
\begin{eqnarray}
\mathbb{N}_\n{outside} &=&
-\frac{R^{3}}{r^5}\nonumber\\
&&\left[ \begin{array}{ccc}
x^2-r^{2}/3 & xy & xz \\
xy & y^2-r^2/3 & yz \\
xz & yz & z^2-r^2/3
\end{array} \right]
\label{Eq.Sphere_outside}
\end{eqnarray}

The demagnetization vector of Eq. \eqref{Eq.demag_vector} is
\begin{eqnarray}
\boldsymbol{\Psi}_\n{inside} &=& \frac{1}{3}\left[\begin{array}{c} x\\ y\\ z\end{array}\right]\nonumber\\
\boldsymbol{\Psi}_\n{outside} &=& \frac{R^3}{3r^3}\left[\begin{array}{c} x\\ y\\ z\end{array}\right] = \frac{V}{4\pi r^3}\left[\begin{array}{c} x\\ y\\ z\end{array}\right]
\label{Eq.Sphere_potential}
\end{eqnarray}
with $V=4\pi R^3/3$ the volume of the sphere, so that the potential outside is that of a point dipole of moment $V\mathbf{M}$ at the centre. 

For a uniformly magnetized hollow sphere with inner radius $R_1$ and outer radius $R_2$ the tensor is, as for the hollow cylinder of Sec. \ref{Sec.2D_circle}, the difference of the tensors of two solid spheres of radii $R_2$ and $R_1$, which gives
{\setlength{\arraycolsep}{3pt}\begin{eqnarray}
&&\mathbb{N}_\n{cavity} = 0 \nonumber\\
&&\mathbb{N}_\n{shell} =
\frac{1}{3r^5}\nonumber\\
&&\quad\left[ \begin{array}{ccc}
\begin{array}{@{}l@{}}r^5\\+R_1^3(3x^2-r^2)\end{array} & 3R_1^3xy & 3R_1^3xz \\[10pt]
3R_1^3xy & \begin{array}{@{}l@{}}r^5\\+R_1^3(3y^2-r^2)\end{array} & 3R_1^3yz \\[10pt]
3R_1^3xz & 3R_1^3yz & \begin{array}{@{}l@{}}r^5\\+R_1^3(3z^2-r^2)\end{array}
\end{array} \right]\nonumber\\
&&\mathbb{N}_\n{outside} =
-\frac{R_2^3-R_1^3}{r^5}\nonumber\\
&&\quad\left[ \begin{array}{ccc}
x^2-r^{2}/3 & xy & xz \\
xy & y^2-r^2/3 & yz \\
xz & yz & z^2-r^2/3
\end{array} \right]
\label{Eq.HollowSphere_tensor}
\end{eqnarray}}
in the cavity $r<R_1$, in the shell $R_1<r<R_2$ and outside the sphere $r>R_2$, respectively.

\subsubsection{Sphere, demagnetization factors}
Since the field inside the sphere is uniform, the magnetometric tensor equals the inside tensor of Eq. \eqref{Eq.Sphere_inside} and the fluxmetric factor is $N_f=1/3$ in any direction. For the uniformly magnetized hollow sphere the magnetometric tensor is the same, since the dipolar part of the tensor in the shell has zero trace and averages to zero over any spherical shell, so that for both bodies
\begin{eqnarray}
\mathbb{D} =
\left[ \begin{array}{ccc}
1/3 & 0 & 0 \\
0 & 1/3 & 0 \\
0 & 0 & 1/3
\end{array} \right]~.
\label{Eq.Sphere_D}
\end{eqnarray}
Averaging $N_{zz}$ of Eq. \eqref{Eq.HollowSphere_tensor} over the equatorial cross section of the shell, $z=0$ and $R_1<\rho<R_2$, gives the fluxmetric factor of the uniformly magnetized hollow sphere
\begin{eqnarray}
N_f = \frac{1}{3}\left(1-\frac{2R_1^2/R_2^2}{1+R_1/R_2}\right)
\label{Eq.HollowSphere_Nf}
\end{eqnarray}
which decreases from $1/3$ for the solid sphere to zero for a thin shell and is the limit $\chi\rightarrow0$ of the fluxmetric factor of the hollow sphere of linear material, Eq. \eqref{Eq.HollowSphere_factors}. 

\subsubsection{Sphere, linear material}
\label{Sec.HollowSphere}
A solid sphere of linear material with susceptibility $\chi$ in a uniform applied field $\mathbf{H}_0$ is uniformly magnetized, and with the magnetometric demagnetization factor of $1/3$ the magnetization is $\mathbf{M}=3\chi\mathbf{H}_0/(\chi+3)$ \cite{Maxwell_1873,Jackson}.

For the case of a hollow sphere of linear material the magnetic field has also been determined \cite{Maxwell_1873,Jackson,PratCamps_2016}. In this case, the magnetization inside the material forming the hollow sphere is not homogeneous, but depends on position.  Thus the magnetic field can not be written as the product between a geometric demagnetization tensor and a constant magnetization. However an expression for the two components of the field, $H_r$ and $H_\theta$, in the spherical coordinates $(r,\theta,\varphi)$, has been derived. The field component $H_\varphi=0$ due to symmetry.

Taking the inner and outer radii to be $R_1$ and $R_2$ and their ratio to be $\gamma=R_1/R_2$, we term the region $r<R_1$ the cavity, the region $R_1<r<R_2$ the shell and $r>R_2$ the outside. We assume the applied field is oriented along the $z$-axis and using the following constants
\begin{eqnarray}
k     &=& H_0\left[(\chi + 3)(2\chi +3) - 2\gamma^{3}\chi^2\right]^{-1}\nonumber\\
\alpha &=& \chi(2\chi + 3)(1 - \gamma{^3})R_2^3k\nonumber\\
\beta  &=& -3(2\chi + 3)k\nonumber\\
\lambda &=& -3\chi{}\gamma^{3}R_2^3k\nonumber\\
\delta &=& -9(\chi + 1)k
\end{eqnarray}
the field in the three regions, in the spherical components $(H_r,H_\theta,H_\varphi)$, is
\begin{eqnarray}
\mathbf{H}_\n{cavity} &=& \delta\left[\begin{array}{c} -\cos\theta\\[4pt] \sin\theta\\[4pt] 0\end{array}\right]\nonumber\\
\mathbf{H}_\n{shell} &=& \left[\begin{array}{c} \left(-\beta+\dfrac{2\lambda}{r^3}\right)\cos\theta\\[8pt] \left(\beta+\dfrac{\lambda}{r^3}\right)\sin\theta\\[8pt] 0\end{array}\right]\nonumber\\
\mathbf{H}_\n{outside} &=& \left[\begin{array}{c} \left(H_0+\dfrac{2\alpha}{r^3}\right)\cos\theta\\[8pt] \left(-H_0+\dfrac{\alpha}{r^3}\right)\sin\theta\\[8pt] 0\end{array}\right]
\label{Eq.HollowSphere_field}
\end{eqnarray}
so that the field in the cavity is the uniform field $-\delta\hat{\mathbf{z}}$. The magnetization in the shell is not uniform, but the magnetometric and fluxmetric factors along the applied field are known exactly for any $\chi$ \cite{PratCamps_2016}. They are defined as minus the ratio of the average demagnetizing field $H_z-H_0$ to the average magnetization $\chi H_z$, with both averages taken over the volume of the shell for $D$ and over its equatorial cross section, $z=0$ and $R_1<\rho<R_2$, for $N_f$, and are
\begin{eqnarray}
D &=& \frac{1}{3}\left[1-\gamma^3\frac{2\chi}{2\chi+3}\right]\nonumber\\
N_f &=& \frac{1}{3}-\frac{2\gamma^2\left[3+\chi\left(1+\gamma+\gamma^2\right)\right]}{9(1+\gamma)+6\chi\left(1+\gamma+\gamma^2\right)}~.
\label{Eq.HollowSphere_factors}
\end{eqnarray}
For $\chi\rightarrow0$ they reduce to the factors of the uniformly magnetized hollow sphere, Eqs. \eqref{Eq.Sphere_D} and \eqref{Eq.HollowSphere_Nf}, for $\gamma=0$ both equal $1/3$, and for $\chi\rightarrow\infty$ they become $D=(1-\gamma^3)/3$ and $N_f=(1-\gamma^2)/3$.

\subsection{Spheroid}
\label{Sec.Spheroid}
\begin{figure}[!ht]
\centering
\begin{lrbox}{\geobox}
\begin{tikzpicture}[>=latex,font=\footnotesize,line cap=round,line join=round,
  x={(-0.866cm,-0.211cm)},y={(0.500cm,-0.366cm)},z={(0cm,0.906cm)}]
\pgfmathsetmacro{\vx}{cos(25)*cos(60)}
\pgfmathsetmacro{\vy}{cos(25)*sin(60)}
\pgfmathsetmacro{\vz}{sin(25)}
\def\oba{1.50}\def\obc{0.75}
\pgfmathsetmacro{\Mxx}{\oba*\oba*0.866*0.866+\oba*\oba*0.500*0.500}
\pgfmathsetmacro{\Mxy}{\oba*\oba*0.866*0.211-\oba*\oba*0.500*0.366}
\pgfmathsetmacro{\Myy}{\oba*\oba*0.211*0.211+\oba*\oba*0.366*0.366+\obc*\obc*0.906*0.906}
\pgfmathsetmacro{\Mrt}{sqrt(0.25*(\Mxx-\Myy)*(\Mxx-\Myy)+\Mxy*\Mxy)}
\pgfmathsetmacro{\sa}{sqrt(0.5*(\Mxx+\Myy)+\Mrt)}    
\pgfmathsetmacro{\sb}{sqrt(0.5*(\Mxx+\Myy)-\Mrt)}    
\pgfmathsetmacro{\sth}{0.5*atan2(2*\Mxy,\Mxx-\Myy)}
\pgfmathsetmacro{\dxz}{atan2(\vz/\obc,\vx/\oba)}     
\pgfmathsetmacro{\dyz}{atan2(\vz/\obc,\vy/\oba)}     
\fill[blue!12,rotate=\sth] (0,0) ellipse[x radius=\sa cm,y radius=\sb cm];
\draw[blue!30!gray!80,very thin] plot[domain={\dxz-90}:{\dxz+90},samples=61,variable=\s] ({\oba*cos(\s)},0,{\obc*sin(\s)});
\draw[blue!30!gray!80,very thin] plot[domain={\dyz-90}:{\dyz+90},samples=61,variable=\s] (0,{\oba*cos(\s)},{\obc*sin(\s)});
\draw plot[domain=-30:150,samples=61,variable=\t] ({\oba*cos(\t)},{\oba*sin(\t)},0);
\draw[dashed] plot[domain=150:330,samples=61,variable=\t] ({\oba*cos(\t)},{\oba*sin(\t)},0);
\draw[thick,rotate=\sth] (0,0) ellipse[x radius=\sa cm,y radius=\sb cm];
\draw[dashed] (0,0,0) -- (\oba,0,0) node[pos=0.55,above=-1pt]{$a$};
\draw[dashed] (0,0,0) -- (0,\oba,0);
\draw[dashed] (0,0,0) -- (0,0,\obc) node[pos=0.45,left=-1pt]{$c$};
\draw[->] (\oba,0,0) -- (2.45,0,0) node[left]{$x$};
\draw[->] (0,\oba,0) -- (0,3.10,0) node[right]{$y$};
\draw[->] (0,0,\obc) -- (0,0,1.95) node[above]{$z$};
\node[anchor=base] at (0cm,-1.85cm) {oblate, $a=b>c$};
\begin{scope}[shift={(6.2cm,0cm)}]
\def\pra{1.60}\def\prc{0.80}
\pgfmathsetmacro{\Mxx}{\pra*\pra*0.866*0.866+\prc*\prc*0.500*0.500}
\pgfmathsetmacro{\Mxy}{\pra*\pra*0.866*0.211-\prc*\prc*0.500*0.366}
\pgfmathsetmacro{\Myy}{\pra*\pra*0.211*0.211+\prc*\prc*0.366*0.366+\prc*\prc*0.906*0.906}
\pgfmathsetmacro{\Mrt}{sqrt(0.25*(\Mxx-\Myy)*(\Mxx-\Myy)+\Mxy*\Mxy)}
\pgfmathsetmacro{\sa}{sqrt(0.5*(\Mxx+\Myy)+\Mrt)}    
\pgfmathsetmacro{\sb}{sqrt(0.5*(\Mxx+\Myy)-\Mrt)}    
\pgfmathsetmacro{\sth}{0.5*atan2(2*\Mxy,\Mxx-\Myy)}
\pgfmathsetmacro{\dxy}{atan2(\vy/\prc,\vx/\pra)}     
\pgfmathsetmacro{\dxz}{atan2(\vz/\prc,\vx/\pra)}     
\pgfmathsetmacro{\dyz}{atan2(\vz,\vy)}               
\fill[blue!12,rotate=\sth] (0,0) ellipse[x radius=\sa cm,y radius=\sb cm];
\draw[blue!30!gray!80,very thin] plot[domain={\dxy-90}:{\dxy+90},samples=61,variable=\t] ({\pra*cos(\t)},{\prc*sin(\t)},0);
\draw[blue!30!gray!80,very thin] plot[domain={\dxz-90}:{\dxz+90},samples=61,variable=\s] ({\pra*cos(\s)},0,{\prc*sin(\s)});
\draw plot[domain={\dyz-90}:{\dyz+90},samples=61,variable=\s] (0,{\prc*cos(\s)},{\prc*sin(\s)});
\draw[dashed] plot[domain={\dyz+90}:{\dyz+270},samples=61,variable=\s] (0,{\prc*cos(\s)},{\prc*sin(\s)});
\draw[thick,rotate=\sth] (0,0) ellipse[x radius=\sa cm,y radius=\sb cm];
\draw[dashed] (0,0,0) -- (\pra,0,0) node[pos=0.55,above=-1pt]{$a$};
\draw[dashed] (0,0,0) -- (0,\prc,0);
\draw[dashed] (0,0,0) -- (0,0,\prc) node[pos=0.45,left=-1pt]{$c$};
\draw[->] (\pra,0,0) -- (2.55,0,0) node[left]{$x$};
\draw[->] (0,\prc,0) -- (0,2.40,0) node[right]{$y$};
\draw[->] (0,0,\prc) -- (0,0,1.95) node[above]{$z$};
\node[anchor=base] at (0cm,-1.85cm) {prolate, $a>b=c$};
\end{scope}
\end{tikzpicture}
\end{lrbox}\fitbox\\[6pt]
\hspace*{\fill}\includegraphics[width=0.38\linewidth]{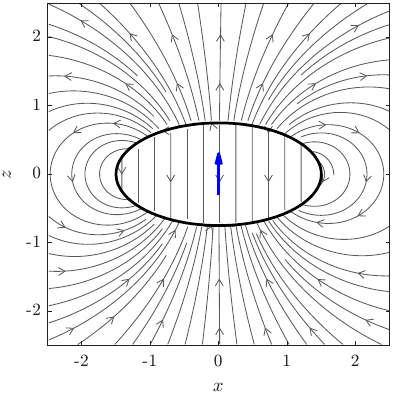}\hspace*{\fill}\includegraphics[width=0.38\linewidth]{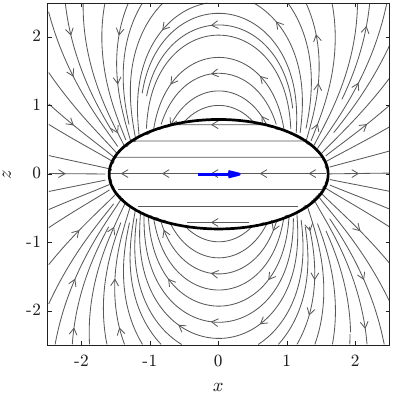}\hspace*{\fill}
\caption{Top left, the oblate spheroid of Sec. \ref{Sec.Spheroid} with semi-axes $a=b>c$ and its symmetry axis along $z$. Top right, the prolate spheroid with semi-axes $a>b=c$ and its symmetry axis along $x$. Bottom, field lines of $\mathbf{H}$ in the $xz$-plane from Eqs. \eqref{Eq.Spheroid_oblate} to \eqref{Eq.Spheroid_D}, left for the oblate spheroid with $a=1.5$ and $c=0.75$ magnetized along $z$ and right for the prolate spheroid with $a=1.6$ and $c=0.8$ magnetized along $x$. The field is uniform inside both.}
\label{Fig.Spheroid}
\end{figure}
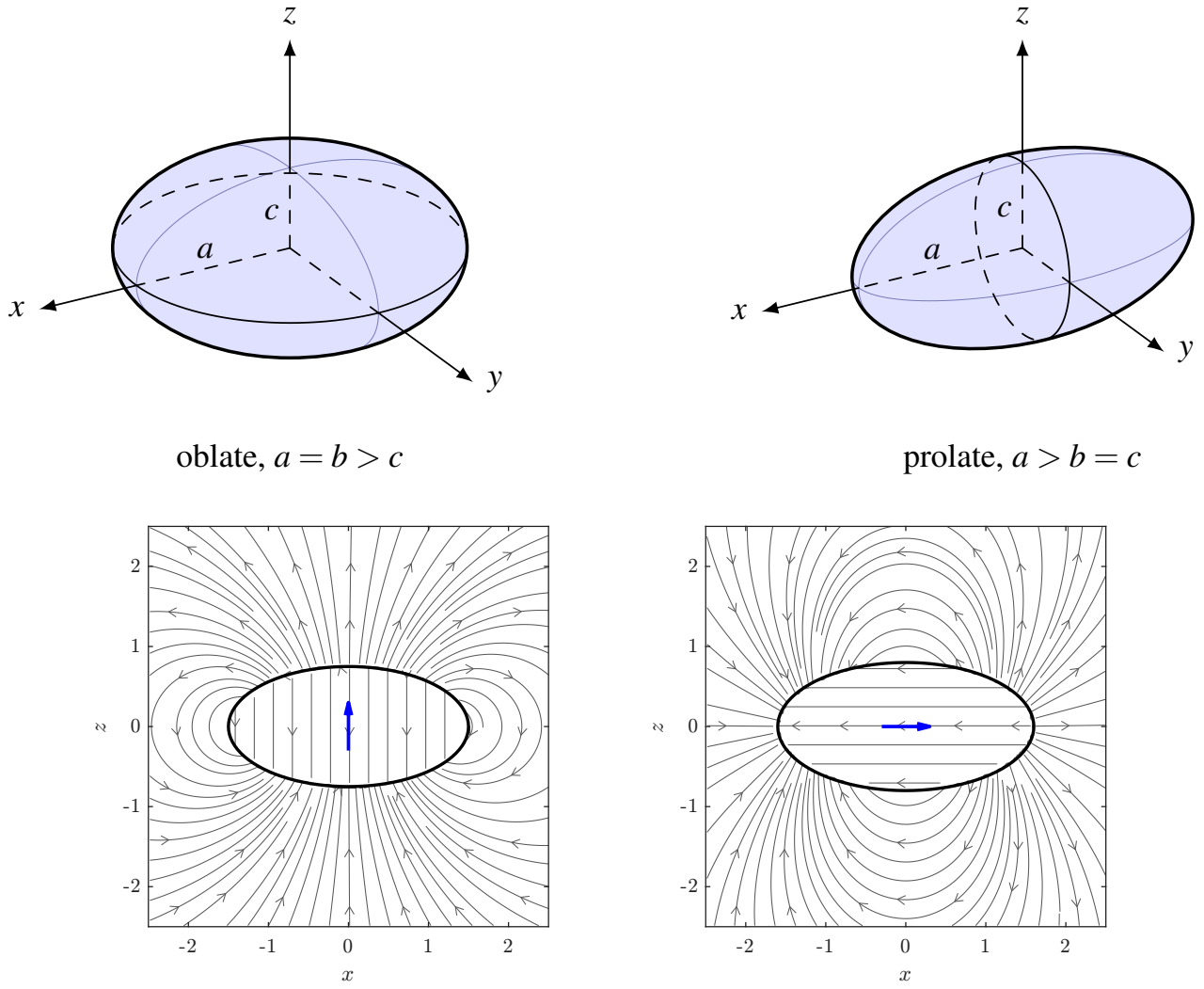

A spheroid, i.e. an ellipsoid of revolution, is the special case of the ellipsoid of Sec. \ref{Sec.Ellipsoid} with two equal semi-axes, yet its demagnetization tensor is significantly simplified compared to that of the ellipsoid, which warrants its separate treatment. The geometry is shown in Fig. \ref{Fig.Spheroid}. Following Tejedor et al. \cite{Tejedor_1995} and denoting by $a$, $b$ and $c$ the semi-axes of the ellipsoid, an oblate spheroid has $a=b>c$ with its symmetry axis along $z$ and the prolate spheroid has $a>b=c$ with its symmetry axis along $x$, so that in both cases $a$ is the longest and $c$ the shortest semi-axis and the eccentricity is
\begin{eqnarray}
\epsilon = \sqrt{1-\frac{c^2}{a^2}}~.
\label{Eq.Spheroid_eccentricity}
\end{eqnarray}

According to Maxwell \cite{Maxwell_1873}, the case of an ellipsoid placed in a uniform field was solved by Poisson \cite{Poisson_1826b}. \citet{Peake_1953} determined the field produced along the axes of symmetry for spheroids. \citet{Chang_1961} determined the magnetostatic potential as well as the magnetic field for prolate and oblate spheroids with the magnetization along the major or minor axis, in spheroidal coordinates. Subsequently it was determined by \citet{Tejedor_1995} that \citet{Chang_1961}'s expression for the field of the oblate spheroid with a uniform magnetization along the major axis has a sign error in its last term. \citet{Tejedor_1995} determined the correct expression and furthermore solved the equations for the magnetic field in Cartesian coordinates. We remark that the expression in question is Eq. 3.27 of Chang \cite{Chang_1961}, that the azimuthal angle of the oblate spheroid is printed as $\atan(y/z)$ in Eq. 3.21 of the same reference, where $\atan(y/x)$ is meant. 
For the oblate case $a=b>c$ defining the helper functions 
\begin{eqnarray}
\kappa &=& \sqrt{(x^2+y^2+z^2-a^2+c^2)^2+4z^2(a^2-c^2)} \nonumber\\
w &=& \sqrt{\frac{x^2+y^2+z^2+a^2-c^2+\kappa}{2(a^2-c^2)}}
\label{Eq.Spheroid_w}
\end{eqnarray}
the point demagnetization tensor is
\begin{eqnarray}
&&\mathbb{N}_\n{oblate, outside} = -\frac{ca^2}{(a^2-c^2)^{3/2}}\nonumber\\
&&\quad\left(-\frac{1}{2}\left(\n{asin}\frac{1}{w}-\frac{\sqrt{w^2-1}}{w^2}\right)\left[\begin{array}{ccc} 1 & 0 & 0 \\ 0 & 1 & 0 \\ 0 & 0 & 0\end{array}\right]\right.\nonumber\\
&&\qquad+\left(\n{asin}\frac{1}{w}-\frac{1}{\sqrt{w^2-1}}\right)\left[\begin{array}{ccc} 0 & 0 & 0 \\ 0 & 0 & 0 \\ 0 & 0 & 1\end{array}\right]\nonumber\\
&&\qquad+\frac{\sqrt{w^2-1}}{w^4\kappa}\nonumber\\
&&\quad\left.\left[\begin{array}{ccc}
x^2 & xy & \dfrac{w^2}{w^2-1}xz \\[6pt]
xy & y^2 & \dfrac{w^2}{w^2-1}yz \\[6pt]
\dfrac{w^2}{w^2-1}xz & \dfrac{w^2}{w^2-1}yz & \dfrac{w^4}{(w^2-1)^2}z^2
\end{array}\right]\right)
\label{Eq.Spheroid_oblate}
\end{eqnarray}

while for the prolate case
\begin{eqnarray}
\kappa &=& \sqrt{(x^2+y^2+z^2+a^2-c^2)^2-4x^2(a^2-c^2)} \nonumber\\
w &=& \sqrt{\frac{x^2+y^2+z^2+a^2-c^2+\kappa}{2(a^2-c^2)}}
\label{Eq.Spheroid_w_prolate}
\end{eqnarray}
and the tensor is
\begin{eqnarray}
&&\mathbb{N}_\n{prolate, outside} = -\frac{ac^2}{(a^2-c^2)^{3/2}}\nonumber\\
&&\quad\left(\left(\frac{1}{w}-\frac{1}{2}\ln\frac{w+1}{w-1}\right)\left[\begin{array}{ccc} 1 & 0 & 0 \\ 0 & 0 & 0 \\ 0 & 0 & 0\end{array}\right]\right.\nonumber\\
&&\qquad+\left(\frac{1}{4}\ln\frac{w+1}{w-1}-\frac{w}{2(w^2-1)}\right)\left[\begin{array}{ccc} 0 & 0 & 0 \\ 0 & 1 & 0 \\ 0 & 0 & 1\end{array}\right]\nonumber\\
&&\qquad+\frac{w}{\kappa(w^2-1)^2}\nonumber\\
&&\quad\left.\left[\begin{array}{ccc}
\dfrac{(w^2-1)^2}{w^4}x^2 & \dfrac{w^2-1}{w^2}xy & \dfrac{w^2-1}{w^2}xz \\[6pt]
\dfrac{w^2-1}{w^2}xy & y^2 & yz \\[6pt]
\dfrac{w^2-1}{w^2}xz & yz & z^2
\end{array}\right]\right)
\label{Eq.Spheroid_prolate}
\end{eqnarray}
In both cases the first two terms depend on position only through $w$ and the last term carries the dependence on the direction of $\mathbf{r}$, and the tensor is symmetric. The expressions hold outside the spheroid, where $w>1/\epsilon$, while inside the tensor is uniform and equal to the magnetometric tensor of Eq. \eqref{Eq.Spheroid_D} below. The variable $w$ labels the confocal spheroid through the observation point, and it is related to the confocal parameter $u$ of the general ellipsoid, Eq. \eqref{Eq.Ellipsoid_confocal}, by $u=(a^2-c^2)w^2-a^2$, so that Eqs. \eqref{Eq.Spheroid_oblate} and \eqref{Eq.Spheroid_prolate} are the limits $b\rightarrow a$ and $b\rightarrow c$ of the tensor for the ellipsoid given in Eq. \eqref{Eq.Ellipsoid_tensor}.

The demagnetization vectors of Eq. \eqref{Eq.demag_vector} outside the spheroids are \cite{Tejedor_1995}
\begin{eqnarray}
\boldsymbol{\Psi}_\n{prolate, outside} &=& \frac{ac^2}{(a^2-c^2)^{3/2}}\nonumber\\
&&\left[\begin{array}{c} x\left(\dfrac{1}{2}\ln\dfrac{w+1}{w-1}-\dfrac{1}{w}\right)\\[10pt] \dfrac{y}{2}\left(\dfrac{w}{w^2-1}+\dfrac{1}{2}\ln\dfrac{w-1}{w+1}\right)\\[10pt] \dfrac{z}{2}\left(\dfrac{w}{w^2-1}+\dfrac{1}{2}\ln\dfrac{w-1}{w+1}\right)\end{array}\right] \nonumber\\
\boldsymbol{\Psi}_\n{oblate, outside} &=& \frac{ca^2}{(a^2-c^2)^{3/2}}\nonumber\\
&&\left[\begin{array}{c} \dfrac{x}{2}\left(\n{asin}\dfrac{1}{w}-\dfrac{\sqrt{w^2-1}}{w^2}\right)\\[10pt] \dfrac{y}{2}\left(\n{asin}\dfrac{1}{w}-\dfrac{\sqrt{w^2-1}}{w^2}\right)\\[10pt] z\left(\dfrac{1}{\sqrt{w^2-1}}-\n{asin}\dfrac{1}{w}\right)\end{array}\right]
\label{Eq.Spheroid_potentials}
\end{eqnarray}
which are the spheroid forms of the general expression of Eq. \eqref{Eq.Ellipsoid_potential}, which simplify considerably. Inside the spheroid the vector is $\boldsymbol{\Psi}=\mathbb{D}\mathbf{r}$ with the tensor of Eq. \eqref{Eq.Spheroid_D}. 
Far from the body all four reduce to the dipole form $\Psi_q=Vq/[4\pi(a^2-c^2)^{3/2}w^3]$ with $V=4\pi abc/3$ \cite{Tejedor_1995}, which is the point-dipole potential of Eq. \eqref{Eq.Sphere_potential}, since $\sqrt{a^2-c^2}\,w\rightarrow r$ at large distances. The same potentials in spheroidal coordinates were given earlier by Chang \cite{Chang_1961}, and the demagnetization vector of the sphere, Eq. \eqref{Eq.Sphere_potential}, is the limit $a\rightarrow c$.

\subsubsection{Spheroid, demagnetization factors}
As for every ellipsoid the internal field is uniform, so that the point tensor inside, the magnetometric tensor and the fluxmetric factors coincide. The demagnetization factor along the symmetry axis for the oblate spheroid is \cite{Maxwell_1873,Stoner_1945,Beleggia_2006}
\begin{eqnarray}
D_z^\mathrm{oblate} &=& \frac{1}{\epsilon^2}\left(1-\frac{\sqrt{1-\epsilon^2}}{\epsilon}\n{asin}(\epsilon)\right)
\label{Eq.Spheroid_oblate_factor}
\end{eqnarray}
and for the prolate spheroid
\begin{eqnarray}
D_x^\mathrm{prolate} &=& \frac{1-\epsilon^2}{\epsilon^2}\left(\frac{1}{2\epsilon}\ln\frac{1+\epsilon}{1-\epsilon}-1\right)
\label{Eq.Spheroid_prolate_factor}
\end{eqnarray}
with the eccentricity of Eq. \eqref{Eq.Spheroid_eccentricity}. As the trace of the magnetometric demagnetization tensor is 1 and the two factors transverse to the symmetry axis must be equal due to symmetry, the magnetometric tensors are
\begin{eqnarray}
\mathbb{D}_\n{oblate} &=& \left[\begin{array}{ccc} \frac{1-D_z}{2} & 0 & 0\\[4pt] 0 & \frac{1-D_z}{2} & 0\\[4pt] 0 & 0 & D_z\end{array}\right]\nonumber\\
\mathbb{D}_\n{prolate} &=&\left[\begin{array}{ccc} D_x & 0 & 0\\[4pt] 0 & \frac{1-D_x}{2} & 0\\[4pt] 0 & 0 & \frac{1-D_x}{2}\end{array}\right]
\label{Eq.Spheroid_D}
\end{eqnarray}
Expansions of the spheroid factors in powers of the eccentricity are given by Stoner and by Beleggia et al. \cite{Stoner_1945,Beleggia_2006}. In the work of Stoner \cite{Stoner_1945} the expansion for the oblate spheroid, Eq. 4.14, is printed with $D_x$ on the left-hand side where the factor along the symmetry axis is meant.

\subsubsection{Spheroid, linear material}
A spheroid of linear material with susceptibility $\chi$ in a uniform applied field $\mathbf{H}_0$ is uniformly magnetized \cite{Maxwell_1873}, with the magnetization $\mathbf{M}=\chi\left(\mathbb{I}+\chi\mathbb{D}\right)^{-1}\mathbf{H}_0$ and the magnetometric tensor of Eq. \eqref{Eq.Spheroid_D}, as for the general ellipsoid of Sec. \ref{Sec.Ellipsoid_linear}.

\label{Sec.HollowSpheroid}
A hollow spheroid is not uniformly magnetized in an applied field. The problem separates in spheroidal coordinates when the two surfaces are confocal. The case of a shell bounded by two confocal prolate spheroids, with semi-axes $a_e>b_e$ and $a_i>b_i$ and common focal distance $f=\sqrt{a_e^2-b_e^2}=\sqrt{a_i^2-b_i^2}$, was solved by Chang and Milnes \cite{Chang_1960} for a linear material of susceptibility $\chi$ in a uniform applied field along the major axis, as a model of a hollow magnetic wire. In prolate spheroidal coordinates $(\eta,\xi,\theta)$, with $x=f\xi\eta$ along the major axis and the applied potential $-H_0f\xi\eta$, the potential in the three regions is a product of first-order Legendre functions of the two coordinates,
\begin{eqnarray}
\phi_\n{out} &=& -H_0f\,\xi\left(\eta+BQ_1(\eta)\right)\nonumber\\
\phi_\n{shell} &=& -H_0f\,C\,\xi\left(\eta+DQ_1(\eta)\right)\nonumber\\
\phi_\n{hole} &=& -H_0f\,E\,\xi\eta
\label{Eq.HollowSpheroid_potential}
\end{eqnarray}
with $Q_1(\eta)=\frac{\eta}{2}\ln\frac{\eta+1}{\eta-1}-1$ the Legendre function of the second kind, where the surfaces of the shell are the coordinate surfaces $\eta_i=a_i/f$ and $\eta_e=a_e/f$, and with the four coefficients \cite{Chang_1960}
\begin{eqnarray}
D &=& \frac{\chi\,\eta_i}{Q_1(\eta_i)-(1+\chi)\,\eta_iQ_1'(\eta_i)}\nonumber\\
C &=& \frac{Q_1(\eta_e)-\eta_eQ_1'(\eta_e)}{(1+\chi)\,Q_1(\eta_e)-\eta_eQ_1'(\eta_e)+\chi D\,Q_1(\eta_e)Q_1'(\eta_e)}\nonumber\\
B &=& (C-1)\frac{\eta_e}{Q_1(\eta_e)}+CD\nonumber\\
E &=& C\left[1+D\frac{Q_1(\eta_i)}{\eta_i}\right]
\label{Eq.HollowSpheroid_coefficients}
\end{eqnarray}
with $Q_1'(\eta)=\frac{1}{2}\ln\frac{\eta+1}{\eta-1}-\frac{\eta}{\eta^2-1}$. We remark that the numerator of $D$ is printed with an additional factor $Q_1'(\eta_i)$ in Eq. 8 of Chang and Milnes \cite{Chang_1960}, which violates the flux condition on the inner surface, and we have verified that the form given here satisfies all four boundary conditions. Because a confocal shell is much thinner at the tips than at the equator, the field in the shell is not exactly uniform, but it was shown numerically to be nearly uniform in direction and magnitude for $a_e/b_e\geq5$, so that a demagnetizing factor can be defined. The field in the shell at the equator of the outer surface, from which it is defined, is printed with the factor $1/\sqrt{\eta_e^2-1}$ in Eq. 32 of Chang and Milnes \cite{Chang_1960}, where $1/\eta_e$ is meant. Chang and Milnes found this factor to be independent of the susceptibility to three significant figures for $\chi\geq99$, and argued that it should therefore apply also to a shell with uniform intrinsic magnetization \cite{Chang_1960}. It is approximately related to the factor of the solid spheroid with the same outer surface by the simple ratio of the cross-sectional areas at the equator \cite{Chang_1960},
\begin{eqnarray}
\frac{D_\n{hollow}}{D_\n{solid}} \approx 1-\left(\frac{b_i}{b_e}\right)^2~,
\label{Eq.HollowSpheroid}
\end{eqnarray}
which expresses that the surface charge on the outer surface, and hence the demagnetizing field, is set by the flux carried by the material. The external field of the shell follows from the solid-spheroid expressions of Sec. \ref{Sec.Spheroid} with the magnetization multiplied by the same factor $1-(b_i/b_e)^2$ \cite{Chang_1960}. We note that this result refers to an induced magnetization in a highly permeable shell, in contrast to the infinite hollow cylinder with finite susceptibility, for which exact magnetometric and fluxmetric factors are known \cite{PratCamps_2012}, see Sec. \ref{Sec.2D_circle}, and to the hollow sphere, for which the field and the exact factors are known in closed form \cite{PratCamps_2016}, see Sec. \ref{Sec.HollowSphere}. For a uniformly magnetized confocal shell the tensor is instead the difference of the tensors of the outer and the inner spheroid, see Sec. \ref{Sec.Properties}, and its magnetometric factor along the major axis is given exactly by Eq. \eqref{Eq.Ellipsoid_hollow_D}, from which the estimate of Eq. \eqref{Eq.HollowSpheroid} differs, e.g. $0.00730$ against the exact $0.00986$ for $a_e/b_e=10$ and $b_i/b_e=0.8$. Confocal hollow ellipsoids have also been treated in the context of magnetic shielding, see the references in Prat-Camps et al. \cite{PratCamps_2016}.

\subsection{Ellipsoid}
\label{Sec.Ellipsoid}
\begin{figure}[!ht]
\centering
\begin{minipage}[c]{0.52\linewidth}\centering
\begin{lrbox}{\geobox}
\begin{tikzpicture}[>=latex,font=\footnotesize,line cap=round,line join=round,
  x={(-0.866cm,-0.211cm)},y={(0.500cm,-0.366cm)},z={(0cm,0.906cm)}]
\def\ela{2.40}\def\elb{1.56}\def\elc{0.96}           
\def\elu{1.60}                                       
\def\eltau{47}                                       
\pgfmathsetmacro{\vx}{cos(25)*cos(60)}
\pgfmathsetmacro{\vy}{cos(25)*sin(60)}
\pgfmathsetmacro{\vz}{sin(25)}
\pgfmathsetmacro{\Mxx}{\ela*\ela*0.866*0.866+\elb*\elb*0.500*0.500}
\pgfmathsetmacro{\Mxy}{\ela*\ela*0.866*0.211-\elb*\elb*0.500*0.366}
\pgfmathsetmacro{\Myy}{\ela*\ela*0.211*0.211+\elb*\elb*0.366*0.366+\elc*\elc*0.906*0.906}
\pgfmathsetmacro{\Mrt}{sqrt(0.25*(\Mxx-\Myy)*(\Mxx-\Myy)+\Mxy*\Mxy)}
\pgfmathsetmacro{\sa}{sqrt(0.5*(\Mxx+\Myy)+\Mrt)}
\pgfmathsetmacro{\sb}{sqrt(0.5*(\Mxx+\Myy)-\Mrt)}
\pgfmathsetmacro{\sth}{0.5*atan2(2*\Mxy,\Mxx-\Myy)}
\pgfmathsetmacro{\uA}{\ela*\ela+\elu}
\pgfmathsetmacro{\uB}{\elb*\elb+\elu}
\pgfmathsetmacro{\uC}{\elc*\elc+\elu}
\pgfmathsetmacro{\Uxx}{\uA*0.866*0.866+\uB*0.500*0.500}
\pgfmathsetmacro{\Uxy}{\uA*0.866*0.211-\uB*0.500*0.366}
\pgfmathsetmacro{\Uyy}{\uA*0.211*0.211+\uB*0.366*0.366+\uC*0.906*0.906}
\pgfmathsetmacro{\Urt}{sqrt(0.25*(\Uxx-\Uyy)*(\Uxx-\Uyy)+\Uxy*\Uxy)}
\pgfmathsetmacro{\ua}{sqrt(0.5*(\Uxx+\Uyy)+\Urt)}
\pgfmathsetmacro{\ub}{sqrt(0.5*(\Uxx+\Uyy)-\Urt)}
\pgfmathsetmacro{\uth}{0.5*atan2(2*\Uxy,\Uxx-\Uyy)}
\pgfmathsetmacro{\mx}{cos(\eltau)/\ua*cos(\uth)-sin(\eltau)/\ub*sin(\uth)}
\pgfmathsetmacro{\my}{cos(\eltau)/\ua*sin(\uth)+sin(\eltau)/\ub*cos(\uth)}
\pgfmathsetmacro{\rx}{\uA*(-0.866*\mx-0.211*\my)}
\pgfmathsetmacro{\ry}{\uB*(0.500*\mx-0.366*\my)}
\pgfmathsetmacro{\rz}{\uC*0.906*\my}
\pgfmathsetmacro{\dxy}{atan2(\vy/\elb,\vx/\ela)}     
\pgfmathsetmacro{\dxz}{atan2(\vz/\elc,\vx/\ela)}     
\pgfmathsetmacro{\dyz}{atan2(\vz/\elc,\vy/\elb)}     
\fill[blue!12,rotate=\sth] (0,0) ellipse[x radius=\sa cm,y radius=\sb cm];
\draw[blue!30!gray!80,very thin] plot[domain={\dxz-90}:{\dxz+90},samples=61,variable=\s] ({\ela*cos(\s)},0,{\elc*sin(\s)});
\draw[blue!30!gray!80,very thin] plot[domain={\dyz-90}:{\dyz+90},samples=61,variable=\s] (0,{\elb*cos(\s)},{\elc*sin(\s)});
\draw plot[domain={\dxy-90}:{\dxy+90},samples=61,variable=\t] ({\ela*cos(\t)},{\elb*sin(\t)},0);
\draw[dashed] plot[domain={\dxy+90}:{\dxy+270},samples=61,variable=\t] ({\ela*cos(\t)},{\elb*sin(\t)},0);
\draw[thick,rotate=\sth] (0,0) ellipse[x radius=\sa cm,y radius=\sb cm];
\draw[dashed,gray,rotate=\uth] (0,0) ellipse[x radius=\ua cm,y radius=\ub cm];
\draw[dashed] (0,0,0) -- (\ela,0,0) node[pos=0.55,above=-1pt]{$a$};
\draw[dashed] (0,0,0) -- (0,\elb,0) node[pos=0.55,above right=-2pt]{$b$};
\draw[dashed] (0,0,0) -- (0,0,\elc) node[pos=0.45,left=-1pt]{$c$};
\draw[->] (\ela,0,0) -- (3.50,0,0) node[left]{$x$};
\draw[->] (0,\elb,0) -- (0,4.10,0) node[right]{$y$};
\draw[->] (0,0,\elc) -- (0,0,2.75) node[above]{$z$};
\fill (\rx,\ry,\rz) circle (1.2pt) node[above right=-1pt]{$\mathbf{r}$};
\end{tikzpicture}
\end{lrbox}\fitbox
\end{minipage}\hfill
\begin{minipage}[c]{0.44\linewidth}\centering
\includegraphics[width=\linewidth]{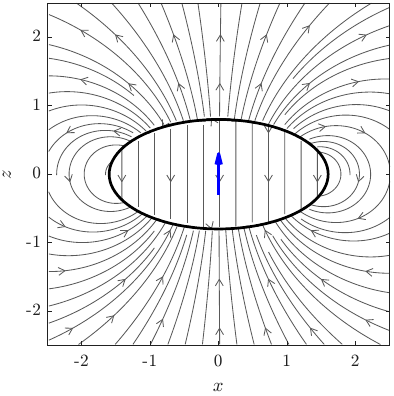}
\end{minipage}
\caption{Left, the general ellipsoid of Sec. \ref{Sec.Ellipsoid} with semi-axes $a\geq b\geq c$ along $x$, $y$ and $z$. The external field at $\mathbf{r}$ is expressed through the confocal ellipsoid passing through $\mathbf{r}$, shown dashed in grey, whose parameter $u$ is given in closed form in Sec. \ref{Sec.Ellipsoid_external}. The spheroids of Sec. \ref{Sec.Spheroid} are the cases $a=b$ and $b=c$. Right, field lines of $\mathbf{H}$ in the $xz$-plane of an ellipsoid with semi-axes $1.6$, $1.1$ and $0.8$ magnetized along $z$. The field is uniform inside.}
\label{Fig.Ellipsoid}
\end{figure}
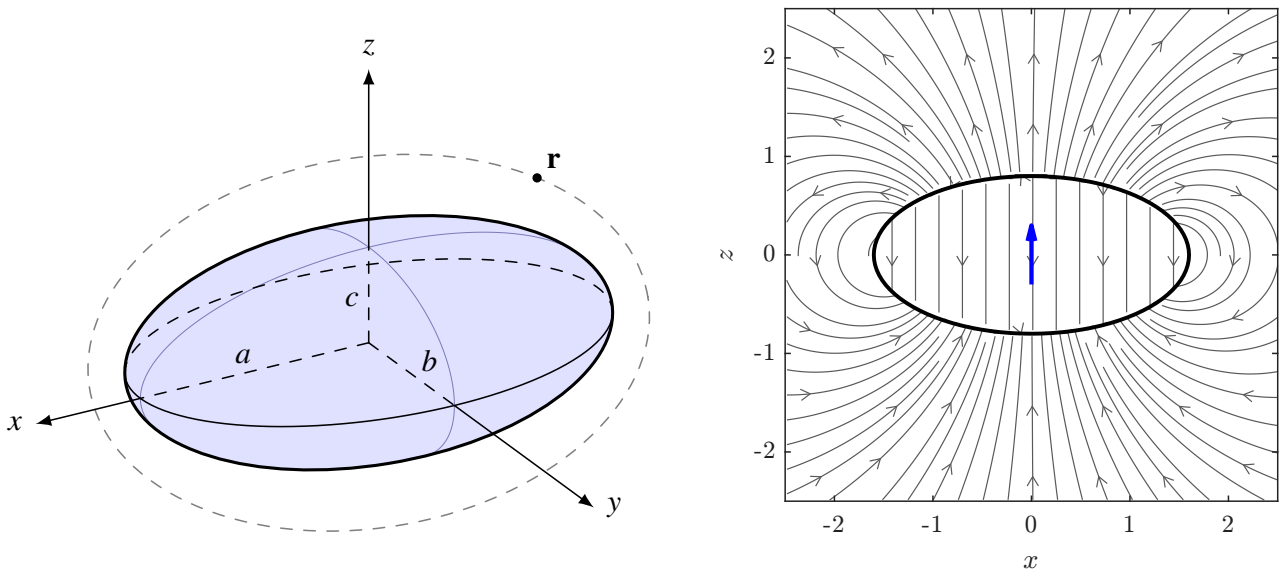

The most general body that is uniformly magnetized by a uniform applied field is the ellipsoid, whose geometry is shown in Fig. \ref{Fig.Ellipsoid}. This object is described by three semi-axes, termed $a$, $b$ and $c$ respectively, such that the form of the ellipsoid is given by
\begin{eqnarray}
\frac{x^2}{a^2}+\frac{y^2}{b^2}+\frac{z^2}{c^2}=1~.
\end{eqnarray}

\label{Sec.Ellipsoid_external}
The external field for the general case of an ellipsoid is given by \citet{Tejedor_1995} in Cartesian coordinates. The solution is given in terms of incomplete elliptic integrals of the first and second kind, as well as the solution of an equation to determine the focal elliptic coordinates of the specified point in Cartesian space.

For an observation point $(x,y,z)$ and the general ellipsoid centred at the origin, the starting point for obtaining the field at the observation point is the confocal parameter $u$, defined by
\begin{eqnarray}
\frac{x^2}{a^2+u}+\frac{y^2}{b^2+u}+\frac{z^2}{c^2+u}=1~.
\label{Eq.Ellipsoid_confocal}
\end{eqnarray}
This equation stems from determining the confocal ellipsoid that passes through $\mathbf{r}=(x,y,z)$, and the required root is the largest one, which is positive outside the ellipsoid and can be obtained in closed form as follows. Clearing the denominators turns Eq. \eqref{Eq.Ellipsoid_confocal} into the cubic
\begin{eqnarray}
u^3+p_2u^2+p_1u+p_0 = 0
\end{eqnarray}
with
\begin{eqnarray}
p_2 &=& a^2+b^2+c^2-x^2-y^2-z^2 \nonumber\\
p_1 &=& b^2c^2+a^2c^2+a^2b^2-(b^2+c^2)x^2 \nonumber\\
&&-(a^2+c^2)y^2-(a^2+b^2)z^2 \nonumber\\
p_0 &=& a^2b^2c^2-b^2c^2x^2-a^2c^2y^2-a^2b^2z^2~.
\end{eqnarray}
The three roots are real and lie in the intervals $[-a^2,-b^2]$, $[-b^2,-c^2]$ and $[-c^2,\infty)$, corresponding to the confocal hyperboloids of two sheets and of one sheet and the confocal ellipsoid through the observation point, so that the required root is always the largest, which is given in closed form by the trigonometric solution \cite{Takahashi_2017}
\begin{eqnarray}
u &=& 2\sqrt{-Q}\cos\left(\frac{1}{3}\n{acos}\frac{R}{\sqrt{-Q^3}}\right)-\frac{p_2}{3}\nonumber\\
Q &=& \frac{3p_1-p_2^2}{9},\qquad R=\frac{9p_1p_2-27p_0-2p_2^3}{54}~.
\label{Eq.Ellipsoid_cubic_root}
\end{eqnarray}

Let the modified distance be given by 
\begin{eqnarray}
r_u = \sqrt{(a^2+u)(b^2+u)(c^2+u)}
\end{eqnarray}

and the derivative of $u$ with respect to the Cartesian coordinate $r_i$, where $r_i$ denotes $x$, $y$ or $z$ and $s_i$ the corresponding semi-axis $a$, $b$ or $c$, is
\begin{eqnarray}
\frac{\partial u}{\partial r_i} &=& \frac{2r_i}{s_i^2+u}\left(\frac{x^2}{(a^2+u)^2}+\frac{y^2}{(b^2+u)^2}\right.\nonumber\\
&&\left.+\frac{z^2}{(c^2+u)^2}\right)^{-1}~.
\label{Eq.Ellipsoid_du}
\end{eqnarray}
The tensor further requires the three functions, here for $a>b>c$,
\begin{eqnarray}
A_x(u) &=& \frac{2}{\sqrt{a^2-c^2}(a^2-b^2)}\left[F(v|q)-E(v|q)\right] \nonumber \\
A_y(u) &=& \frac{2\sqrt{a^2-c^2}}{(a^2-b^2)(b^2-c^2)}E(v|q) \nonumber \\
    && - \frac{2}{(a^2-b^2)\sqrt{a^2-c^2}}F(v|q) \nonumber \\
    && - \frac{2}{b^2-c^2}\sqrt{\frac{u+c^2}{(u+a^2)(u+b^2)}} \nonumber \\
A_z(u) &=& -\frac{2}{\sqrt{a^2-c^2}(b^2-c^2)}E(v|q) \nonumber \\
    && +\frac{2}{b^2-c^2}\sqrt{\frac{u+b^2}{(u+a^2)(u+c^2)}}
\label{Eq.Ellipsoid_A_integrals}
\end{eqnarray}
where 
\begin{eqnarray}
v &=& \n{asin}\left(\sqrt{\frac{a^2-c^2}{a^2+u}}\right) \nonumber \\
q &=& \frac{a^2-b^2}{a^2-c^2}
\end{eqnarray}

We remark that the first term of $A_z$, which is negative, is printed with a positive sign in Eq. 40 of Takahashi and Oliveira \cite{Takahashi_2017}, where the function is termed $g_3$. With these the elements of the demagnetization tensor are
\begin{eqnarray}
N_{ij} = \frac{abc}{2}\left[A_i(u)\,\delta_{ij}-\frac{r_j}{(s_j^2+u)\,r_u}\frac{\partial u}{\partial r_i}\right]
\label{Eq.Ellipsoid_tensor}
\end{eqnarray}
where $\delta_{ij}$ is the Kronecker delta, so that the diagonal elements contain the functions $A_i$ while the off-diagonal elements contain only the derivative of $u$, and the tensor is symmetric since $\frac{r_j}{s_j^2+u}\frac{\partial u}{\partial r_i}$ is symmetric in $i$ and $j$ by Eq. \eqref{Eq.Ellipsoid_du}. Inside the ellipsoid, $u=0$ and $\partial u/\partial r_i=0$, so that the tensor is uniform and diagonal and equals the magnetometric tensor
\begin{eqnarray}
\mathbb{D} = \frac{abc}{2}\left[\begin{array}{ccc} A_x(0) & 0 & 0\\ 0 & A_y(0) & 0\\ 0 & 0 & A_z(0)\end{array}\right]~.
\label{Eq.Ellipsoid_D}
\end{eqnarray}
For spheroids the tensor reduces to Eqs. \eqref{Eq.Spheroid_oblate} and \eqref{Eq.Spheroid_prolate} of Sec. \ref{Sec.Spheroid}.

\label{Sec.Ellipsoid_potential}
The external tensor of Eq. \eqref{Eq.Ellipsoid_tensor} is, apart from the factor $-1/4\pi$, the Hessian of the Newtonian potential of the ellipsoid with unit charge density, cf. Eq. \eqref{Eq.N_surface_integral}, which Tejedor et al. \cite{Tejedor_1995} obtained by a variational method, as an alternative to the usual derivation due to Dirichlet. For a charge density $\rho$ this potential, with the factor $1/4\pi$ included, is, at any point in space,
\begin{eqnarray}
U(\mathbf{r}) &=& \frac{\rho abc}{4}\int_{u}^{\infty}\left(1-\frac{x^2}{a^2+\lambda}-\frac{y^2}{b^2+\lambda}-\frac{z^2}{c^2+\lambda}\right)\frac{d\lambda}{r_\lambda}\nonumber\\
r_\lambda &=& \sqrt{(a^2+\lambda)(b^2+\lambda)(c^2+\lambda)}
\label{Eq.Ellipsoid_newtonian}
\end{eqnarray}
with lower limit $u=0$ inside the ellipsoid and $u$ equal to the confocal parameter of Eq. \eqref{Eq.Ellipsoid_confocal} outside. The magnetic scalar potential of the uniformly magnetized ellipsoid follows as the potential of two such ellipsoids of opposite charge displaced by an infinitesimal vector $\delta\mathbf{r}$ along $\mathbf{M}$ with $\rho\,\delta\mathbf{r}=\mathbf{M}$, $\phi=-\delta\mathbf{r}\cdot\nabla U$, which gives the demagnetization vector of Eq. \eqref{Eq.demag_vector} as \cite{Tejedor_1995}
\begin{eqnarray}
\boldsymbol{\Psi} = \frac{abc}{2}\left[ \begin{array}{c} A_x(u)\,x \\ A_y(u)\,y \\ A_z(u)\,z \end{array} \right]
\label{Eq.Ellipsoid_potential}
\end{eqnarray}
with the functions $A_i(u)$ of Eq. \eqref{Eq.Ellipsoid_A_integrals}, again with $u=0$ inside and $u$ equal to the confocal parameter of Eq. \eqref{Eq.Ellipsoid_confocal} outside. 

Differentiating Eq. \eqref{Eq.Ellipsoid_potential} with respect to the coordinates, taking into account that $u$ depends on position, reproduces the external tensor of Eq. \eqref{Eq.Ellipsoid_tensor}. For spheroids the vector reduces to Eq. \eqref{Eq.Spheroid_potentials}. The vector potential of the uniformly magnetized ellipsoid, which is linear in the coordinates inside and involves the same elliptic integrals outside, was given by Marsh \cite{Marsh_1975} in the equivalent surface-current picture.

\subsubsection{Ellipsoid, demagnetization factors}
There has been significant scientific interest in obtaining the magnetic field of ellipsoids, especially the internal field, which is uniform. Maxwell states in \S 437 of his Treatise \cite{Maxwell_1873} that the case of an ellipsoid placed in a uniform field was solved by Poisson \cite{Poisson_1826b}. Maxwell's own presentation in \S 437 and \S 438 shows that the ellipsoid is uniformly magnetized and gives its demagnetization factors as integrals. The factors of the general $a>b>c$ ellipsoid were expressed through incomplete elliptic integrals, in a form suited for calculation, independently and simultaneously by Osborn \cite{Osborn_1945} and Stoner \cite{Stoner_1945}.

The simplest analytical expressions for the demagnetization factors of the ellipsoid are given by Beleggia et al. \cite{Beleggia_2006}, who define the aspect ratios
\begin{eqnarray}
\tau_a &=& c/a\nonumber \\
\tau_b &=& c/b
\end{eqnarray}
and with auxiliary functions
\begin{eqnarray}
k(\tau_a) &=& \n{asin}\left(\sqrt{1-\tau_a^{-2}}\right) \nonumber \\
m(\tau_a,\tau_b) &=& \frac{1-\tau_b^{-2}}{1-\tau_a^{-2}}
\end{eqnarray}
the demagnetization factors, which for the ellipsoid are the same whether defined at a point, as magnetometric or as fluxmetric factors because the internal field is uniform, are given by
\begin{eqnarray}
D_z &=& \frac{1}{\tau_a\tau_b}\frac{F(k|m)-E(k|m)}{m\;\sin^3(k)} \nonumber \\
D_x &=& D_z(1/\tau_a,\tau_b/\tau_a) \nonumber \\
D_y &=& D_z(\tau_a/\tau_b,1/\tau_b)
\label{Eq.Ellipsoid_factors}
\end{eqnarray}
where $F(k|m)$ and $E(k|m)$ are the incomplete elliptic integrals of Eq. \eqref{Eq.elliptic_incomplete} with amplitude $k$ and parameter $m$. The amplitude $k$ is real only for $\tau_a>1$, i.e. $c>a$. Since the expression for $D_x$ correspondingly requires $a>c$, at least one of the three factors always has an imaginary amplitude and follows from the same expressions only by analytic continuation, e.g. evaluated with complex arithmetic. The factors are more simply obtained from Eq. \eqref{Eq.Ellipsoid_D} with the axes labelled such that $a>b>c$.
The factors of the general ellipsoid as a single hypergeometric function of Appell type are given by Kraniotis and Leontaris \cite{Kraniotis_2013}. Their Eq. 86, the closed form for the prolate spheroid $a>b=c$, is printed without the factor $c/\sqrt{a^2-c^2}$ in front of the logarithm.

\subsubsection{Ellipsoid, linear material}
\label{Sec.Ellipsoid_linear}
An ellipsoid of linear material with susceptibility $\chi$ in a uniform applied field $\mathbf{H}_0$ is uniformly magnetized \cite{Maxwell_1873}, so that, exactly as for the elliptic cylinder of Eq. \eqref{Eq.2D_ellipse_linear}, the magnetization is $\mathbf{M}=\chi\left(\mathbb{I}+\chi\mathbb{D}\right)^{-1}\mathbf{H}_0$ with the magnetometric tensor of Eq. \eqref{Eq.Ellipsoid_D}, and the field outside follows from the external tensor of Eq. \eqref{Eq.Ellipsoid_tensor}. Osborn \cite{Osborn_1945} gives the corresponding internal field, $H_i=H_{0,i}/(1+N_i\chi_i)$, for an isotropic or principal-axis anisotropic susceptibility.

For hollow bodies with a uniform magnetization the field is the difference of the fields of the outer and inner body and the external tensor of a hollow ellipsoid with a similar, concentric hole follows directly from Sec. \ref{Sec.Ellipsoid_external}. The internal field in the material of such a hollow ellipsoid is, however, no longer uniform, since the external tensor of the inner ellipsoid varies with position. The field in the cavity is uniform, and it is zero when the hole is similar to and coaxial with the outer surface, since the tensor of Eq. \eqref{Eq.Ellipsoid_D} depends only on the ratios of the semi-axes, so that the inside tensors of the outer and the inner ellipsoid are then equal. The magnetometric tensor of the hollow ellipsoid is nevertheless known exactly. For an ellipsoid of volume $V_e$ with an ellipsoidal cavity of volume $V_i$, which may lie anywhere inside it and have any orientation, the magnetostatic energy obtained by Brown and Morrish \cite{Brown_1957} corresponds to
\begin{eqnarray}
\mathbb{D}_\n{shell} = \frac{\left(V_e-2V_i\right)\mathbb{D}_e+V_i\,\mathbb{D}_i}{V_e-V_i}
\label{Eq.Ellipsoid_hollow_D}
\end{eqnarray}
where $\mathbb{D}_e$ and $\mathbb{D}_i$ are the tensors of Eq. \eqref{Eq.Ellipsoid_D} of the outer and the inner ellipsoid, expressed in a common coordinate system. For a similar and coaxial cavity this gives $\mathbb{D}_\n{shell}=\mathbb{D}_e$, and for the hollow sphere the value $1/3$ of Eq. \eqref{Eq.Sphere_D}.

\subsection{Triangular prism, tetrahedron and general polyhedra}
\label{Sec.Triangle}
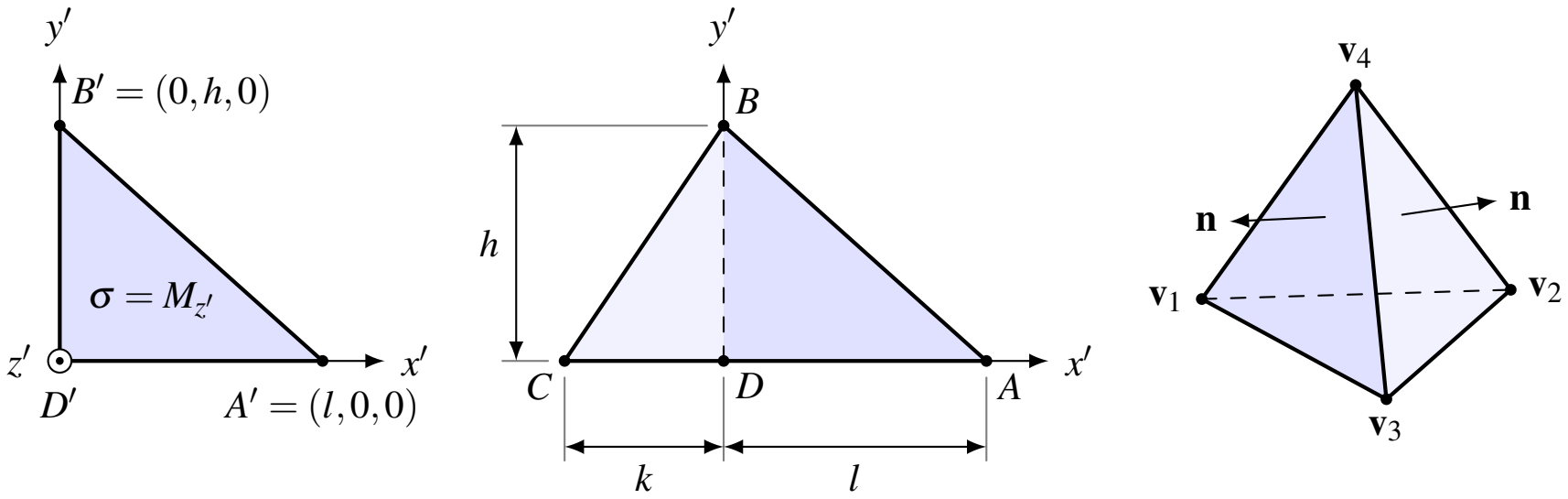
\begin{figure*}[!t]
\centering
\begin{tikzpicture}[>=latex,font=\footnotesize,line cap=round,line join=round]
\def\trl{1.90}                                       
\def\trh{1.70}                                       
\def\trk{1.15}                                       
%
\filldraw[thick,fill=blue!12] (0,0) -- (\trl,0) -- (0,\trh) -- cycle;
\draw[->] (\trl,0) -- ({\trl+0.45},0) node[right]{$x'$};
\draw[->] (0,\trh) -- (0,{\trh+0.45}) node[above]{$y'$};
\fill (\trl,0) circle (1.2pt) node[below=2pt]{$A'=(l,0,0)$};
\fill (0,\trh) circle (1.2pt) node[above right=-1pt]{$B'=(0,h,0)$};
\filldraw[fill=white] (0,0) circle (2.4pt);
\fill (0,0) circle (0.8pt);
\node[left=2pt] at (0,0) {$z'$};
\node[below=2pt] at (0,0) {$D'$};
\node[anchor=west] at (0.08,0.44) {$\sigma=M_{z'}$};
%
\begin{scope}[xshift=4.80cm]
\fill[blue!12] (0,0) -- (\trl,0) -- (0,\trh) -- cycle;
\fill[blue!5] (0,0) -- (-\trk,0) -- (0,\trh) -- cycle;
\draw[dashed] (0,0) -- (0,\trh);
\draw[thick] (-\trk,0) -- (\trl,0) -- (0,\trh) -- cycle;
\draw[->] (\trl,0) -- ({\trl+0.45},0) node[right]{$x'$};
\draw[->] (0,\trh) -- (0,{\trh+0.45}) node[above]{$y'$};
\fill (0,0) circle (1.2pt) node[below right=-1pt]{$D$};
\fill (\trl,0) circle (1.2pt) node[below right=-1pt]{$A$};
\fill (-\trk,0) circle (1.2pt) node[below left=-1pt]{$C$};
\fill (0,\trh) circle (1.2pt) node[above right=-1pt]{$B$};
\draw[gray] (-\trk,-0.12) -- (-\trk,-0.72);
\draw[gray] (0,-0.12) -- (0,-0.72);
\draw[gray] (\trl,-0.12) -- (\trl,-0.72);
\draw[<->] (-\trk,-0.62) -- (0,-0.62) node[midway,below]{$k$};
\draw[<->] (0,-0.62) -- (\trl,-0.62) node[midway,below]{$l$};
\draw[gray] ({-\trk-0.12},0) -- ({-\trk-0.45},0);
\draw[gray] (-0.12,\trh) -- ({-\trk-0.45},\trh);
\draw[<->] ({-\trk-0.35},0) -- ({-\trk-0.35},\trh) node[midway,left]{$h$};
\end{scope}
%
\begin{scope}[shift={(9.45cm,0.25cm)},x={(-0.866cm,-0.211cm)},y={(0.500cm,-0.366cm)},z={(0cm,0.906cm)}]
\def\tAx{0.80}\def\tAy{-1.00}\def\tAz{0.00}          
\def\tBx{-1.00}\def\tBy{0.35}\def\tBz{0.20}          
\def\tCx{0.50}\def\tCy{1.15}\def\tCz{0.00}           
\def\tDx{0.15}\def\tDy{0.10}\def\tDz{2.00}           
\def\tnl{0.90}                                       
\coordinate (v1) at (\tAx,\tAy,\tAz);
\coordinate (v2) at (\tBx,\tBy,\tBz);
\coordinate (v3) at (\tCx,\tCy,\tCz);
\coordinate (v4) at (\tDx,\tDy,\tDz);
\fill[blue!12] (v1) -- (v3) -- (v4) -- cycle;
\fill[blue!5] (v2) -- (v4) -- (v3) -- cycle;
\draw[dashed] (v1) -- (v2);
\draw[thick] (v1) -- (v3) -- (v2) -- (v4) -- cycle;
\draw[thick] (v3) -- (v4);
\fill (v1) circle (1.2pt) node[left]{$\mathbf{v}_1$};
\fill (v2) circle (1.2pt) node[right]{$\mathbf{v}_2$};
\fill (v3) circle (1.2pt) node[below]{$\mathbf{v}_3$};
\fill (v4) circle (1.2pt) node[above]{$\mathbf{v}_4$};
\foreach \px/\py/\pz/\qx/\qy/\qz/\rx/\ry/\rz/\side in {%
  \tAx/\tAy/\tAz/\tCx/\tCy/\tCz/\tDx/\tDy/\tDz/left,%
  \tCx/\tCy/\tCz/\tBx/\tBy/\tBz/\tDx/\tDy/\tDz/right}{
  \pgfmathsetmacro{\tux}{\qx-(\px)}\pgfmathsetmacro{\tuy}{\qy-(\py)}\pgfmathsetmacro{\tuz}{\qz-(\pz)}
  \pgfmathsetmacro{\twx}{\rx-(\px)}\pgfmathsetmacro{\twy}{\ry-(\py)}\pgfmathsetmacro{\twz}{\rz-(\pz)}
  \pgfmathsetmacro{\tnx}{\tuy*\twz-\tuz*\twy}
  \pgfmathsetmacro{\tny}{\tuz*\twx-\tux*\twz}
  \pgfmathsetmacro{\tnz}{\tux*\twy-\tuy*\twx}
  \pgfmathsetmacro{\tnn}{\tnl/sqrt(\tnx*\tnx+\tny*\tny+\tnz*\tnz)}
  \draw[->] ({(\px+\qx+2*\rx)/4},{(\py+\qy+2*\ry)/4},{(\pz+\qz+2*\rz)/4})
    -- ++({\tnx*\tnn},{\tny*\tnn},{\tnz*\tnn}) node[\side=-1pt]{$\mathbf{n}$};}
\end{scope}
\end{tikzpicture}
\caption{Left, the uniformly charged right triangle in its local frame of Sec. \ref{Sec.Triangle}, with the right angle at $D'$, the legs $l$ and $h$ along $x'$ and $y'$, and $z'$ out of the page. Middle, a general triangle $ABC$ split by the altitude from $B$ into the two right triangles $ABD$ and $CBD$ of leg lengths $l$ and $k$. Right, a tetrahedron with vertices $\mathbf{v}_1$ to $\mathbf{v}_4$ assembled from four such faces. The outward normals $\mathbf{n}$ of the two visible faces are shown, and the hidden edge is dashed.}
\label{Fig.Triangle}
\end{figure*}

The field of any uniformly magnetized polyhedron is the sum of the fields of its faces, each carrying the uniform surface charge $\sigma=\mathbf{M}\cdot\mathbf{n}$, and any polygonal face can be divided into triangles. The uniformly charged triangle is therefore the fundamental building block from which the demagnetization tensor of any polyhedron can be assembled, including the triangular prism, the pyramid, the frustum, the tetrahedron and, through triangulation, the discretization of arbitrarily shaped bodies. The geometry considered is shown in Fig. \ref{Fig.Triangle}. The axial magnetometric factor of the equilateral triangular prism was obtained by Moskowitz and Della Torre \cite{Moskowitz_1966} from inductance values of polygonal coils, and the tetrahedron was treated in Fourier space by Beleggia and De Graef \cite{Beleggia_2003}. Tang et al. \cite{Tang_2005} considered the equilateral triangular prism but avoided the charged triangular end faces by using the symmetry of the prism and the trace rule, as discussed below. Janssen et al. \cite{Janssen_2010} gave the field of a uniformly charged right triangle for use in permanent magnet actuators, with one component expressed through an intermediate quantity that becomes imaginary, and Nielsen, Insinga and Bj{\o}rk \cite{Nielsen_2019} derived the complete tensor of the charged right triangle in real closed form, together with the assembly of general triangles and of the tetrahedron, which we follow here. In Fourier space the shape amplitude of any polyhedron is known in closed form \cite{Beleggia_2003,Tandon_2004}, but the real-space tensor must then be obtained by numerical inversion. Closed-form expressions for the field and vector potential of uniformly magnetized polyhedra have also been given by Fabbri \cite{Fabbri_2008}, Rubeck et al. \cite{Rubeck_2013} and, in the geophysical literature, by Guptasarma and Singh \cite{Guptasarma_1999}.

A face is a building block that is rotated and translated into its place in a polyhedron and its tensor is therefore given in a local coordinate system attached to the face. This local system is denoted by primes throughout this section, to distinguish it from the global coordinate system $(x,y,z)$ used elsewhere in this review. Consider a right triangle in the plane $z'=0$ of the local system $(x',y',z')$, with the right angle at the origin $D'=(0,0,0)$ and the other vertices at $A'=(l,0,0)$ and $B'=(0,h,0)$, carrying the uniform charge $\sigma=M_{z'}$, i.e. the component of the magnetization along the face normal. Only the third column of the demagnetization tensor is non-zero and its three elements at the field point $(x',y',z')$ are \cite{Nielsen_2019}
\begin{eqnarray}
\mathbb{N}' = \frac{1}{4\pi}\left[\begin{array}{ccc} 0 & 0 & \mathcal{A}(h)-\mathcal{A}(0)-\mathcal{B}(h)+\mathcal{B}(0)\\ 0 & 0 & \mathcal{C}(l)-\mathcal{C}(0)-\mathcal{D}(l)+\mathcal{D}(0)\\ 0 & 0 & \mathcal{E}(l)-\mathcal{E}(0)-\mathcal{F}(l)+\mathcal{F}(0)\end{array}\right]
\label{Eq.Triangle_tensor}
\end{eqnarray}
where the six functions, which depend on the field point and on the running coordinate $\eta$ along the leg of length $h$ or $\xi$ along the leg of length $l$, are
\begin{eqnarray}
\mathcal{A}(\eta) &=& \frac{h}{\sqrt{h^2+l^2}}\n{atanh}\left[\frac{l^2-lx'+hy'-h\eta(1+l^2/h^2)}{\sqrt{h^2+l^2}}\right.\nonumber\\
&&\left.\times\Bigl((x'-l)^2+y'^2-2(l^2-lx'+hy')\eta/h\right.\nonumber\\
&&\left.+\eta^2\left(1+l^2/h^2\right)+z'^2\Bigr)^{-1/2}\right] \nonumber\\
\mathcal{B}(\eta) &=& \n{atanh}\frac{y'-\eta}{\sqrt{x'^2+(y'-\eta)^2+z'^2}} \nonumber\\
\mathcal{C}(\xi) &=& \frac{l}{\sqrt{h^2+l^2}}\n{atanh}\left[\frac{h^2-hy'+lx'-l\xi(1+h^2/l^2)}{\sqrt{h^2+l^2}}\right.\nonumber\\
&&\left.\times\Bigl((y'-h)^2+x'^2-2(h^2+lx'-hy')\xi/l\right.\nonumber\\
&&\left.+\xi^2\left(1+h^2/l^2\right)+z'^2\Bigr)^{-1/2}\right] \nonumber\\
\mathcal{D}(\xi) &=& \n{atanh}\frac{x'-\xi}{\sqrt{(x'-\xi)^2+y'^2+z'^2}} \nonumber\\
\mathcal{E}(\xi) &=& \atan\left[\frac{\begin{gathered}x'(h-y')-\xi\left[h\left(1-x'/l\right)-y'\right]\\-h(x'^2+z'^2)/l\end{gathered}}{z'}\right.\nonumber\\
&&\left.\times\Bigl((y'-h)^2+x'^2+\xi^2\left(1+h^2/l^2\right)\right.\nonumber\\
&&\left.-2(h^2+lx'-hy')\xi/l+z'^2\Bigr)^{-1/2}\right] \nonumber\\
\mathcal{F}(\xi) &=& -\atan\frac{(x'-\xi)y'}{z'\sqrt{(x'-\xi)^2+y'^2+z'^2}}~.
\label{Eq.Triangle_functions}
\end{eqnarray}
The expressions are valid inside and outside the body, but are indeterminate on the three lines through the sides of the triangle, i.e. the $x'$-axis, the $y'$-axis and the line through $A'$ and $B'$. On these lines the field itself is finite, except on the sides of the triangle, where the components parallel to the face diverge logarithmically with the distance to the side, as for any uniformly charged polygon, and where the normal component of the field jumps by $M_{z'}$ across the face. We find in the present work that a numerical evaluation on the line through $A'$ and $B'$ does not always fail but can, depending on rounding, return a finite value that is wrong, and that close to the three lines the expressions lose accuracy through cancellation, with errors of the order of $10^{-5}$ at a distance of $10^{-6}$ for sides of order unity in double precision. A small offset in $z'$, as proposed by Nielsen et al. \cite{Nielsen_2019}, is therefore not a safe remedy.

\label{Sec.Triangle_limits}
An alternative form that is regular on these lines, and that applies directly to a triangle of any shape without splitting it into right triangles, is the classical expression for a uniformly charged polygon as a solid angle and a sum over its edges \cite{Guptasarma_1999,Fabbri_2008},
\begin{eqnarray}
N_{iz'}(\mathbf{r}) &=& -\frac{1}{4\pi}\left[\mathrm{sign}(z')\,\Omega(\mathbf{r})\,\delta_{iz'}+\sum_{e}\nu_{e,i}\ln\frac{s_{e,2}+\rho_{e,2}}{s_{e,1}+\rho_{e,1}}\right] \nonumber\\
\Omega &=& 2\,\n{atan2}\left(|\mathbf{r}_1\cdot(\mathbf{r}_2\times\mathbf{r}_3)|,\ \rho_1\rho_2\rho_3+(\mathbf{r}_1\cdot\mathbf{r}_2)\rho_3\right. \nonumber\\
&&\left.+(\mathbf{r}_1\cdot\mathbf{r}_3)\rho_2+(\mathbf{r}_2\cdot\mathbf{r}_3)\rho_1\right)
\label{Eq.Triangle_geometric}
\end{eqnarray}
where the edge $e$ runs from the vertex $\mathbf{P}_{e,1}$ to the vertex $\mathbf{P}_{e,2}$ counterclockwise around the face normal with the unit tangent $\hat{\mathbf{t}}_e$, $\boldsymbol{\nu}_e=\hat{\mathbf{t}}_e\times\hat{\mathbf{z}}'$ is the in-plane outward normal of the edge, $\rho_{e,k}=|\mathbf{r}-\mathbf{P}_{e,k}|$ and $s_{e,k}=(\mathbf{P}_{e,k}-\mathbf{r})\cdot\hat{\mathbf{t}}_e$. The solid angle $\Omega$ subtended by the face is given by the formula of Van Oosterom and Strackee \cite{VanOosterom_1983}, with $\mathbf{r}_k$ the vectors from the field point to the three vertices and $\rho_k$ their lengths, where the two-argument arctangent $\n{atan2}(y,x)$ places $\Omega/2$ in $[0,\pi)$, as the second argument is negative for field points close to the face. Where $s_{e,1}+\rho_{e,1}$ vanishes, the equivalent form $\ln[(\rho_{e,1}-s_{e,1})/(\rho_{e,2}-s_{e,2})]$ of the edge term is used. In this form the tensor is singular only on the sides of the face, where the in-plane components diverge logarithmically, and on the face itself $N_{z'z'}\rightarrow\mp1/2$ for $z'\rightarrow0^\pm$, so that the normal field jumps by $M_{z'}$ across the face. We have verified that Eqs. \eqref{Eq.Triangle_tensor} and \eqref{Eq.Triangle_geometric} agree to machine precision. We remark that the special case of Eq. 6 of Guptasarma and Singh \cite{Guptasarma_1999} for a vanishing $s_{e,1}+\rho_{e,1}$ is printed with the inverse of the argument of the logarithm, which reverses the sign of the edge term.

To obtain the point demagnetization tensor for a general triangle $ABC$, this is split into two right triangles by the altitude from the vertex $B$ with the largest angle onto the opposite side at the point $D$, which guarantees that $D$ lies on the side $AC$. In the local frame with $D$ at the origin and $A=(l,0,0)$, $B=(0,h,0)$ and $C=(-k,0,0)$, the contribution of the second right triangle $CBD$ is obtained from Eqs. \eqref{Eq.Triangle_tensor} and \eqref{Eq.Triangle_functions} with $l$ replaced by $k$ by mirroring the field point, $x'\rightarrow-x'$, which leaves $N_{y'z'}$ and $N_{z'z'}$ unchanged and reverses the sign of $N_{x'z'}$. The total field of the face is the sum of the two contributions. For a triangle with vertices $\mathbf{v}_1$, $\mathbf{v}_2$, $\mathbf{v}_3$ in the global frame, with $\mathbf{v}_2$ the vertex at the largest angle, the local basis vectors are $\hat{\mathbf{e}}_{x'}=(\mathbf{v}_1-\mathbf{v}_3)/|\mathbf{v}_1-\mathbf{v}_3|$, $\hat{\mathbf{e}}_{z'}=(\mathbf{v}_1-\mathbf{v}_3)\times(\mathbf{v}_2-\mathbf{v}_3)/|(\mathbf{v}_1-\mathbf{v}_3)\times(\mathbf{v}_2-\mathbf{v}_3)|$ and $\hat{\mathbf{e}}_{y'}=\hat{\mathbf{e}}_{z'}\times\hat{\mathbf{e}}_{x'}$, which form the columns of the orthogonal matrix $\mathbb{P}$, and the foot of the altitude is
\begin{eqnarray}
\mathbf{D} = \mathbf{v}_3+(\mathbf{v}_1-\mathbf{v}_3)\frac{|\mathbf{v}_1-\mathbf{v}_3|^2+|\mathbf{v}_2-\mathbf{v}_3|^2-|\mathbf{v}_2-\mathbf{v}_1|^2}{2|\mathbf{v}_1-\mathbf{v}_3|^2}~.
\end{eqnarray}
The field of the arbitrarily positioned and oriented face is then \cite{Nielsen_2019}
\begin{eqnarray}
\mathbf{H}(\mathbf{r}) = -\mathbb{P}\,\mathbb{N}'\!\left(\mathbb{P}^{T}(\mathbf{r}-\mathbf{D})\right)\mathbb{P}^{T}\mathbf{M}
\label{Eq.Triangle_global}
\end{eqnarray}
where $\mathbb{N}'$ is the local tensor of Eq. \eqref{Eq.Triangle_tensor}. The tensor of a tetrahedron with vertices $\mathbf{v}_1,\ldots,\mathbf{v}_4$ is the sum of the contributions of its four faces, where the normal of each face must point outwards. The three vertices of each face are first ordered so that $\mathbf{v}_2$ is the vertex at its largest angle. With $\mathbf{v}_4$ the remaining vertex of the tetrahedron, the normal of the face $\mathbf{v}_1\mathbf{v}_2\mathbf{v}_3$ then points outwards if $[(\mathbf{v}_1-\mathbf{v}_3)\times(\mathbf{v}_2-\mathbf{v}_3)]\cdot(\mathbf{v}_4-\mathbf{v}_3)<0$, and otherwise $\mathbf{v}_1$ and $\mathbf{v}_3$ are interchanged, which leaves $\mathbf{v}_2$ in place \cite{Nielsen_2019}. We remark that in the paper of Nielsen et al. \cite{Nielsen_2019} the element $N_{x'z'}$ of the second right triangle, Eq. 15, is printed without the mirroring $x'\rightarrow-x'$ of the field point. Additionally, the normal vector and the second and third basis vectors of Eq. 20 of that reference are normalized with $|\mathbf{v}_1-\mathbf{v}_3||\mathbf{v}_2-\mathbf{v}_3|$ in place of $|(\mathbf{v}_1-\mathbf{v}_3)\times(\mathbf{v}_2-\mathbf{v}_3)|$, so that they are not of unit length. The faces of the tetrahedron are obtained there by a cyclic permutation of the vertices, which does not in general place the largest angle of a face at its middle vertex, so that the vertices must be reordered as described above. The statement of that reference that $N_{z'z'}$ vanishes in the plane of the triangle holds outside the triangle only. In its figures the labels $A'$ and $B'$ of Fig. 1 are interchanged, the triangle of Fig. 2 is drawn with its largest angle at $A$ where the text assumes it at $B$, and the arrows of the $x$- and $y$-axes of Fig. 3 point in the negative directions of these axes.

\subsubsection{Polyhedra, demagnetization factors}
By the symmetry theorem of Moskowitz and Della Torre \cite{Moskowitz_1966}, the magnetometric tensor of the regular tetrahedron, the cube and all other Platonic and Archimedean solids is $\mathbb{D}=\mathbb{I}/3$, so that their magnetostatic energy is independent of the direction of magnetization \cite{Beleggia_2003,Sakurai_2007}. 
\begin{figure}[!ht]
\centering
\begin{minipage}[c]{0.52\linewidth}\centering
\begin{lrbox}{\geobox}
\begin{tikzpicture}[>=latex,font=\footnotesize,line cap=round,line join=round,
  x={(-0.259cm,-0.408cm)},y={(0.966cm,-0.109cm)},z={(0cm,0.906cm)}]
\def\tpa{1.70}                                       
\def\tpc{1.02}                                       
\def\tpd{0.40}                                       
\pgfmathsetmacro{\tpr}{2*\tpa/sqrt(3)}               
\pgfmathsetmacro{\tph}{\tpa/sqrt(3)}                 
\coordinate (O) at (0,0,0);
\fill[blue!12] (-\tph,-\tpa,-\tpc) -- (\tpr,0,-\tpc) -- (-\tph,\tpa,-\tpc) -- (-\tph,\tpa,\tpc) -- (\tpr,0,\tpc) -- (-\tph,-\tpa,\tpc) -- cycle;
\filldraw[thick,fill=blue!5] (\tpr,0,\tpc) -- (-\tph,\tpa,\tpc) -- (-\tph,-\tpa,\tpc) -- cycle;
\draw[thick] (-\tph,-\tpa,\tpc) -- (-\tph,-\tpa,-\tpc) -- (\tpr,0,-\tpc) -- (-\tph,\tpa,-\tpc) -- (-\tph,\tpa,\tpc);
\draw[thick] (\tpr,0,-\tpc) -- (\tpr,0,\tpc);
\draw[dashed] (-\tph,-\tpa,-\tpc) -- (-\tph,\tpa,-\tpc);
\draw[dashed] (O) -- (\tpr,0,0);
\draw[dashed] (O) -- (0,{2*\tpa/3},0);
\draw[dashed] (O) -- (0,0,\tpc);
\draw[->] (\tpr,0,0) -- ({\tpr+2.6},0,0) node[left]{$x$};
\draw[->] (0,{2*\tpa/3},0) -- (0,{\tpa+1.3},0) node[right]{$y$};
\draw[->] (0,0,\tpc) -- (0,0,{\tpc+1.25}) node[above]{$z$};
\draw[gray] (\tpr,0,{-\tpc-0.12}) -- (\tpr,0,{-\tpc-\tpd-0.12});
\draw[gray] (-\tph,\tpa,{-\tpc-0.12}) -- (-\tph,\tpa,{-\tpc-\tpd-0.12});
\draw[<->] (\tpr,0,{-\tpc-\tpd}) -- (-\tph,\tpa,{-\tpc-\tpd}) node[midway,below]{$2a$};
\draw[gray] ($(-\tph,-\tpa,\tpc)+(0.259*0.12,-0.966*0.12,0)$) -- ++(0.259*0.88,-0.966*0.88,0);
\draw[gray] ($(-\tph,-\tpa,-\tpc)+(0.259*0.12,-0.966*0.12,0)$) -- ++(0.259*0.88,-0.966*0.88,0);
\draw[<->] ($(-\tph,-\tpa,-\tpc)+(0.259*0.8,-0.966*0.8,0)$) -- ($(-\tph,-\tpa,\tpc)+(0.259*0.8,-0.966*0.8,0)$) node[midway,left]{$2c$};
\end{tikzpicture}
\end{lrbox}\fitbox
\end{minipage}\hfill
\begin{minipage}[c]{0.44\linewidth}\centering
\includegraphics[width=\linewidth]{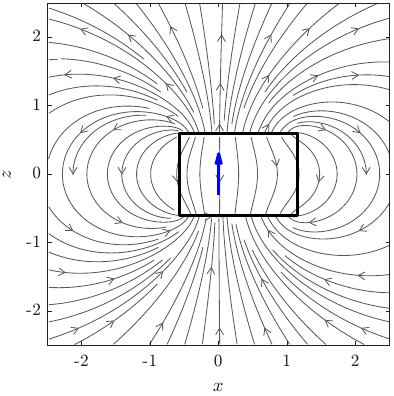}
\end{minipage}
\caption{Left, the equilateral triangular prism of Sec. \ref{Sec.Triangle} with side $2a$, height $2c$ and the three-fold axis along $z$ through the centroid, with aspect ratio $\tau=c/a$. Hidden edges are dashed. Right, field lines of $\mathbf{H}$ for $\tau=0.6$ magnetized along $z$, in the symmetry plane $y=0$ that contains one vertex of the triangle on the positive $x$-axis.}
\label{Fig.TriangularPrism}
\end{figure}
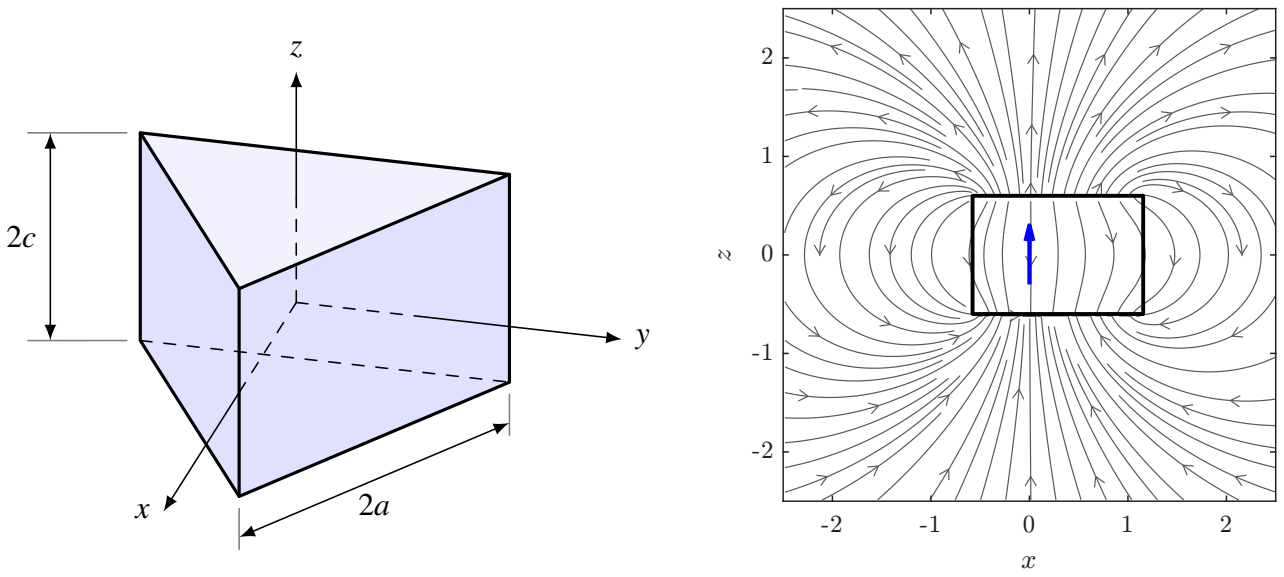


For a prism with an equilateral triangular cross section of side $2a$ and height $2c$, with aspect ratio $\tau=c/a$ and the three-fold axis along $z$, as shown in Fig. \ref{Fig.TriangularPrism}, the magnetometric tensor is diagonal with $D_x=D_y=(1-D_z)/2$ \cite{Moskowitz_1966,Tang_2005}. Tang et al. \cite{Tang_2005} obtained the point tensor on the three-fold axis from the three rectangular side faces alone, using the trace rule to obtain $N_{zz}=1-2N_{xx}$ inside and $N_{zz}=-2N_{xx}$ outside, and tabulated magnetometric factors by Monte Carlo integration. Using the closed-form tensor of the charged triangle, Eq. \eqref{Eq.Triangle_tensor}, we have computed $D_z$ directly as the volume average of the field of the two triangular end faces. For $\tau=1$ we find $D_z=0.2387$, compared with $1/3$ for the square prism of side $2a$ and the same height from Eq. \eqref{Eq.Aharoni_square}, and $D_z$ of the triangular prism is smaller than that of the square prism of the same height for all $\tau$, as expected since the triangle is the smaller cross section. The prism is magnetostatically isotropic, i.e. its magnetometric tensor is $\mathbb{D}=\mathbb{I}/3$, for the aspect ratio $\tau=0.6252$. This agrees to the four digits given with the isotropic aspect ratio obtained by Sakurai et al. \cite{Sakurai_2007} as the aspect ratio for which the magnetostatic energy, and hence the magnetometric factor, is independent of the direction of magnetization. The values tabulated by Tang et al. \cite{Tang_2005} are considerably larger, e.g. $0.4085$ instead of $0.2387$ for $\tau=1$, and place the isotropic aspect ratio at $\tau\approx1.5$. They appear to be in error. We find in the present work that Eqs. 13 to 15 of Tang et al. \cite{Tang_2005}, averaged over the volume of the prism, reproduce the values given here, so that the discrepancy lies in the numerical evaluation and not in the expressions. Sakurai et al. \cite{Sakurai_2007} give the corresponding isotropic aspect ratios, for which $\mathbb{D}=\mathbb{I}/3$, also for the square, pentagonal and hexagonal prisms, which with $\tau=c/a$ the ratio of the height $2c$ to the edge $2a$ of the cross section are $\tau=1$, the cube, $\tau=1.3287$ and $\tau=1.6405$.

\subsection{Rectangular Prism}
\label{Sec.Prism}
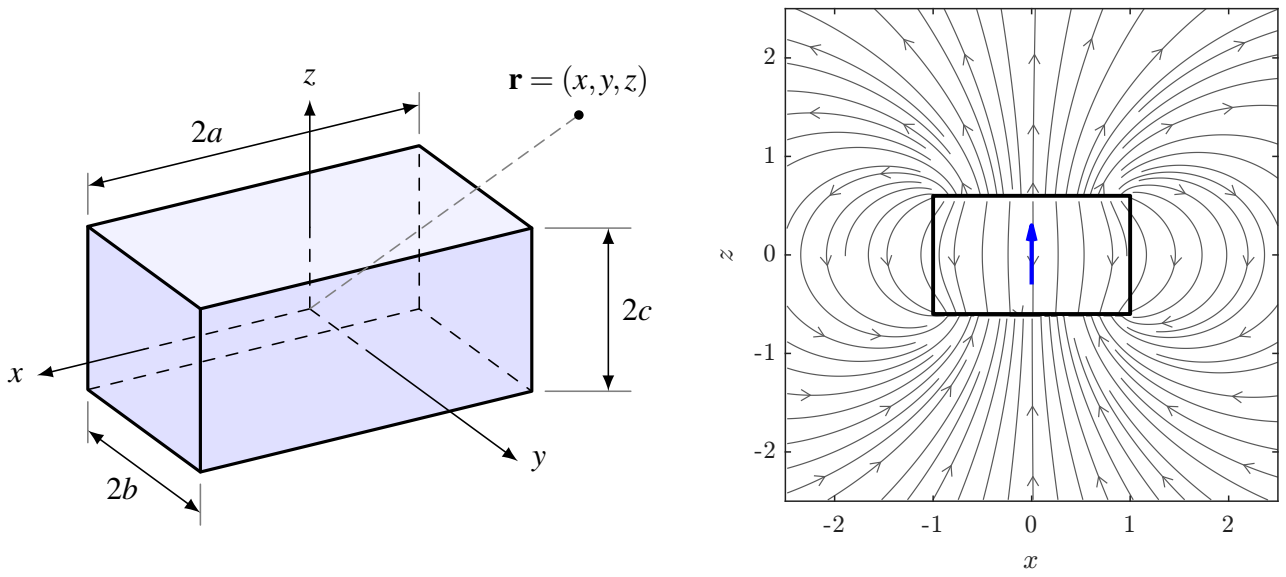
\begin{figure}[!ht]
\centering
\begin{minipage}[c]{0.52\linewidth}\centering
\begin{lrbox}{\geobox}
\begin{tikzpicture}[>=latex,font=\footnotesize,line cap=round,line join=round,
  x={(-0.866cm,-0.211cm)},y={(0.500cm,-0.366cm)},z={(0cm,0.906cm)}]
\def\pra{1.70}                                       
\def\prb{1.00}                                       
\def\prc{0.80}                                       
\def\prd{0.40}                                       
\coordinate (O) at (0,0,0);
\coordinate (P) at (-1.75,1.75,2.20);                
\fill[blue!12] (\pra,-\prb,-\prc) -- (\pra,\prb,-\prc) -- (\pra,\prb,\prc) -- (\pra,-\prb,\prc) -- cycle;
\fill[blue!12] (\pra,\prb,-\prc) -- (-\pra,\prb,-\prc) -- (-\pra,\prb,\prc) -- (\pra,\prb,\prc) -- cycle;
\filldraw[thick,fill=blue!5] (\pra,-\prb,\prc) -- (\pra,\prb,\prc) -- (-\pra,\prb,\prc) -- (-\pra,-\prb,\prc) -- cycle;
\draw[thick] (\pra,-\prb,\prc) -- (\pra,-\prb,-\prc) -- (\pra,\prb,-\prc) -- (-\pra,\prb,-\prc) -- (-\pra,\prb,\prc);
\draw[thick] (\pra,\prb,-\prc) -- (\pra,\prb,\prc);
\draw[dashed] (\pra,-\prb,-\prc) -- (-\pra,-\prb,-\prc) -- (-\pra,\prb,-\prc);
\draw[dashed] (-\pra,-\prb,-\prc) -- (-\pra,-\prb,\prc);
\draw[dashed] (O) -- (\pra,0,0);
\draw[dashed] (O) -- (0,\prb,0);
\draw[dashed] (O) -- (0,0,\prc);
\draw[->] (\pra,0,0) -- ({\pra+1.10},0,0) node[left]{$x$};
\draw[->] (0,\prb,0) -- (0,{\prb+2.70},0) node[right]{$y$};
\draw[->] (0,0,\prc) -- (0,0,{\prc+1.25}) node[above]{$z$};
\draw[gray] (\pra,-\prb,{\prc+0.12}) -- (\pra,-\prb,{\prc+\prd+0.12});
\draw[gray] (-\pra,-\prb,{\prc+0.12}) -- (-\pra,-\prb,{\prc+\prd+0.12});
\draw[<->] (\pra,-\prb,{\prc+\prd}) -- (-\pra,-\prb,{\prc+\prd}) node[pos=0.36,above]{$2a$};
\draw[gray] (\pra,-\prb,{-\prc-0.12}) -- (\pra,-\prb,{-\prc-\prd-0.12});
\draw[gray] (\pra,\prb,{-\prc-0.12}) -- (\pra,\prb,{-\prc-\prd-0.12});
\draw[<->] (\pra,-\prb,{-\prc-\prd}) -- (\pra,\prb,{-\prc-\prd}) node[midway,below left=-2pt]{$2b$};
\draw[gray] ($(-\pra,\prb,\prc)+(-0.866*0.12,0.5*0.12,0)$) -- ++(-0.866*0.76,0.5*0.76,0);
\draw[gray] ($(-\pra,\prb,-\prc)+(-0.866*0.12,0.5*0.12,0)$) -- ++(-0.866*0.76,0.5*0.76,0);
\draw[<->] ($(-\pra,\prb,-\prc)+(-0.866*0.68,0.5*0.68,0)$) -- ($(-\pra,\prb,\prc)+(-0.866*0.68,0.5*0.68,0)$) node[midway,right]{$2c$};
\draw[densely dashed,gray] (O) -- (P);
\fill (P) circle (1.2pt) node[above=1pt]{$\mathbf{r}=(x,y,z)$};
\end{tikzpicture}
\end{lrbox}\fitbox
\end{minipage}\hfill
\begin{minipage}[c]{0.44\linewidth}\centering
\includegraphics[width=\linewidth]{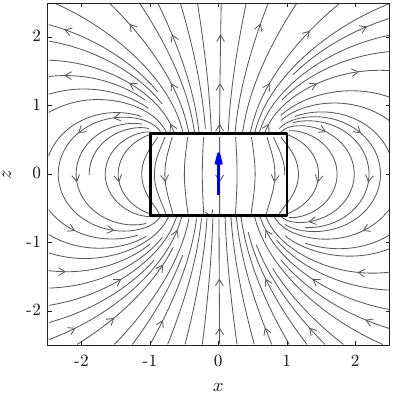}
\end{minipage}
\caption{Left, the rectangular prism centred at the origin with side lengths $2a$, $2b$ and $2c$ along $x$, $y$ and $z$, and the observation point $\mathbf{r}$. Hidden edges are dashed. Right, field lines of $\mathbf{H}$ in the $xz$-plane for $a=1$, $b=0.8$ and $c=0.6$ and a magnetization along $z$.}
\label{Fig.Prism}
\end{figure}


Rectangular prisms are of fundamental interest in magnetism, both because macroscopic magnets are very often rectangular in shape, and because the rectangular prism is the natural cell of a Cartesian grid and the cube is the only Platonic solid that fills space. The geometry is shown in Fig. \ref{Fig.Prism}. The magnetostatic energy of a uniformly magnetized rectangular block, and from it the magnetometric demagnetization factors, was first calculated by Rhodes and Rowlands \cite{Rhodes_1954}, while the demagnetization tensor at a point was first calculated analytically by Joseph and Schl\"omann \cite{Joseph_1964}, who showed that the field can be expressed in terms of arctangents and logarithms only, for the diagonal and off-diagonal elements respectively. These analytical expressions were rederived in the form used here by Smith et al. \cite{Smith_2010}.

The diagonal components of the demagnetization tensor are given by \cite{Joseph_1964,Smith_2010}
\begin{eqnarray}
N_{ii} &=& \frac{1}{4\pi}\sum_{p_x=\pm1}\sum_{p_y=\pm1}\sum_{p_z=\pm1}\atan f_i(p_xx,p_yy,p_zz)\label{Eq.RectangularPrismDiagonal}
\end{eqnarray}
where the subscript $i$ refers to $x$, $y$ and $z$ respectively. The different functions $f_i$ are given as
\begin{eqnarray}
f_x(x,y,z) &=& \frac{(b - y)(c - z)}
{(a - x)\sqrt{(a - x)^2 + (b - y)^2 + (c - z)^2}} \nonumber \\
f_y(x,y,z) &=& \frac{(a - x)(c - z)}
{(b - y)\sqrt{(a - x)^2 + (b - y)^2 + (c - z)^2}} \nonumber \\
f_z(x,y,z) &=& \frac{(a - x)(b - y)}
{(c - z)\sqrt{(a - x)^2 + (b - y)^2 + (c - z)^2}} \nonumber \\
&&
\end{eqnarray}

The off-diagonal elements of the demagnetization tensor are given by
\begin{equation}
N_{ij} = -\frac{1}{4\pi}\sum_{p_x=\pm1}\sum_{p_y=\pm1}\sum_{p_z=\pm1}p_xp_yp_z\ln F_{ij}(p_xa,p_yb,p_zc) \label{Eq.RectangularPrismOffDiagonal}
\end{equation}
with the function $F$ defined as
\begin{eqnarray}
F_{xy}(a,b,c) &=& (c - z) + \sqrt{(a - x)^2 + (b - y)^2 + (c - z)^2} \nonumber \\
F_{yz}(a,b,c) &=& (a - x) + \sqrt{(a - x)^2 + (b - y)^2 + (c - z)^2} \nonumber \\
F_{xz}(a,b,c) &=& (b - y) + \sqrt{(a - x)^2 + (b - y)^2 + (c - z)^2} \nonumber \\
&&
\end{eqnarray}
In the limit $c\rightarrow\infty$ the tensor reduces to that of the infinitely long rectangle of Sec. \ref{Sec.2D_rectangle}, Eq. \eqref{Eq.2D_rectangle_tensor}.


Commercial rectangular permanent magnets are most often magnetized normal to one of its faces. If this is the case, the field along a line from the centre of the magnet and through the centre of the face that has a normal that is parallel to the magnetization, which we assume to be the $x$-direction, is given by
\begin{eqnarray}
H(x) &=& -\frac{M_x}{\pi}\left(\atan \left(\frac{bc}{(a-x)\sqrt{(a-x)^2+b^2+c^2}}\right)\right. \nonumber \\
&&\left. +\atan \left(\frac{bc}{(a+x)\sqrt{(a+x)^2+b^2+c^2}}\right)\right)
\end{eqnarray}

\label{Sec.Prism_endface}
At the centre of an end face, $x=y=0$, $z=\pm c$, the point tensor of Eq. \eqref{Eq.RectangularPrismDiagonal} takes the value $N_{zz}=\frac{1}{2}+\frac{\Omega}{4\pi}$, where $\Omega$ is the solid angle subtended by the opposite face. For a long prism, $c\gg a,b$, this tends to $1/2$, and the field varies across the face only by a few percent \cite{Joseph_1964}. For a cube the value at the face centre is $N_{zz}=0.5641$ \cite{Mu_2025}, compared with $1/3$ at the centre of the cube, while at the corners of the midplane Eq. \eqref{Eq.RectangularPrismDiagonal} gives $0.1476$. The derivatives of $N_{zz}$ with respect to the depth $d=c-z$ below the end face, taken on the axis at the centre of the end face of a long prism, are \cite{Joseph_1964}
\begin{eqnarray}
\frac{\partial N_{zz}}{\partial d} &=& -\frac{\sqrt{a^2+b^2}}{\pi ab}\nonumber\\
\frac{\partial^2N_{zz}}{\partial d^2} &=& 0\nonumber\\
\frac{\partial^3N_{zz}}{\partial d^3} &=& \frac{2a^4+a^2b^2+2b^4}{\pi a^3b^3\sqrt{a^2+b^2}}
\label{Eq.Prism_endface_derivatives}
\end{eqnarray}
which give the field profile near the end of a rod, e.g. of a ferromagnetic resonance sample. Joseph and Schl\"omann \cite{Joseph_1964} treated the first correction to the demagnetizing field for a different model, a magnet saturated to a magnetization of constant magnitude $M$ whose direction follows the local total field rather than being uniform, as a power series in $\epsilon=M/(4\pi H_0)$, which is the ratio $M/H_0$ of their Gaussian units, with $H_0$ the applied field. At the centre of the end face of a semi-infinite slab of thickness $2b$ they find $N_{zz}=\frac{1}{2}(1+1.9\,\epsilon)$ and an axial gradient $-\frac{1}{\pi b}(1+8.4\,\epsilon)$, and $N_{zz}=\frac{1}{2}(1+2.4\,\epsilon)$ with a gradient $-\frac{1}{2R}(1+8.2\,\epsilon)$ for the semi-infinite cylinder of radius $R$ of Sec. \ref{Sec.Cylinder}. The field of an infinite periodic row of prisms has been given by Durhuus et al. \cite{Durhuus_2026} and is summarized in Sec. \ref{Sec.PeriodicPrisms}.

\label{Sec.Prism_potential}
For the rectangular prism each component of the demagnetization vector of Eq. \eqref{Eq.demag_vector} is the potential of a pair of oppositely charged rectangles and is given by arctangents and logarithms \cite{James_2026}. With $X_1=x+a$, $X_2=x-a$, $Y_1=y+b$, $Y_2=y-b$, $Z_1=z+c$, $Z_2=z-c$ and $\varrho_{ijk}=\sqrt{X_i^2+Y_j^2+Z_k^2}$ the component along $z$ is
\begin{eqnarray}
\Psi_z &=& \frac{1}{4\pi}\sum_{i=1}^{2}\sum_{j=1}^{2}\sum_{k=1}^{2}(-1)^{i+j+k}\biggl[X_i\ln\left(Y_j+\varrho_{ijk}\right)\nonumber\\
&&+Y_j\ln\left(X_i+\varrho_{ijk}\right)-Z_k\atan\frac{X_iY_j}{Z_k\varrho_{ijk}}\biggr]
\label{Eq.Prism_potential}
\end{eqnarray}
and $\Psi_x$ and $\Psi_y$ follow by cyclic permutation of the coordinates. Its gradient reproduces the tensor of Eqs. \eqref{Eq.RectangularPrismDiagonal} and \eqref{Eq.RectangularPrismOffDiagonal}. The potential is continuous everywhere and finite on the edges and corners, where the field diverges logarithmically. Inside the prism it is not linear in the coordinates, in contrast to the ellipsoid of Sec. \ref{Sec.Ellipsoid_potential}, and far from the prism it reduces to the dipole potential $\phi=V\mathbf{M}\cdot\mathbf{r}/(4\pi r^3)$ with $V=8abc$.

\subsubsection{Rectangular prism, demagnetization factors}
The magnetometric demagnetizing factors were first obtained from the demagnetizing energy by Rhodes and Rowlands \cite{Rhodes_1954} and in the form given here by \citet{Aharoni_1998} by integrating the field over the volume of the generating rectangular prism. The demagnetizing factor in the $z$-direction is given by
\begin{eqnarray}
D_z&=&\frac{1}{\pi}\left(\frac{b^2-c^2}{2bc}\ln\left(\frac{\sqrt{a^2+b^2+c^2}-a}{\sqrt{a^2+b^2+c^2}+a}\right)\right. \nonumber \\
    &&+\frac{a^2-c^2}{2ac}\ln\left(\frac{\sqrt{a^2+b^2+c^2}-b}{\sqrt{a^2+b^2+c^2}+b}\right) \nonumber \\
    &&+\frac{b}{2c}\ln\left(\frac{\sqrt{a^2+b^2}+a}{\sqrt{a^2+b^2}-a}\right) \nonumber \\
    &&+\frac{a}{2c}\ln\left(\frac{\sqrt{a^2+b^2}+b}{\sqrt{a^2+b^2}-b}\right) \nonumber \\
    &&+\frac{c}{2a}\ln\left(\frac{\sqrt{b^2+c^2}-b}{\sqrt{b^2+c^2}+b}\right) \nonumber \\
    &&+\frac{c}{2b}\ln\left(\frac{\sqrt{a^2+c^2}-a}{\sqrt{a^2+c^2}+a}\right) \nonumber \\
    &&+2\atan\left(\frac{ab}{c\sqrt{a^2+b^2+c^2}}\right)+\frac{a^3+b^3-2c^3}{3abc} \nonumber \\
    &&+\frac{a^2+b^2-2c^2}{3abc}\sqrt{a^2+b^2+c^2} \nonumber \\
    &&+\frac{c}{ab}\left(\sqrt{a^2+c^2}+\sqrt{b^2+c^2}\right) \nonumber \\
    &&\left.-\frac{(a^2+b^2)^{3/2}+(b^2+c^2)^{3/2}+(c^2+a^2)^{3/2}}{3abc}\right) \nonumber \\
    &&
\label{Eq.Aharoni_Dz}
\end{eqnarray}
The other two demagnetizing factors, $D_x$ and $D_y$, can be
derived by applying the cyclic permutation $c\rightarrow{}a\rightarrow{}b\rightarrow{}c$. In the limit $b\rightarrow\infty$ the expression reduces to the magnetometric factor of the infinitely long rectangle, Eq. \eqref{Eq.2D_rectangle_factors}, with the axes relabelled.

For the frequently used case of a prism with square cross section, $a=b$, Eq. \eqref{Eq.Aharoni_Dz} simplifies to \cite{Aharoni_1998}
\begin{eqnarray}
\pi D_z &=& \left(\tau-\frac{1}{\tau}\right)\ln\frac{\sqrt{\tau^2+2}+1}{\sqrt{\tau^2+2}-1}+\frac{2}{\tau}\ln\left(\sqrt{2}+1\right) \nonumber\\
&&+\tau\ln\frac{\sqrt{\tau^2+1}-1}{\sqrt{\tau^2+1}+1}+2\atan\frac{1}{\tau\sqrt{\tau^2+2}} \nonumber\\
&&+\frac{2(1-\tau^2)}{3\tau}\sqrt{\tau^2+2}+\frac{2(1-\tau^3)}{3\tau}-\frac{2^{3/2}}{3\tau} \nonumber\\
&&+\frac{2}{3}\sqrt{\tau^2+1}\left(2\tau-\frac{1}{\tau}\right)
\label{Eq.Aharoni_square}
\end{eqnarray}
with $\tau=c/a$, and $D_x=D_y=(1-D_z)/2$.

\label{Sec.Prism_Rhodes}
Before the point tensor was available, Rhodes and Rowlands \cite{Rhodes_1954} obtained the magnetostatic self-energy of a uniformly magnetized rectangular block directly from the mutual energies of its charged faces, and expressed all the required energies through a single function. For a block with side lengths $2a\times2b\times2c$ as in Fig. \ref{Fig.Prism}, magnetized along $z$, with $p=b/a$ and $q=c/a$, i.e. $q=\tau_a$ and $p=\tau_a/\tau_b$ in terms of the aspect ratios $\tau_a=c/a$ and $\tau_b=c/b$ of the block along the magnetization, the energies are expressed through the Rhodes--Rowlands function
\begin{eqnarray}
\mathcal{R}(p,q) &=& (p^2-q^2)\,\varphi\!\left(\frac{1}{\sqrt{p^2+q^2}}\right) \nonumber\\
&&+p(1-q^2)\,\varphi\!\left(\frac{p}{\sqrt{1+q^2}}\right)+pq^2\varphi\!\left(\frac{p}{q}\right) \nonumber\\
&&+q^2\varphi\!\left(\frac{1}{q}\right)+2pq\,\atan\frac{q\sqrt{1+p^2+q^2}}{p} \nonumber\\
&&-\pi pq-\frac{1}{3}(1+p^2-2q^2)\sqrt{1+p^2+q^2} \nonumber\\
&&+\frac{1}{3}(1-2q^2)\sqrt{1+q^2} \nonumber\\
&&+\frac{1}{3}(p^2-2q^2)\sqrt{p^2+q^2}+\frac{2}{3}q^3
\label{Eq.Rhodes_F}
\end{eqnarray}
with $\varphi(x)=\n{asinh}\,x=\ln(x+\sqrt{1+x^2})$. The mutual energy of two identical, equally charged rectangles $2a\times2b$ facing each other at a distance $2c$ is $E_m=4\mu_0a^3\sigma^2\mathcal{R}(p,q)/\pi$, the self-energy of one rectangle is $E_s=2\mu_0a^3\sigma^2\mathcal{R}(p,0)/\pi$, and the demagnetizing energy of the block, $2E_s-E_m$ with $\sigma=M$, is therefore
\begin{eqnarray}
E_D = \frac{4\mu_0a^3M^2}{\pi}\left[\mathcal{R}(p,0)-\mathcal{R}(p,q)\right]
\end{eqnarray}
so that the magnetometric factor, defined by $E_D=\frac{1}{2}\mu_0D_zM^2V$ with $V=8abc$, is
\begin{eqnarray}
D_z = \frac{1}{\pi pq}\left[\mathcal{R}(p,0)-\mathcal{R}(p,q)\right]~.
\label{Eq.Rhodes_Dz}
\end{eqnarray}
We have verified that Eq. \eqref{Eq.Rhodes_Dz} is identical to Aharoni's expression, Eq. \eqref{Eq.Aharoni_Dz}, which was later obtained by integrating the point tensor, and Newell et al. \cite{Newell_1993} note that the function denoted $F_2$ in their derivation of the averaged tensor of Sec. \ref{Sec.Prism_average} is likewise $\frac{1}{2}Z^3\mathcal{R}(Y/Z,X/Z)$. The function obeys the scaling relation $\mathcal{R}(p,q)=p^3\mathcal{R}(1/p,q/p)$ and the identity $\mathcal{R}(1,0)-\mathcal{R}(1,1)=\pi/3$, which shows that the demagnetizing energy per unit volume of a cube is exactly that of a sphere, $D=1/3$ \cite{Rhodes_1954}, more than a decade before the general symmetry theorem of Sec. \ref{Sec.Symmetry}. Rhodes and Rowlands also showed that for a uniform magnetization in an arbitrary direction with direction cosines $(\alpha,\beta,\gamma)$ the energy is $E_D=\alpha^2E_A+\beta^2E_B+\gamma^2E_C$ without cross terms, i.e. the magnetometric tensor of the block is diagonal in the frame of its edges, so that the three factors of Eq. \eqref{Eq.Aharoni_Dz} fully describe it.

\label{Sec.Prism_fluxmetric}
The fluxmetric demagnetization factor of the prism, i.e. the average of $N_{zz}$ over the midplane $z=0$, was obtained in closed form by Joseph \cite{Joseph_1967}. With $s=a/c=1/\tau_a$ and $t=b/c=1/\tau_b$, the inverses of the aspect ratios $\tau_a=c/a$ and $\tau_b=c/b$ of the prism in terms of the half side lengths, and the auxiliary functions
\begin{eqnarray}
h(u,v) &=& \sqrt{1+4u^2+4v^2}\nonumber\\
\mathcal{H}(u,v) &=& \ln\frac{h(u,v)+2v}{h(u,v)-2v}
\end{eqnarray}
it is
\begin{eqnarray}
2\pi st\,N_f &=& 4st\,\n{acot}\frac{h(s,t)}{4st}+t\mathcal{H}(s,t)+s\mathcal{H}(t,s) \nonumber\\
&&-t\mathcal{H}(0,t)-s\mathcal{H}(0,s)+h(0,t)+h(0,s) \nonumber\\
&&-h(s,t)-1
\label{Eq.Prism_fluxmetric}
\end{eqnarray}
For a cube $N_f=0.2587$, compared with $D_z=1/3$ \cite{Joseph_1967}. In the limit $a\rightarrow\infty$ Eq. \eqref{Eq.Prism_fluxmetric} reduces to the factor of the infinitely long rectangle, Eq. \eqref{Eq.2D_rectangle_factors}.

\subsubsection{Rectangular prism, linear material}
For a linear material the magnetization of the prism is not uniform, and no closed-form expression exists for the field or for the demagnetization factors. The susceptibility dependence of the magnetometric factor of the prism is only available numerically. For a cube $D$ decreases with increasing susceptibility \cite{Bahl_2021}, from $1/3$ at $\chi=0$ to $0.282$ at $\chi=900$ in the numerical calculation of Eskola et al. \cite{Eskola_1977}, and increases to $0.390$ for the perfect diamagnet, $\chi=-1$, with the fluxmetric factor changing from $0.259$ to $0.261$ \cite{Pardo_2004}. For the limit $\chi\rightarrow\infty$, in which the cube is an equipotential, we have computed $D=0.2744$ in the present work from a boundary-element solution for the surface charge, extrapolated to vanishing panel size. Tables for $\chi=0$ \cite{Chen_2002b} and $\chi=-1$ \cite{Pardo_2004} and for the two-dimensional rectangle \cite{Chen_2002,Pardo_2002} are available for a range of aspect ratios, and the demagnetizing field of a prism whose magnetization varies with position, e.g. through a temperature gradient, has been obtained by Smith et al. \cite{Smith_2010} by subdividing the prism into cells of uniform magnetization and iterating the coupled problem, since no closed form exists in that case.

\subsection{Finite cylinder}
\label{Sec.Cylinder}
\begin{figure}[!ht]
\centering
\begin{minipage}[c]{0.52\linewidth}\centering
\begin{lrbox}{\geobox}
\begin{tikzpicture}[>=latex,font=\footnotesize,line cap=round,line join=round,
  x={(-0.866cm,-0.211cm)},y={(0.500cm,-0.366cm)},z={(0cm,0.906cm)}]
\def\cylR{1.15}                                      
\def\cylL{1.70}                                      
\def\silA{150}                                       
\def\silB{-30}                                       
\def\fieldrho{5.60}\def\fieldphi{26}\def\fieldz{3.0} 
\pgfmathsetmacro{\arcr}{1.95*\cylR}                  
\coordinate (O) at (0,0,0);
\coordinate (P) at ({\fieldrho*cos(\fieldphi)},{\fieldrho*sin(\fieldphi)},\fieldz);   
\coordinate (Pxy) at ({\fieldrho*cos(\fieldphi)},{\fieldrho*sin(\fieldphi)},0);        
\fill[blue!12] plot[domain=\silB:\silA,samples=61,variable=\t] ({\cylR*cos(\t)},{\cylR*sin(\t)},{-\cylL})
  -- plot[domain=\silA:\silB,samples=61,variable=\t] ({\cylR*cos(\t)},{\cylR*sin(\t)},{\cylL}) -- cycle;
\filldraw[thick,fill=blue!5] plot[domain=0:360,samples=121,variable=\t] ({\cylR*cos(\t)},{\cylR*sin(\t)},{\cylL}) -- cycle;
\draw[thick] ({\cylR*cos(\silA)},{\cylR*sin(\silA)},{\cylL}) -- ({\cylR*cos(\silA)},{\cylR*sin(\silA)},{-\cylL})
  -- plot[domain=\silA:\silB,samples=61,variable=\t] ({\cylR*cos(\t)},{\cylR*sin(\t)},{-\cylL})
  -- ({\cylR*cos(\silB)},{\cylR*sin(\silB)},{\cylL});
\draw[dashed] plot[domain=\silA:{\silB+360},samples=61,variable=\t] ({\cylR*cos(\t)},{\cylR*sin(\t)},{-\cylL});
\draw[dashed] (O) -- (\cylR,0,0);
\draw[dashed] (O) -- (0,\cylR,0);
\draw[dashed] (O) -- (0,0,\cylL);
\draw[->] (\cylR,0,0) -- ({2.7*\cylR},0,0) node[above=1pt]{$x$};
\draw[->] (0,\cylR,0) -- (0,{2.7*\cylR},0) node[right]{$y$};
\draw[->] (0,0,\cylL) -- (0,0,{\cylL+1.2}) node[above]{$z$};
\draw[->] (0,0,\cylL) -- ({\cylR*cos(\silB)},{\cylR*sin(\silB)},\cylL) node[midway,above]{$R$};
\draw[gray] ({-0.866*\cylR},{0.5*\cylR},\cylL) -- ({-0.866*(\cylR+1.0)},{0.5*(\cylR+1.0)},\cylL);
\draw[gray] ({-0.866*\cylR},{0.5*\cylR},{-\cylL}) -- ({-0.866*(\cylR+1.0)},{0.5*(\cylR+1.0)},{-\cylL});
\draw[<->] ({-0.866*(\cylR+0.8)},{0.5*(\cylR+0.8)},{-\cylL}) -- ({-0.866*(\cylR+0.8)},{0.5*(\cylR+0.8)},\cylL) node[midway,right]{$2L$};
\draw[densely dashed,gray] (O) -- (Pxy) node[pos=0.78,below right=-2pt,black]{$\rho$};
\draw[densely dashed,gray] (Pxy) -- (P) node[pos=0.5,left,black]{$z$};
\draw[->] plot[domain=0:\fieldphi,samples=20,variable=\t] ({\arcr*cos(\t)},{\arcr*sin(\t)},0);
\node at ({(\arcr+0.55)*cos(0.66*\fieldphi)},{(\arcr+0.55)*sin(0.66*\fieldphi)},0) {$\varphi$};
\fill (P) circle (1.2pt) node[above=1pt]{$\mathbf{r}$};
\end{tikzpicture}
\end{lrbox}\fitbox
\end{minipage}\hfill
\begin{minipage}[c]{0.44\linewidth}\centering
\includegraphics[width=\linewidth]{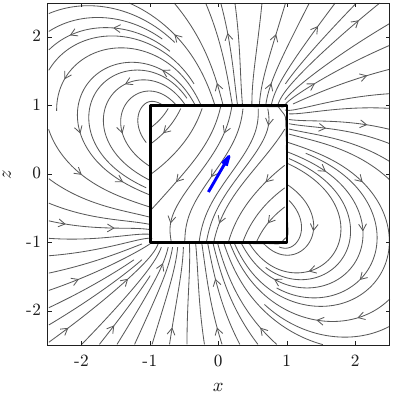}
\end{minipage}
\caption{Left, the finite cylinder of Sec. \ref{Sec.Cylinder} with radius $R$ and length $2L$, centred at the origin with its axis along $z$, and the cylindrical coordinates $(\rho,\varphi,z)$ of the observation point $\mathbf{r}$. Right, field lines of $\mathbf{H}$ in the $xz$-plane from Eq. \eqref{Eq.Cyl_tensor} for a cylinder with $L/R=1$ whose magnetization lies in the $xz$-plane at an angle of $30^\circ$ to the axis, as indicated by the arrow.}
\label{Fig.Cylinder}
\end{figure}
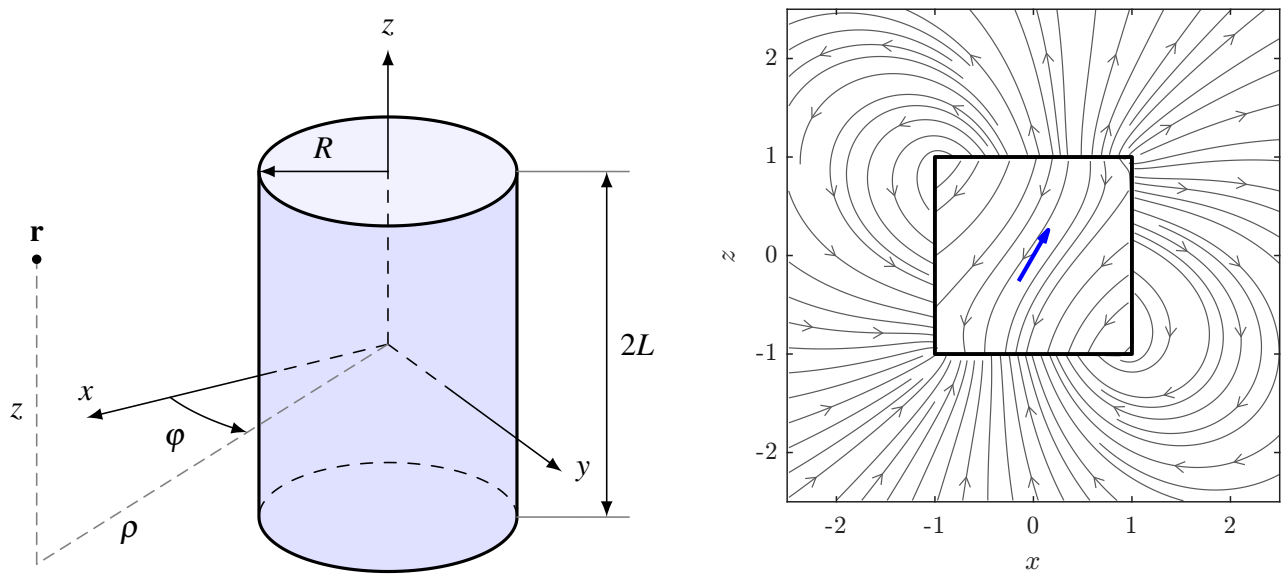


The finite circular cylinder is, together with the rectangular prism, the most common shape of commercial permanent magnets. We consider a cylinder of radius $R$ and length $2L$, centred at the origin with its axis along $z$, and use cylindrical coordinates $(\rho,\varphi,z)$ with $\rho=\sqrt{x^2+y^2}$ and $\varphi=\n{atan2}(y,x)$. The geometry and the coordinates are shown in Fig. \ref{Fig.Cylinder}. The aspect ratio is denoted $\tau=L/R$.

The field of the axially magnetized cylinder is identical to that of an ideal finite solenoid and was given in closed form by Callaghan and Maslen \cite{Callaghan_1960}, and a computationally convenient form in terms of a generalized complete elliptic integral was later given by Derby and Olbert \cite{Derby_2010}, see also Conway \cite{Conway_2001} for the solenoid fields in another form and Taniguchi \cite{Taniguchi_2018} for the fields of the axially and of the transversely magnetized cylinder in terms of complete and incomplete elliptic integrals. The first components of the point demagnetization tensor, $N_{zz}$ and $N_{\rho z}$ for axial magnetization, were derived by Joseph and Schl\"omann \cite{Joseph_1964}, who also computed the fluxmetric and magnetometric demagnetizing factors \cite{Joseph_1966}. The complete tensor for an arbitrary uniform magnetization was first given by Kraus \cite{Kraus_1973} in terms of complete elliptic integrals and Heuman's Lambda function, and later rederived in Fourier space by Tandon et al. \cite{Tandon_2004}, where several errors in the latter were corrected by Lang and Blundell \cite{Lang_2016}. The field of the transversely magnetized cylinder and the complete tensor, both in terms of complete elliptic integrals of the first, second and third kind only, were given by Caciagli et al. \cite{Caciagli_2018}, whose formulation we follow below. An independent derivation of the field of a transversely, or diametrically, magnetized cylinder is given by Nguyen and Lu \cite{Nguyen_2018}, who report deviations of up to several hundred percent between the expressions of Caciagli et al. \cite{Caciagli_2018} and finite element calculations. We have compared both sets of expressions with a direct numerical integration of the surface charge integral at points inside and outside the cylinder. The field expressions of Caciagli et al. are exact to numerical precision for the axial and for the transverse magnetization, with relative deviations below $10^{-10}$, so that the large deviations reported by Nguyen and Lu must stem from the implementation used there. Of the expressions of Nguyen and Lu, the axial field component, their Eq. 3, is exact. The radial component, their Eq. 5, converges to the exact value as the integration limits $t_1$ and $t_2$ of that equation approach $\pm1$, and the values $\pm0.999999999$ recommended by them leave a relative deviation of about $10^{-4}$. The azimuthal component as printed in their Eq. 4 does not reproduce the integral, although the values listed in their Table 6 for points outside the magnet agree with it. The field lines of a cylinder magnetized at an angle to its axis, i.e. with both an axial and a transverse component of the magnetization, are shown in Fig. \ref{Fig.Cylinder}.

\subsubsection{Finite cylinder, point demagnetization tensor}
Following Caciagli et al. \cite{Caciagli_2018} we introduce the shorthand notation
\begin{eqnarray}
\xi_\pm &=& z\pm L \nonumber\\
\alpha_\pm &=& \frac{1}{\sqrt{\xi_\pm^2+(\rho+R)^2}} \nonumber\\
\beta_\pm &=& \xi_\pm\alpha_\pm \nonumber\\
\varsigma &=& \frac{\rho-R}{\rho+R} \nonumber\\
k_\pm^2 &=& \frac{\xi_\pm^2+(\rho-R)^2}{\xi_\pm^2+(\rho+R)^2}
\label{Eq.Cyl_aux}
\end{eqnarray}
and the complete elliptic integrals evaluated at the complementary parameter $1-k_\pm^2=4\rho R\,\alpha_\pm^2$,
\begin{eqnarray}
\mathcal{K}_\pm &=& K\left(1-k_\pm^2\right) \nonumber\\
\mathcal{E}_\pm &=& E\left(1-k_\pm^2\right) \nonumber\\
\mathcal{P}_\pm &=& \Pi\left(1-\varsigma^2\,\big|\,1-k_\pm^2\right)
\label{Eq.Cyl_elliptic}
\end{eqnarray}
With these the point demagnetization tensor for an arbitrary uniform magnetization is \cite{Caciagli_2018}
\begin{eqnarray}
N_{ij}(\rho,\varphi,z) &=& \delta_{i3}\delta_{j3}\Theta(\mathbf{r})\nonumber\\
&&+\sum_{k=0}^{2}A^{(k)}_{ij}(\varphi)\left[\mathcal{L}_k(\xi_+)-\mathcal{L}_k(\xi_-)\right]
\label{Eq.Cyl_tensor}
\end{eqnarray}
valid inside and outside the cylinder, where the indices $i,j=1,2,3$ refer to the Cartesian components $x,y,z$ and $\Theta$ is the shape function of the cylinder. The angular dependence is contained in the three matrices
\begin{eqnarray}
\mathbb{A}^{(0)} &=& \frac{1}{4}\left[\begin{array}{ccc}1&0&0\\0&1&0\\0&0&-2\end{array}\right] \nonumber\\
\mathbb{A}^{(1)}(\varphi) &=& \left[\begin{array}{ccc}0&0&\cos\varphi\\0&0&\sin\varphi\\\cos\varphi&\sin\varphi&0\end{array}\right] \nonumber\\
\mathbb{A}^{(2)}(\varphi) &=& \frac{1}{4}\left[\begin{array}{ccc}-\cos2\varphi&-\sin2\varphi&0\\-\sin2\varphi&\cos2\varphi&0\\0&0&0\end{array}\right]
\label{Eq.Cyl_tensor_matrices}
\end{eqnarray}
and the radial and axial dependence in the three functions
\begin{eqnarray}
\mathcal{L}_0(\xi_\pm) &=& \frac{\beta_\pm}{\pi}\left(\mathcal{K}_\pm-\varsigma\mathcal{P}_\pm\right) \nonumber\\
\mathcal{L}_1(\xi_\pm) &=& -\frac{R\alpha_\pm}{\pi}\left[\mathcal{K}_\pm-\frac{2}{1-k_\pm^2}\left(\mathcal{K}_\pm-\mathcal{E}_\pm\right)\right] \nonumber\\
\mathcal{L}_2(\xi_\pm) &=& \frac{\beta_\pm}{\pi\rho^2}\biggl[-\frac{\mathcal{E}_\pm}{\alpha_\pm^2}+\left(\xi_\pm^2+\rho^2+2R^2\right)\mathcal{K}_\pm\nonumber\\
&&+\varsigma R^2\mathcal{P}_\pm\biggr]~.
\label{Eq.Cyl_tensor_L}
\end{eqnarray}
The matrix $\mathbb{A}^{(1)}$ is printed with a prefactor $1/2$ in Eq. 45 of Caciagli et al. \cite{Caciagli_2018}, which halves the elements $N_{xz}$ and $N_{yz}$. The prefactor $1$ given here follows from the field expressions of the same reference, which give $N_{\rho z}=\mathcal{L}_1(\xi_+)-\mathcal{L}_1(\xi_-)$, and with it we have verified all nine elements of Eq. \eqref{Eq.Cyl_tensor} against a direct numerical integration of the surface charge at points inside and outside the cylinder, with deviations below $10^{-11}$. As all three matrices $\mathbb{A}^{(k)}$ are symmetric and traceless, the tensor is symmetric with trace $\Theta(\mathbf{r})$, i.e. unity inside and zero outside, as required. On the curved surface, $\varsigma=0$, the integral $\mathcal{P}_\pm$ diverges while the product $\varsigma\mathcal{P}_\pm$ stays finite and changes sign, so that $N_{\rho\rho}$ jumps by one across the surface, as required by the surface charge, and the tensor cannot be evaluated exactly on the surface itself. The same elements are given with Heuman's Lambda function $\Lambda_0$ in place of $\Pi$ by Joseph and Schl\"omann \cite{Joseph_1964} for $N_{zz}$ and $N_{\rho z}$ and in full by Kraus \cite{Kraus_1973} and by Lang and Blundell \cite{Lang_2016}, and the equivalence of the two forms is shown for $N_{xx}$ in Appendix B of Caciagli et al. \cite{Caciagli_2018}. 

The demagnetization vector of Eq. \eqref{Eq.demag_vector} is given by the same quantities. The curved surface contributes for a transverse magnetization and the two end faces for an axial one, through the two functions
\begin{eqnarray}
\mathcal{Q}_0(\xi_\pm) &=& \frac{1}{2\pi}\left[\frac{\mathcal{E}_\pm}{\alpha_\pm}+\left(R^2-\rho^2\right)\alpha_\pm\mathcal{K}_\pm-\varsigma\,\xi_\pm\beta_\pm\mathcal{P}_\pm\right]\nonumber\\
\mathcal{Q}_1(\xi_\pm) &=& \frac{R\beta_\pm}{\pi}\left[\frac{\mathcal{K}_\pm-\mathcal{E}_\pm}{1-k_\pm^2}\right.\nonumber\\
&&\left.-\frac{\varsigma^2}{1-\varsigma^2}\left(\mathcal{P}_\pm-\mathcal{K}_\pm\right)\right]
\label{Eq.Cyl_vector_functions}
\end{eqnarray}
and the vector is
\begin{eqnarray}
\boldsymbol{\Psi} = \left[\begin{array}{c}
\left[\mathcal{Q}_1(\xi_+)-\mathcal{Q}_1(\xi_-)\right]\cos\varphi\\[4pt]
\left[\mathcal{Q}_1(\xi_+)-\mathcal{Q}_1(\xi_-)\right]\sin\varphi\\[4pt]
\mathcal{Q}_0(\xi_-)-\mathcal{Q}_0(\xi_+)+\frac{1}{2}\left(|\xi_+|-|\xi_-|\right)\Theta_R
\end{array}\right]
\label{Eq.Cyl_vector}
\end{eqnarray}
where $\Theta_R$ is one for $\rho<R$ and zero for $\rho>R$, so that the last term is $z$ inside the cylinder and $\pm L$ above and below it. The transverse components are the scalar potential of Caciagli et al. \cite{Caciagli_2018}, while $\mathcal{Q}_0(\xi_\pm)-\frac{1}{2}|\xi_\pm|\Theta_R$ is the potential of a uniformly charged disk. The vector is given in a different form, together with that of the cylindrical tile, by Bj{\o}rk \cite{Bjoerk_2025}. Its gradient reproduces the tensor of Eq. \eqref{Eq.Cyl_tensor}, and we have verified Eq. \eqref{Eq.Cyl_vector} against a direct numerical integration of the potential of the surface charge, with deviations below $10^{-12}$. We remark that in the paper of Bj{\o}rk \cite{Bjoerk_2025} the special case of vanishing source radius, Eq. 54, is printed without the factor $1/(4\pi)$ of the general expression, Eq. 50.

On the axis of the cylinder, $\rho\rightarrow0$, only the matrix $\mathbb{A}^{(0)}$ contributes and $\mathcal{K}_\pm=\mathcal{P}_\pm=\pi/2$, so that the tensor is diagonal with the elementary elements obtained from the two uniformly charged end faces \cite{Joseph_1964,Caciagli_2018,Wysin_2012},
\begin{eqnarray}
\mathbb{N}_\n{axis}(z) &=& \Theta(\mathbf{r})\left[\begin{array}{ccc}0&0&0\\0&0&0\\0&0&1\end{array}\right]\nonumber\\
&&+\frac{\mathcal{S}_R(z)}{4}\left[\begin{array}{ccc}1&0&0\\0&1&0\\0&0&-2\end{array}\right]
\label{Eq.Cyl_axis}
\end{eqnarray}
where
\begin{eqnarray}
\mathcal{S}_R(z) = \frac{\xi_+}{\sqrt{R^2+\xi_+^2}}-\frac{\xi_-}{\sqrt{R^2+\xi_-^2}}~.
\end{eqnarray}
At the centre of the cylinder this gives $N_{zz}(0,0,0)=1-L/\sqrt{R^2+L^2}$ and $N_{xx}(0,0,0)=L/(2\sqrt{R^2+L^2})$, which tends to $1/2$ for $L\gg R$ and to $L/(2R)$ for a thin disk, while at the centre of an end face of a long cylinder $N_{zz}\rightarrow1/2$ with an axial gradient of $-1/(2R)$ into the cylinder \cite{Joseph_1964}. The first-order correction of Joseph and Schl\"omann \cite{Joseph_1964} to the local factor at the centre of an end face of a long cylinder applies to a magnet saturated to a magnetization of constant magnitude, whose direction is not uniform, and is given in Sec. \ref{Sec.Prism}. The axial element is the expression commonly used for the field in front of a commercial cylindrical magnet. In the limit of an infinitely long cylinder, $L\rightarrow\infty$, Eq. \eqref{Eq.Cyl_tensor} reduces to the tensor of the infinitely long cylinder, Eq. \eqref{Eq.2D_cylinder_tensor} of Sec. \ref{Sec.2D_circle}. The exact field of a transversely magnetized cylinder has also been used to derive analytical expressions for the current density and volume force, and from these the torque, induced in a coaxial conducting cylinder or ring by a slowly rotating magnet \cite{Berenis_2020}.

\subsubsection{Finite cylinder, demagnetization factors}
By symmetry the magnetometric tensor of the cylinder is diagonal with $D_x=D_y=(1-D_z)/2$ for a uniform magnetization. The axial magnetometric factor was first related to the self-inductance of a solenoid and tabulated by Brown \cite{Brown_1962}, and was given in closed form by Joseph \cite{Joseph_1966}, who integrated $N_{zz}$ over the volume of the cylinder. In terms of the aspect ratio $\tau=L/R$ it is
\begin{eqnarray}
D_z &=& 1-\frac{4}{3\pi \tau}\left(\sqrt{1+\tau^2}\left[\tau^2K\left(\frac{1}{1+\tau^2}\right)\right.\right.\nonumber\\
&&\left.\left.+\left(1-\tau^2\right)E\left(\frac{1}{1+\tau^2}\right)\right]-1\right)
\label{Eq.Cyl_magnetometric}
\end{eqnarray}
so that the magnetometric tensor is $\mathbb{D}=\mathrm{diag}\left(\tfrac{1-D_z}{2},\tfrac{1-D_z}{2},D_z\right)$. The fluxmetric factor, i.e. the average of $N_{zz}$ over the midplane $z=0$, is \cite{Joseph_1966}
\begin{eqnarray}
N_f = 1-\frac{\tau\sqrt{4+\tau^2}}{\pi}\left[K\left(\frac{4}{4+\tau^2}\right)-E\left(\frac{4}{4+\tau^2}\right)\right]
\label{Eq.Cyl_fluxmetric}
\end{eqnarray}
Both expressions are valid for all $\tau$. The same results are given by Chen et al. \cite{Chen_1991,Chen_2006} in terms of the self-inductance of a thin solenoid and its mutual inductance with a loop at the midplane, and by Beleggia et al. \cite{Beleggia_2009} as a hypergeometric function. Integrating the complete tensor of Eq. \eqref{Eq.Cyl_tensor} over the volume, Caciagli et al. \cite{Caciagli_2018} obtain the magnetometric tensor in real space and state its equivalence with the Fourier space result of Tandon et al. \cite{Tandon_2004}. The real space result, Eq. 52 of Caciagli et al. \cite{Caciagli_2018}, is printed with the prefactor $R/L$ where $1/L$ is meant, and with $R^2/(R^2+L^2)$ for the modulus of the elliptic integrals, given after Eq. 51, where $R/\sqrt{R^2+L^2}$ is meant, and with these two corrections it reproduces Eq. \eqref{Eq.Cyl_magnetometric}. The average of $N_{zz}$ over a cross section at an arbitrary distance from an end face is also given in closed form in footnote 7 of Joseph \cite{Joseph_1966}, where the term with the elliptic integrals is printed with a positive sign and must be subtracted from one, as in Eq. \eqref{Eq.Cyl_fluxmetric}, to which the expression reduces at the midplane.

For thin disks, $\tau\ll1$, and long rods, $\tau\gg1$, the factors have the expansions \cite{Joseph_1966}
\begin{eqnarray}
D_z &\approx& 1-\frac{2\tau}{\pi}\left[\ln\frac{4}{\tau}-\frac{1}{2}\right]~,\nonumber\\
N_f &\approx& 1-\frac{2\tau}{\pi}\left[\ln\frac{8}{\tau}-1\right]~,\qquad \tau\ll1 \nonumber\\
D_z &\approx& \frac{4}{3\pi \tau}-\frac{1}{8\tau^2}~,\nonumber\\
N_f &\approx& \frac{1}{2\tau^2}\left[1-\frac{3}{2\tau^2}+\frac{25}{8\tau^4}\right]~,\qquad \tau\gg1
\label{Eq.Cyl_limits}
\end{eqnarray}
where the first is accurate for $\tau<0.2$ and the second for $\tau>5$ \cite{Joseph_1966}. Notably, the magnetometric factor of a long cylinder decreases only as $1/\tau$, whereas the fluxmetric factor decreases as $1/\tau^2$ and the demagnetizing factor of the inscribed prolate spheroid as $(\ln2\tau-1)/\tau^2$. The two factors differ by $D_z-N_f\approx0.123\tau$ for thin disks and $D_z>N_f$ for all $\tau$. The cylinder is magnetostatically isotropic, $D_x=D_y=D_z=1/3$, for $\tau=0.9065$ \cite{Tandon_2004,Sakurai_2007}, and the magnetometric factor coincides with that of the inscribed spheroid only for $\tau=0$, $\tau\approx1.6$ and $\tau\rightarrow\infty$ \cite{Joseph_1966}, so that the inscribed spheroid is a poor approximation for long cylinders. For a cylinder of equal length and diameter, $\tau=1$, the values are $D_z=0.3116$ and $N_f=0.2322$. A simple approximation, $D_z\approx1/(4\tau/\sqrt{\pi}+1)$, similar to the estimate of Sec. \ref{Sec.Estimates}, is given by Sato and Ishii \cite{Sato_1989}.

\subsubsection{Finite cylinder, linear material}
For a linear material with susceptibility $\chi$ the magnetization is non-uniform and the factors depend on $\chi$. No closed-form solution exists in this case, but Chen et al. \cite{Chen_2006} tabulate $N_f$ and $D_z$ to an accuracy of 0.1\% for $0.01\leq \tau\leq500$ and $-1\leq\chi\leq\infty$, as well as the radial factor for disks, superseding the earlier tables of Chen et al. \cite{Chen_1991}. For $\chi\rightarrow\infty$ and $\tau\gg1$ the factors behave as $N_f\approx(\ln2\tau-3/2)/\tau^2$ and $D_z\approx3(\ln4\tau-7/3)/(2\tau^2)$ \cite{Chen_2006}, i.e. the $1/\tau$ dependence of Eq. \eqref{Eq.Cyl_limits} is specific to the uniformly magnetized cylinder.

\subsection{Elliptic cylinder of finite length}
\label{Sec.EllipticCylinder}
We next consider a cylinder of elliptic cross section with semi-axes $a\geq b$ along $x$ and $y$ and height $2d$ along $z$. No closed-form point tensor of the finite elliptic cylinder is known. The field of an axially magnetized elliptic cylinder has been given as a single integral over the azimuth of the source point by Nguyen et al. \cite{Nguyen_2019}.

\subsubsection{Elliptic cylinder, demagnetization factors}
The magnetometric factors have been obtained by Beleggia et al. \cite{Beleggia_2005} from the Fourier approach of Sec. \ref{Sec.Fourier} as a series in the eccentricity $\epsilon=\sqrt{1-b^2/a^2}$ of the cross section, with coefficients that depend on the aspect ratio $\tau=d/b$ of the minor axis through the parameter $m=1/(1+\tau^2)$ and the complete elliptic integrals $K(m)$ and $E(m)$ of Eq. \eqref{Eq.elliptic_complete},
\begin{eqnarray}
D_z &=& \sum_{n=0}^{\infty}u_n(\tau)\,\epsilon^{2n}\qquad\qquad D_x=\sum_{n=0}^{\infty}v_n(\tau)\,\epsilon^{2n}\nonumber\\
D_y &=& 1-D_x-D_z\nonumber\\
u_0 &=& 1+\frac{4}{3\pi\tau}\left(1-\frac{1}{\sqrt{m}}\left[(1-\tau^2)E(m)+\tau^2K(m)\right]\right)\nonumber\\
v_0 &=& \frac{1-u_0}{2}\nonumber\\
u_1 &=& \frac{1}{3\pi\tau}\left(1-\frac{1}{\sqrt{m}}\left[(1+2\tau^2)E(m)-2\tau^2K(m)\right]\right)\nonumber\\
v_1 &=& -\frac{1}{12\pi\tau}\left(1-\frac{1}{\sqrt{m}}\left[(1+8\tau^2)E(m)-8\tau^2K(m)\right]\right)\nonumber\\
u_2 &=& \frac{3}{16\pi\tau}\left(1-\frac{1}{\sqrt{m}}\left[E(m)-m\tau^2K(m)\right]\right)\nonumber\\
v_2 &=& -\frac{1}{32\pi\tau}\left(1-\frac{1}{\sqrt{m}}\left[E(m)-5m\tau^2K(m)\right]\right)
\label{Eq.EllipticCylinder_series}
\end{eqnarray}
where the coefficients up to $n=5$, i.e. to order $\epsilon^{10}$, are given by Beleggia et al. \cite{Beleggia_2005}. We remark that in the coefficient $u_5$, their Eq. 19, the term in $\tau^6$ is printed with the factor $196$, where $192$ is needed for $u_5$ to vanish for long cylinders. The zeroth-order terms are the factors of the circular cylinder of aspect ratio $\tau$, $u_0=D_z$ of Eq. \eqref{Eq.Cyl_magnetometric}, and the factor along the major axis is always smaller than that along the minor axis, $D_x<D_y$, while it is the smallest of the three only for cylinders shorter than the $xz$-isotropic aspect ratio given below. With the six coefficients of Beleggia et al. \cite{Beleggia_2005} the series is accurate to better than $1\%$ up to $\epsilon\approx0.8$, which we have confirmed by volume averaging the solid angle of the end faces, with largest deviations of $2\times10^{-5}$ in $D_z$ and $5\times10^{-5}$ in $D_x$ at $\epsilon=0.6$ and of $7\times10^{-4}$ and $2\times10^{-3}$ at $\epsilon=0.8$ for $0.1\leq d/b\leq5$. For more eccentric cross sections Beleggia et al. \cite{Beleggia_2005} give an alternative series in $b/a$ valid for $d/a>1/\sqrt2$, an approximate closed form of $D_z$ in complete elliptic integrals of the three kinds accurate to a few percent, and the real-space series of Goode and Rowlands for long and for squat cylinders. The aspect ratio at which the cylinder is magnetostatically isotropic in the $xz$-plane, $D_x=D_z$, increases from $d/b=0.9065$ for the circular cylinder to $d/a=1$, i.e. $d/b=2.613$, at $\epsilon=0.9239$ \cite{Beleggia_2005}. For infinite length the factors reduce to the two-dimensional result of Eq. \eqref{Eq.2D_ellipse_D}.

\subsection{Cylindrical tile}
\label{Sec.Tile}
\begin{figure}[!ht]
\centering
\begin{minipage}[c]{0.52\linewidth}\centering
\begin{lrbox}{\geobox}
\begin{tikzpicture}[>=latex,font=\footnotesize,line cap=round,line join=round,
  x={(-0.500cm,-0.366cm)},y={(0.866cm,-0.211cm)},z={(0cm,0.906cm)}]
\def\tileRa{2.10}                                    
\def\tileRb{3.25}                                    
\def\tileL{0.90}                                     
\def\tilePa{40}                                      
\def\tilePb{80}                                      
\pgfmathsetmacro{\yin}{\tileRa*sin(\tilePa-30)/cos(30)}
\pgfmathsetmacro{\yout}{\tileRb*sin(\tilePb-30)/cos(30)}
\coordinate (O) at (0,0,0);
\coordinate (T) at (0,0,\tileL);                     
\fill[blue!12] ({\tileRa*cos(\tilePa)},{\tileRa*sin(\tilePa)},{\tileL}) -- ({\tileRa*cos(\tilePa)},{\tileRa*sin(\tilePa)},{-\tileL})
  -- plot[domain=\tilePa:\tilePb,samples=41,variable=\t] ({\tileRb*cos(\t)},{\tileRb*sin(\t)},{-\tileL})
  -- plot[domain=\tilePb:\tilePa,samples=41,variable=\t] ({\tileRb*cos(\t)},{\tileRb*sin(\t)},{\tileL}) -- cycle;
\filldraw[thick,fill=blue!5] plot[domain=\tilePa:\tilePb,samples=41,variable=\t] ({\tileRa*cos(\t)},{\tileRa*sin(\t)},{\tileL})
  -- plot[domain=\tilePb:\tilePa,samples=41,variable=\t] ({\tileRb*cos(\t)},{\tileRb*sin(\t)},{\tileL}) -- cycle;
\draw[thick] ({\tileRa*cos(\tilePa)},{\tileRa*sin(\tilePa)},{\tileL}) -- ({\tileRa*cos(\tilePa)},{\tileRa*sin(\tilePa)},{-\tileL})
  -- ({\tileRb*cos(\tilePa)},{\tileRb*sin(\tilePa)},{-\tileL})
  -- plot[domain=\tilePa:\tilePb,samples=41,variable=\t] ({\tileRb*cos(\t)},{\tileRb*sin(\t)},{-\tileL})
  -- ({\tileRb*cos(\tilePb)},{\tileRb*sin(\tilePb)},{\tileL});
\draw[thick] ({\tileRb*cos(\tilePa)},{\tileRb*sin(\tilePa)},{\tileL}) -- ({\tileRb*cos(\tilePa)},{\tileRb*sin(\tilePa)},{-\tileL});
\draw[dashed] plot[domain=\tilePa:\tilePb,samples=41,variable=\t] ({\tileRa*cos(\t)},{\tileRa*sin(\t)},{-\tileL})
  -- ({\tileRa*cos(\tilePb)},{\tileRa*sin(\tilePb)},{\tileL});
\draw[dashed] ({\tileRa*cos(\tilePb)},{\tileRa*sin(\tilePb)},{-\tileL}) -- ({\tileRb*cos(\tilePb)},{\tileRb*sin(\tilePb)},{-\tileL});
\draw[->] (O) -- (2.5,0,0) node[left]{$x$};
\draw (O) -- (0,\yin,0);
\draw[dashed] (0,\yin,0) -- (0,\yout,0);
\draw[->] (0,\yout,0) -- (0,3.8,0) node[right]{$y$};
\draw[->] (O) -- (0,0,{\tileL+1.2}) node[above]{$z$};
\draw[gray] (T) -- ++(2.05,0,0);
\draw[->] (T) -- ({\tileRa*cos(\tilePa)},{\tileRa*sin(\tilePa)},{\tileL}) node[pos=0.76,right=1.5pt]{$R_1$};
\draw[->] (T) -- ({\tileRb*cos(\tilePb)},{\tileRb*sin(\tilePb)},{\tileL}) node[pos=0.36,above=1pt]{$R_2$};
\draw[->] plot[domain=0:\tilePa,samples=20,variable=\t] ({1.3*cos(\t)},{1.3*sin(\t)},{\tileL});
\node at ({1.02*cos(0.42*\tilePa)},{1.02*sin(0.42*\tilePa)},{\tileL}) {$\varphi_1$};
\draw[->] plot[domain=0:\tilePb,samples=40,variable=\t] ({0.55*cos(\t)},{0.55*sin(\t)},{\tileL});
\node at ({0.99*cos(61)},{0.99*sin(61)},{\tileL}) {$\varphi_2$};
\draw[gray] ($({\tileRb*cos(\tilePb)},{\tileRb*sin(\tilePb)},{\tileL})+(-0.5*0.15,0.866*0.15,0)$) -- ++(-0.5*1.30,0.866*1.30,0);
\draw[gray] ($({\tileRb*cos(\tilePb)},{\tileRb*sin(\tilePb)},{-\tileL})+(-0.5*0.15,0.866*0.15,0)$) -- ++(-0.5*1.30,0.866*1.30,0);
\draw[<->] ($({\tileRb*cos(\tilePb)},{\tileRb*sin(\tilePb)},{-\tileL})+(-0.5*1.25,0.866*1.25,0)$)
  -- ($({\tileRb*cos(\tilePb)},{\tileRb*sin(\tilePb)},{\tileL})+(-0.5*1.25,0.866*1.25,0)$) node[midway,right]{$2L$};
\end{tikzpicture}
\end{lrbox}\fitbox
\end{minipage}\hfill
\begin{minipage}[c]{0.44\linewidth}\centering
\includegraphics[width=\linewidth]{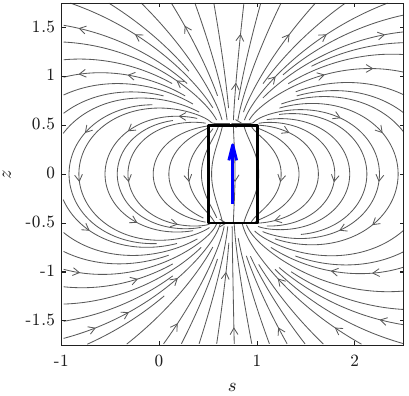}
\end{minipage}
\caption{Left, the cylindrical tile of Sec. \ref{Sec.Tile}, the section of the ring between the azimuthal angles $\varphi_1$ and $\varphi_2$, with inner radius $R_1$, outer radius $R_2$ and height $2L$. The radii and the angles are drawn in the plane of the upper end face, where the grey line is parallel to the $x$-axis. Hidden edges are dashed. Right, field lines of $\mathbf{H}$ for a tile with $R_1=1/2$, $R_2=1$, $L=1/2$, $\varphi_1=0$ and $\varphi_2=60^\circ$ magnetized along $z$, in the symmetry plane of the tile at the azimuth $30^\circ$, with $s$ the distance from the axis in that plane.}
\label{Fig.Tile}
\end{figure}
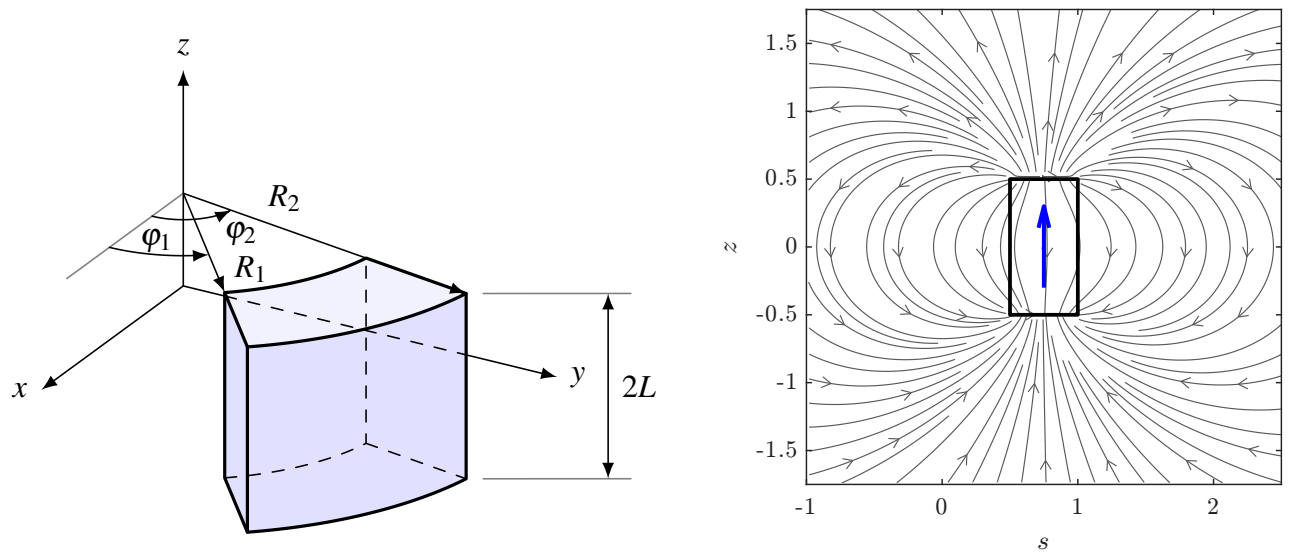
A cylindrical tile is the angular section of a hollow cylinder, $R_1\leq\rho\leq R_2$, $\varphi_1\leq\varphi\leq\varphi_2$, $|z|\leq L$, and is the natural building block for discretization of bodies with cylindrical symmetry. The field of a uniformly magnetized tile is the sum of the fields of its two curved faces, its two planar radial faces and its two annular end faces. Early treatments gave the field of radially magnetized tiles as semi-analytical expressions with one or two numerical integrations \cite{Furlani_1995,Rakotoarison_2007}, and Ravaud et al. obtained closed-form expressions in incomplete elliptic integrals and elementary functions for the field of the charged end faces of an axially magnetized tile and of the charged curved faces of a radially magnetized tile, whose volume charge they neglected \cite{Ravaud_2009}, and semi-analytical expressions with one numerical integration for a tile with a uniform magnetization of arbitrary direction \cite{Ravaud_2010b}. The point demagnetization tensor of a tile with arbitrary uniform magnetization, valid inside and outside the tile, was derived by Nielsen and Bj{\o}rk \cite{Nielsen_2020}, who obtained four of its nine elements analytically in terms of incomplete elliptic integrals and elementary functions while the remaining five contain a numerical integral, and a fully analytical solution with all special cases resolved was given by Slanovc et al. \cite{Slanovc_2022}, as reproduced below. 
Forbes et al. \cite{Forbes_2024} compiled the field solutions of cylindrical arc magnets and arc coils for the diametric, radial, azimuthal and axial magnetization directions, in terms of elliptic integrals and of series of regularized beta functions where no elliptic form exists, together with a review of the earlier arc and cylinder solutions. The magnetic scalar potential of the tile and of the full cylinder, written as the product of a demagnetization vector containing the geometric information and the magnetization, was recently given in terms of elliptic integrals of the first, second and third kind \cite{Bjoerk_2025}, and a real form of this vector is given below. In the limit $\varphi_2-\varphi_1=2\pi$, $R_1=0$ they reduce to the cylinder tensor of Sec. \ref{Sec.Cylinder}. The part of a cylinder cut by planes parallel to the coordinate planes rather than by radial planes, the circular piece, is treated in Sec. \ref{Sec.Piece}.

Slanovc et al. \cite{Slanovc_2022} give the solution for the general case of a field point, and for brevity we refer to Tables 6 to 30 of that reference for the limiting forms on the planes and cylinders that contain the faces, on the half-planes opposite the radial faces and on the axis, which are obtained from the same functions with different coefficients. The tile is bounded by $R_1\leq\rho\leq R_2$, $\varphi_1\leq\varphi\leq\varphi_2$ and $z_1\leq z\leq z_2$, so that $z_{1,2}=\mp L$ for the tile of Fig. \ref{Fig.Tile}. The point demagnetization tensor is a sum over the eight corners of the tile,
\begin{eqnarray}
\mathbb{N}(\rho,\varphi,z) &=& -\frac{1}{4\pi}\,\mathbb{T}(\varphi)\Biggl[\sum_{i=1}^{2}\sum_{j=1}^{2}\sum_{k=1}^{2}(-1)^{i+j+k}\nonumber\\
&&\times\mathbb{A}(R_i,\varphi_j,z_k)\Biggr]\mathbb{T}^T(\varphi)\nonumber\\
\mathbb{T}(\varphi) &=& \left[\begin{array}{ccc}\cos\varphi&-\sin\varphi&0\\ \sin\varphi&\cos\varphi&0\\ 0&0&1\end{array}\right]
\label{Eq.Tile_tensor}
\end{eqnarray}
where the matrix $\mathbb{A}$ is evaluated with the radius $R_i$, the angle $\varphi_j$ and the height $z_k$ of each corner, and the rotation $\mathbb{T}(\varphi)$ converts from the cylindrical components $(\rho,\varphi,z)$ at the field point to Cartesian ones. With the shorthands
\begin{eqnarray}
\bar\rho_i &=& \rho-R_i\qquad \bar\varphi_j=\varphi-\varphi_j\qquad \bar z_k=z-z_k\nonumber\\
\xi &=& \sqrt{\rho^2+R_i^2-2\rho R_i\cos\bar\varphi_j+\bar z_k^2}\qquad q=\sqrt{\bar\rho_i^2+\bar z_k^2}\nonumber\\
s &=& \sqrt{\rho^2+\bar z_k^2}\qquad w=\sqrt{(\rho+R_i)^2+\bar z_k^2}
\label{Eq.Tile_shorthands}
\end{eqnarray}
and the special functions
\begin{eqnarray}
T &=& \n{atanh}\frac{\bar z_k}{\xi}\qquad\qquad U=\n{atanh}\frac{\rho\cos\bar\varphi_j-R_i}{\xi}\nonumber\\
V &=& \atan\frac{\bar z_k(\rho\cos\bar\varphi_j-R_i)}{\rho\sin\bar\varphi_j\,\xi}\nonumber\\
F &=& F\!\left(\frac{\bar\varphi_j}{2}\,\Big|\,m\right)\qquad E=E\!\left(\frac{\bar\varphi_j}{2}\,\Big|\,m\right)\nonumber\\
m &=& -\frac{4\rho R_i}{q^2}\nonumber\\
\Pi_1 &=& \Pi\!\left(\frac{\bar\varphi_j}{2};-\frac{4\rho R_i}{\bar\rho_i^2}\,\Big|\,m\right)\nonumber\\
\Pi_2^\pm &=& \Pi\!\left(\frac{\bar\varphi_j}{2};\frac{2\rho}{\rho\pm s}\,\Big|\,m\right)\nonumber\\
\Pi_3^\pm &=& \Pi\!\left(\n{Sc}\!\left(\bar\varphi_j,\frac{w}{q}\right);1-\frac{\bar z_k^2q^2}{w^2(\rho\pm s)^2}\,\Big|\,\frac{4\rho R_i}{w^2}\right)
\label{Eq.Tile_functions}
\end{eqnarray}
where the incomplete elliptic integrals are those of Eq. \eqref{Eq.elliptic_incomplete}, here with a negative parameter $m$, and $\n{Sc}(\phi,\kappa)=\pi n+\atan[\kappa\tan(\phi/2-\pi n)]$ with $n$ the integer closest to $\phi/2\pi$ is the continuous periodic continuation of $\atan[\kappa\tan(\phi/2)]$, the elements of $\mathbb{A}$ are
\begin{eqnarray}
a_{\rho\rho} &=& \frac{\bar z_k}{2\rho^2}\biggl[-qE+\frac{2R_i^2+\bar z_k^2}{q}F\nonumber\\
&&\qquad+\frac{(\rho^2+R_i^2)(\rho+R_i)}{\bar\rho_i q}\Pi_1\biggr]\nonumber\\
&&+\sin\bar\varphi_j\left(\sin\bar\varphi_j\,V-\cos\bar\varphi_j\,T\right)\nonumber\\
a_{\rho\varphi} &=& -\frac{\bar z_k\xi}{2\rho^2}+\frac{\rho^2-R_i^2}{2\rho^2}T+\cos\bar\varphi_j\left(\sin\bar\varphi_j\,V-\cos\bar\varphi_j\,T\right)\nonumber\\
a_{\rho z} &=& \sin\bar\varphi_j\left[\ln\left(R_i-\rho\cos\bar\varphi_j+\xi\right)-1\right]\nonumber\\
&&+\frac{\bar z_k}{\rho}\atan\frac{\rho\sin\bar\varphi_j}{\bar z_k}+\frac{q}{\rho}E-\frac{\rho^2+R_i^2+\bar z_k^2}{\rho q}F\nonumber\\
&&-\sum_\pm\frac{(s\mp\rho)(R_i\pm s)^2}{\rho sq}\Pi_2^\pm\pm\sum_\pm\frac{\bar z_k^2q^2}{\rho sw(\rho\pm s)}\Pi_3^\pm\nonumber\\
a_{\varphi\rho} &=& -\frac{\bar z_k\xi}{2\rho^2}-\frac{\rho^2+R_i^2}{2\rho^2}T+\sin\bar\varphi_j\left(\sin\bar\varphi_j\,T+\cos\bar\varphi_j\,V\right)\nonumber\\
a_{\varphi\varphi} &=& \frac{\bar z_k}{2\rho^2}\left[qE-\frac{2\rho^2+2R_i^2+\bar z_k^2}{q}F+\frac{(\rho+R_i)^2}{q}\Pi_1\right]\nonumber\\
&&+\cos\bar\varphi_j\left(\sin\bar\varphi_j\,T+\cos\bar\varphi_j\,V\right)\nonumber\\
a_{\varphi z} &=& a_{z\varphi}=\frac{\xi}{\rho}-\cos\bar\varphi_j\,U\nonumber\\
a_{z\rho} &=& \frac{1}{\rho}\left[qE-\frac{\rho^2+R_i^2+\bar z_k^2}{q}F\right]-\sin\bar\varphi_j\,U\nonumber\\
a_{zz} &=& \bar z_k\sum_\pm\frac{R_i\pm s}{q(\rho\pm s)}\Pi_2^\pm
\label{Eq.Tile_elements}
\end{eqnarray}
where the sums over $\pm$ contain one term with the upper and one with the lower signs, and in the last term of $a_{\rho z}$ the leading sign follows the sign of the term. The first two columns contain the contributions of the curved and planar faces and the third column that of the end faces. Slanovc et al. \cite{Slanovc_2022} give the field for a magnetization in spherical angles, and Eq. \eqref{Eq.Tile_tensor} is obtained from it by writing the magnetization in its components along the local radial, azimuthal and axial directions at the field point. We have verified that the two forms agree to $10^{-14}$ at points inside and outside the tile. The individual functions are singular at the special positions named above, where the singularities cancel between terms and the limiting forms of Slanovc et al. \cite{Slanovc_2022} must be used instead, and the full case analysis was implemented by Slanovc et al. \cite{Slanovc_2022} in the open-source package Magpylib \cite{Magpylib_2020}. For $\varphi_2-\varphi_1=2\pi$ the planar faces disappear and the sum of the remaining terms reduces to the ring of Sec. \ref{Sec.Ring}, and for $R_1=0$ in addition to the cylinder of Sec. \ref{Sec.Cylinder}.

The demagnetization vector of Eq. \eqref{Eq.demag_vector} of the tile was given by Bj{\o}rk \cite{Bjoerk_2025} as a sum of face functions with complex intermediate quantities. Integrating the potential of the surface charge over the three kinds of faces, we derive in this work a real form that is again a sum over the eight corners of the tile,
\begin{eqnarray}
\boldsymbol{\Psi}(\rho,\varphi,z) = \frac{1}{4\pi}\,\mathbb{T}(\varphi)\sum_{i=1}^{2}\sum_{j=1}^{2}\sum_{k=1}^{2}(-1)^{i+j+k}\left[\begin{array}{c}b_\rho\\ b_\varphi\\ b_z\end{array}\right]
\label{Eq.Tile_vector}
\end{eqnarray}
where the components $b_\rho$, $b_\varphi$ and $b_z$ along the local radial, azimuthal and axial directions are evaluated with the radius $R_i$, the angle $\varphi_j$ and the height $z_k$ of each corner. With the shorthands and functions of Eqs. \eqref{Eq.Tile_shorthands} and \eqref{Eq.Tile_functions} they are
\begin{eqnarray}
b_\rho &=& \frac{\bar z_k}{2\rho}\left[q(F-E)+\frac{(\rho+R_i)^2}{q}\left(F-\Pi_1\right)\right]+\sin\bar\varphi_j\,\mathcal{Y}\nonumber\\
b_\varphi &=& -\frac{\bar z_k\xi+\left(\rho^2+R_i^2\right)T}{2\rho}+\cos\bar\varphi_j\,\mathcal{Y}\nonumber\\
b_z &=& -qE+\frac{\rho^2-R_i^2+\bar z_k^2}{q}F+\rho\sin\bar\varphi_j\,U\nonumber\\
&&-\sum_\pm\frac{(s\pm R_i)(s\mp\rho)}{q}\Pi_2^\pm\nonumber\\
\mathcal{Y} &=& \bar z_kU+\rho\left(\cos\bar\varphi_j\,T-\sin\bar\varphi_j\,V\right)
\label{Eq.Tile_vector_functions}
\end{eqnarray}
where, as for the tensor, the first two components contain the contributions of the curved and planar faces and the third that of the end faces. Every term is real, and as the incomplete elliptic integrals are continuous functions of the amplitude, no correction is needed where $|\bar\varphi_j|$ exceeds $\pi$. On the cylinders $\rho=R_i$ the characteristic of $\Pi_1$ is infinite, and in the planes $z=z_k$ those of $\Pi_2^+$ and $\Pi_2^-$ are one and infinite. There the terms with $\Pi_1$, with $\Pi_2^\pm$ and with $\bar z_kU$ are replaced by their limits, which are zero. Only on the axis, on the edges, on the circles $\rho=R_i$ in the planes $z=z_k$ and on the lines $\sin\bar\varphi_j=0$ in these planes do the expressions contain further terms of the form $0\cdot\infty$ that must be replaced by their limits, and all these positions are among the special positions of the tensor. The expressions apply unchanged for $R_1=0$ and for $\varphi_2-\varphi_1=2\pi$, where the planar terms cancel. The gradient of Eq. \eqref{Eq.Tile_vector} reproduces the tensor of Eq. \eqref{Eq.Tile_tensor}, and we have verified Eq. \eqref{Eq.Tile_vector} against a direct numerical integration of the potential of the surface charge at points inside and outside the tile, also for $R_1=0$ and for $\varphi_2-\varphi_1=2\pi$, with deviations below $10^{-13}$. We remark that in the paper of Bj{\o}rk \cite{Bjoerk_2025} the vector of the upper end face, Eq. 21, is printed with the height $-h/2$ of the lower end face in place of $h/2$, so that the axial component of the vector vanishes as printed, and that the correction of Eq. 23 there, which compensates the jump of an elliptic integral of the third kind at a source azimuth $\pi$ away from that of the field point, is printed with the same sign on both sides, whereas it changes sign between them.

\subsubsection{Cylindrical tile, demagnetization factors}
No closed-form magnetometric factors of the tile have been reported. They follow from a numerical volume average of Eq. \eqref{Eq.Tile_tensor}, and for $\varphi_2-\varphi_1=2\pi$ they reduce to the factors of the ring of Sec. \ref{Sec.Ring}.

\subsection{Circular piece}
\label{Sec.Piece}
\begin{figure}[!ht]
\centering
\begin{minipage}[c]{0.52\linewidth}\centering
\begin{lrbox}{\geobox}
\begin{tikzpicture}[>=latex,font=\footnotesize,line cap=round,line join=round]
\def\pTa{20}                                         
\def\pTb{70}                                         
%
\def\pR{2.60}                                        
\pgfmathsetmacro{\pxa}{\pR*cos(\pTb)}                
\pgfmathsetmacro{\pxb}{\pR*cos(\pTa)}                
\pgfmathsetmacro{\pya}{\pR*sin(\pTa)}                
\pgfmathsetmacro{\pyb}{\pR*sin(\pTb)}                
\coordinate (O) at (0,0);
\coordinate (P1) at (\pxb,\pya);
\coordinate (P2) at (\pxa,\pyb);
\coordinate (P3) at (\pxa,\pya);
\draw[gray] (\pR,0) arc (0:90:\pR);
\filldraw[thick,fill=blue!5] (P1) arc (\pTa:\pTb:\pR) -- (P3) -- cycle;
\draw[dashed] (P1) -- (\pxb,\pyb) -- (P2);
\draw[densely dotted] (\pxa,0) -- (P3) -- (0,\pya);
\draw[densely dotted] (\pxb,0) -- (P1);
\draw[densely dotted] (0,\pyb) -- (P2);
\node[below] at (\pxa,0) {$x_1$};
\node[below] at (\pxb,0) {$x_2$};
\node[left] at (0,\pya) {$y_1$};
\node[left] at (0,\pyb) {$y_2$};
\draw[->] (O) -- ({\pR+0.50},0) node[below]{$x$};
\draw[->] (O) -- (0,{\pR+0.50}) node[left]{$y$};
\node[below left=-1pt] at (O) {$O$};
\draw (O) -- (P1);
\draw (O) -- (P2) node[pos=0.68,left=1pt]{$R$};
\draw[->] (1.40,0) arc (0:\pTa:1.40);
\node at ({0.5*\pTa}:1.78) {$\theta_1$};
\draw[->] (0.58,0) arc (0:\pTb:0.58);
\node at (47:0.84) {$\theta_2$};
\fill (P1) circle (1.2pt) node[right=1pt]{$1$};
\fill (P2) circle (1.2pt) node[above=1pt]{$2$};
\fill (P3) circle (1.2pt) node[below right=0pt]{$3$};
%
\begin{scope}[shift={(4.45cm,0.85cm)},x={(-0.866cm,-0.211cm)},y={(0.500cm,-0.366cm)},z={(0cm,0.906cm)}]
\def\qR{1.15}                                        
\def\qza{0}                                          
\pgfmathsetmacro{\qzb}{0.8*\qR}                      
\pgfmathsetmacro{\qxa}{\qR*cos(\pTb)}
\pgfmathsetmacro{\qxb}{\qR*cos(\pTa)}
\pgfmathsetmacro{\qya}{\qR*sin(\pTa)}
\pgfmathsetmacro{\qyb}{\qR*sin(\pTb)}
\draw[gray] plot[domain=0:360,samples=121,variable=\t] ({\qR*cos(\t)},{\qR*sin(\t)},{\qzb}) -- cycle;
\draw[gray] ({\qR*cos(150)},{\qR*sin(150)},{\qzb}) -- ({\qR*cos(150)},{\qR*sin(150)},{\qza})
  -- plot[domain=150:-30,samples=61,variable=\t] ({\qR*cos(\t)},{\qR*sin(\t)},{\qza})
  -- ({\qR*cos(-30)},{\qR*sin(-30)},{\qzb});
\fill[blue!12] plot[domain=\pTa:\pTb,samples=31,variable=\t] ({\qR*cos(\t)},{\qR*sin(\t)},{\qza})
  -- plot[domain=\pTb:\pTa,samples=31,variable=\t] ({\qR*cos(\t)},{\qR*sin(\t)},{\qzb}) -- cycle;
\filldraw[thick,fill=blue!5] plot[domain=\pTa:\pTb,samples=31,variable=\t] ({\qR*cos(\t)},{\qR*sin(\t)},{\qzb})
  -- (\qxa,\qya,\qzb) -- cycle;
\draw[thick] (\qxb,\qya,\qzb) -- (\qxb,\qya,\qza)
  -- plot[domain=\pTa:\pTb,samples=31,variable=\t] ({\qR*cos(\t)},{\qR*sin(\t)},{\qza})
  -- (\qxa,\qyb,\qzb);
\draw[dashed] (\qxa,\qya,\qzb) -- (\qxa,\qya,\qza);
\draw[dashed] (\qxb,\qya,\qza) -- (\qxa,\qya,\qza) -- (\qxa,\qyb,\qza);
\draw[->] (0,0,\qzb) -- (0,0,{\qzb+1.0}) node[above]{$z$};
\fill (\qxb,\qya,\qzb) circle (1.2pt) node[above=1pt]{$1$};
\fill (\qxa,\qyb,\qzb) circle (1.2pt) node[above right=-1pt]{$2$};
\fill (\qxa,\qya,\qzb) circle (1.2pt) node[above left=-1pt]{$3$};
\draw[gray] ($({\qR*cos(150)},{\qR*sin(150)},{\qzb})+(-0.866*0.12,0.5*0.12,0)$) -- ++(-0.866*0.38,0.5*0.38,0) node[right,black]{$z_2$};
\draw[gray] ($({\qR*cos(150)},{\qR*sin(150)},{\qza})+(-0.866*0.12,0.5*0.12,0)$) -- ++(-0.866*0.38,0.5*0.38,0) node[right,black]{$z_1$};
\end{scope}
\end{tikzpicture}
\end{lrbox}\fitbox
\end{minipage}\hfill
\begin{minipage}[c]{0.44\linewidth}\centering
\includegraphics[width=\linewidth]{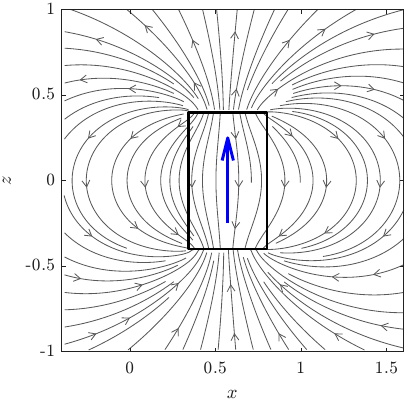}
\end{minipage}
\caption{Left, the circular piece of Sec. \ref{Sec.Piece} in a top view and in a three-dimensional view inside the cylinder of radius $R$ from which it is cut by two planes parallel to the coordinate planes. Its cross section is bounded by the arc from the angle $\theta_1$ to $\theta_2$, the vertical chord at $x=x_1$ and the horizontal chord at $y=y_1$, with the corners $1$, $2$ and $3$, and it extends from $z_1$ to $z_2$. The complementary piece is bounded by the same arc and the dashed chords through the corner $(x_2,y_2)$. Right, field lines of the in-plane part of $\mathbf{H}$ for $R=1$, $\theta_1=20^\circ$, $\theta_2=70^\circ$ and $z_{1,2}=\mp0.4$ magnetized along $z$, in the plane $y=0.6$ through the piece.}
\label{Fig.Piece}
\end{figure}
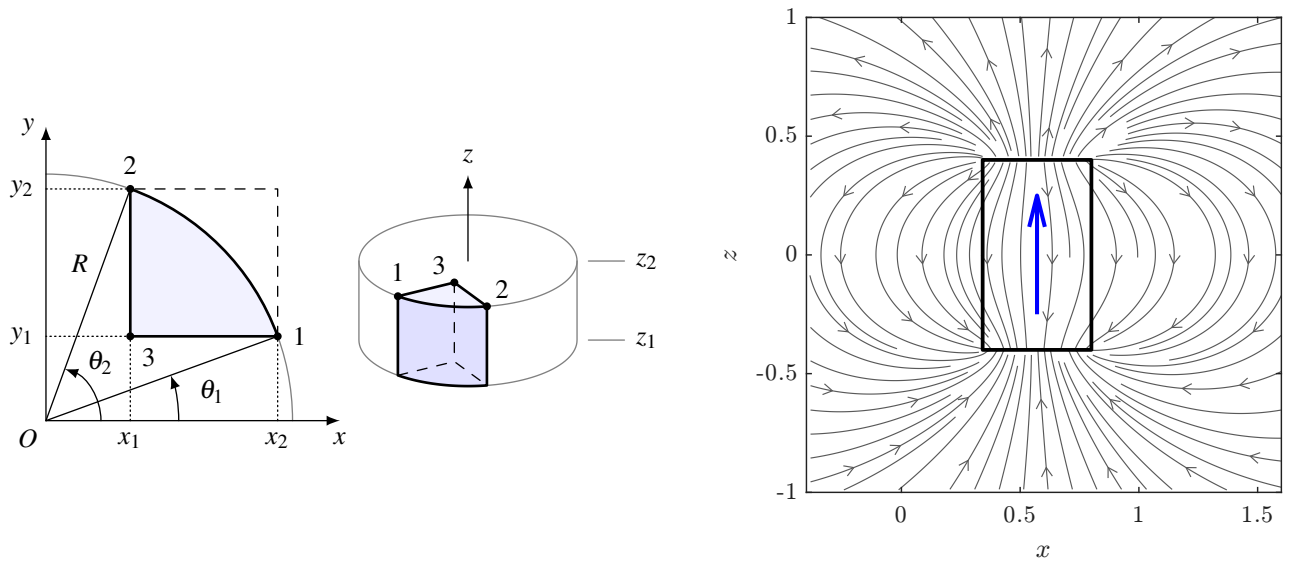
The cylindrical tile of Sec. \ref{Sec.Tile} divides a cylinder along radii and circles, whereas many magnet assemblies and most discretizations of magnetostatic problems are Cartesian. The missing building block, the part of a finite cylinder that is cut off by two planes parallel to the coordinate planes, has recently been treated by Nielsen and Bj{\o}rk \cite{Nielsen_2026}, who term it a circular piece and derive its point demagnetization tensor in closed form. The piece is specified by the radius $R$ of the cylinder, the angles $\theta_1$ and $\theta_2$ that bound its arc, and the heights $z_1$ and $z_2$ of its end faces, as shown in Fig. \ref{Fig.Piece}. Its cross section is bounded by the arc from the angle $\theta_1$ to $\theta_2$, by the vertical chord at $x_1=R\cos\theta_2$ and by the horizontal chord at $y_1=R\sin\theta_1$, so that the piece is enclosed by five surfaces, namely the curved surface, two planar chord surfaces and two end surfaces. The complementary piece, bounded by the same arc from the outside and by the chords through the opposite corner $(x_2,y_2)=(R\cos\theta_1,R\sin\theta_2)$, is obtained from the same expressions, and the two pieces together fill the rectangular prism $[x_1,x_2]\times[y_1,y_2]\times[z_1,z_2]$, which provides a check of the result against the prism tensor of Sec. \ref{Sec.Prism}.

For a circular piece, the field contribution of the curved surface is identical to that of the outer surface of the cylindrical tile \cite{Nielsen_2020,Slanovc_2022} and is expressed, after a rotation of the field point onto the $x$-axis, through six auxiliary integrals in incomplete elliptic integrals of the first, second and third kind and elementary functions, with an odd extension of the elliptic terms that makes them continuous when the azimuth of the field point lies within the angular span of the piece. The contributions of the two chord surfaces are those of the faces of the rectangular prism, Sec. \ref{Sec.Prism}, in terms of arctangents and logarithms. The end surfaces are not present in any other geometry, as they are bounded by two straight edges and a circular arc. The components $N_{xz}$ and $N_{yz}$ of an end surface reduce to the $z$-derivative terms of the curved and chord surfaces, which makes the symmetry of the tensor explicit, while $N_{zz}$ is the solid angle subtended by the end surface at the field point, obtained as the solid angle of the circular sector, in elliptic integrals of the third kind, minus the solid angles of two plane triangles \cite{VanOosterom_1983}. The result is given here for a piece in the first quadrant, $0<\theta_1<\theta_2<\pi/2$.

The field point is described by its distance $r=\sqrt{x^2+y^2}$ from the axis of the cylinder and its azimuth $\varphi=\n{atan2}(y,x)\in[0,2\pi)$, and a source point on the curved surface by its angle $\theta'$ and height $z'$, measured relative to the field point as $\psi=\theta'-\varphi$ and $\Delta z=z'-z$. The integration limits are then $\psi_k=\theta_k-\varphi$ and $\Delta z_k=z_k-z$ for $k=1,2$. With the shorthands
\begin{eqnarray}
q &=& \sqrt{R^2-2rR\cos\psi+r^2+\Delta z^2}\nonumber\\
w &=& \sqrt{(R+r)^2+\Delta z^2}\qquad\qquad m=\frac{4Rr}{w^2}\nonumber\\
n &=& \frac{4Rr}{(R+r)^2}\qquad\qquad \chi=\frac{\pi-\psi}{2}
\label{Eq.Piece_shorthands}
\end{eqnarray}
and the incomplete elliptic integrals $F=F(\chi|m)$, $E=E(\chi|m)$ and $\Pi=\Pi(\chi;n|m)$ of Eq. \eqref{Eq.elliptic_incomplete}, the curved surface contributes through the six functions \cite{Nielsen_2026}
\begin{eqnarray}
\mathcal{A}(\psi,\Delta z) &=& \frac{\Delta z}{2Rr^2(R+r)w}\left[-(r-R)(R^2+r^2)\Pi\right.\nonumber\\
&&\left.+(R+r)w^2E-(R+r)(2R^2+\Delta z^2)F\right]\nonumber\\
\mathcal{B}(\psi,\Delta z) &=& \frac{1}{4Rr^2}\left[(R^2-r^2)\ln\frac{q+\Delta z}{q-\Delta z}+2\Delta z\,q\right]\nonumber\\
\mathcal{C}(\psi,\Delta z) &=& -\frac{1}{2Rr^2}\left[(R^2+r^2)\ln(q+\Delta z)+\Delta z\,q\right]\nonumber\\
\mathcal{D}(\psi,\Delta z) &=& \frac{\Delta z}{2Rr^2w}\left[(r-R)^2\Pi+w^2E\right.\nonumber\\
&&\left.-(2r^2+2R^2+\Delta z^2)F\right]\nonumber\\
\mathcal{E}(\psi,\Delta z) &=& -\frac{1}{Rrw}\left[w^2E-(R^2+r^2+\Delta z^2)F\right]\nonumber\\
\mathcal{F}(\psi,\Delta z) &=& -\frac{q}{Rr}
\label{Eq.Piece_arc}
\end{eqnarray}
which are valid for $0\leq\psi\leq2\pi$. The limits $\psi_k$ lie in $(-2\pi,2\pi)$, and they straddle $\psi=0$ when the azimuth of the field point lies within the angular span of the piece. The functions $\mathcal{B}$, $\mathcal{C}$ and $\mathcal{F}$ depend on $\psi$ only through $\cos\psi$ and hold for negative $\psi$ as well, while $\mathcal{A}$, $\mathcal{D}$ and $\mathcal{E}$ must be replaced by their continuous odd extensions
\begin{eqnarray}
\tilde{f}(\psi,\Delta z) = \n{sgn}(\psi)\left[f(|\psi|,\Delta z)-f(0,\Delta z)\right]~.
\label{Eq.Piece_odd}
\end{eqnarray}
The two planar chord surfaces at $x'=x_1$ and $y'=y_1$ are faces of a rectangular prism. With the distance $d(x',y',z')=|\mathbf{r}-\mathbf{r}'|$ between the field point and a source point, they contribute through
\begin{eqnarray}
\mathcal{G}(y',z') &=& \atan\frac{(y-y')(z-z')}{(x-x_1)\,d(x_1,y',z')}\nonumber\\
\mathcal{H}(y',z') &=& \ln\left[z'-z+d(x_1,y',z')\right]\nonumber\\
\mathcal{I}(y',z') &=& \ln\left[y'-y+d(x_1,y',z')\right]\nonumber\\
\mathcal{J}(x',z') &=& \ln\left[z'-z+d(x',y_1,z')\right]\nonumber\\
\mathcal{L}(x',z') &=& \ln\left[x'-x+d(x',y_1,z')\right]\nonumber\\
\mathcal{K}(x',z') &=& \atan\frac{(x-x')(z-z')}{(y-y_1)\,d(x',y_1,z')}~.
\label{Eq.Piece_chord}
\end{eqnarray}
The surface integrals are evaluated with the double difference
\begin{eqnarray}
\left[f\right]_{p_1,q_1}^{p_2,q_2} &=& f(p_2,q_2)-f(p_1,q_2)\nonumber\\
&&-f(p_2,q_1)+f(p_1,q_1)
\label{Eq.Piece_dd}
\end{eqnarray}
which in the following is abbreviated to $[f]$, taken over $\psi_1\leq\psi\leq\psi_2$ and $\Delta z_1\leq\Delta z\leq\Delta z_2$ with the odd extensions of Eq. \eqref{Eq.Piece_odd} for the arc functions, over $y_1\leq y'\leq y_2$ and $z_1\leq z'\leq z_2$ for $\mathcal{G}$, $\mathcal{H}$ and $\mathcal{I}$, and over $x_1\leq x'\leq x_2$ and $z_1\leq z'\leq z_2$ for $\mathcal{J}$, $\mathcal{K}$ and $\mathcal{L}$. The element $N_{zz}$ is the solid angle subtended by the two end faces, which is written for an end face at height $z'$ as
\begin{eqnarray}
\mathcal{O}(z') = \n{sgn}(\Delta z)\left(\Omega_S-\Omega_{T_1}-\Omega_{T_2}\right)
\label{Eq.Piece_O}
\end{eqnarray}
where $\Omega_S$ is the solid angle of the circular sector $0\leq\rho'\leq R$, $\theta_1\leq\theta'\leq\theta_2$, and $\Omega_{T_1}$ and $\Omega_{T_2}$ are those of the two plane triangles that the sector contains in addition to the end face, with the vertices $O$, $1$, $3$ and $O$, $3$, $2$ of Fig. \ref{Fig.Piece}. The triangle solid angles are given by Eq. \eqref{Eq.Triangle_geometric} with the vectors $(-x,-y,\Delta z)$, $(x_2-x,y_1-y,\Delta z)$, $(x_1-x,y_2-y,\Delta z)$ and $(x_1-x,y_1-y,\Delta z)$ from the field point to the origin and to the points $1$, $2$ and $3$. The sector gives
\begin{eqnarray}
\Omega_S &=& \Biggl[\n{Sc}\left(2\psi,\frac{\varrho}{|\Delta z|}\right)-\frac{|\Delta z|}{2r\varrho w}\nonumber\\
&&\times\sum_\pm\pm\left(2rR-(rR+\varrho^2)\nu_\pm\right)\tilde{\Pi}(\chi;\nu_\pm|m)\Biggr]_{\psi_1}^{\psi_2}
\label{Eq.Piece_sector}
\end{eqnarray}
with $\varrho=\sqrt{r^2+\Delta z^2}$, the characteristics $\nu_\pm=2r/(r\pm\varrho)$, the single difference $[f]_{\psi_1}^{\psi_2}=f(\psi_2)-f(\psi_1)$, the function $\n{Sc}$ defined after Eq. \eqref{Eq.Tile_functions}, and $\tilde{\Pi}$ the odd extension of Eq. \eqref{Eq.Piece_odd} applied to $\Pi(\chi;\nu_\pm|m)$ as a function of $\psi$. With these functions and the rotation matrix
\begin{eqnarray}
\mathbb{T}(\varphi) = \left[\begin{array}{ccc}\cos\varphi&-\sin\varphi&0\\ \sin\varphi&\cos\varphi&0\\ 0&0&1\end{array}\right]
\end{eqnarray}
the point demagnetization tensor of the circular piece is \cite{Nielsen_2026}
\begin{eqnarray}
\mathbb{N} &=& \frac{R}{4\pi}\,\mathbb{T}(\varphi)\left[\begin{array}{ccc}-{[\mathcal{A}]}&-{[\mathcal{B}]}&{[\mathcal{E}]}\\ {[\mathcal{C}]}&{[\mathcal{D}]}&{[\mathcal{F}]}\\ {[\mathcal{E}]}&{[\mathcal{F}]}&0\end{array}\right]\mathbb{T}^T(\varphi)\nonumber\\
&&+\frac{1}{4\pi}\left[\begin{array}{ccc}{[\mathcal{G}]}&{[\mathcal{J}]}&{[\mathcal{I}]}\\ {[\mathcal{H}]}&{[\mathcal{K}]}&{[\mathcal{L}]}\\ {[\mathcal{I}]}&{[\mathcal{L}]}&\mathcal{O}(z_2)-\mathcal{O}(z_1)\end{array}\right]
\label{Eq.Piece_tensor}
\end{eqnarray}
where the first term stems from the curved surface and the second from the chord surfaces, while the third row and column contain the contributions of the end faces, whose arc and chord parts reduce to the $z$-derivative terms of the curved and chord surfaces. The in-plane blocks of the two matrices are not symmetric individually, but their sum is. On the planes $x=x_1$ and $y=y_1$ the arctangents of $\mathcal{G}$ and $\mathcal{K}$ tend to $\pm\pi/2$ depending on the side from which the plane is approached.

A piece in another quadrant is the mirror image of a first-quadrant piece. With the centre angle $\theta_0=(\theta_1+\theta_2)/2$, $s_x=\n{sgn}(\cos\theta_0)$, $s_y=\n{sgn}(\sin\theta_0)$ and $\mathbb{S}=\mathrm{diag}(s_x,s_y,1)$, its tensor is $\mathbb{S}\,\mathbb{N}^\n{I}(\mathbb{S}\mathbf{r})\,\mathbb{S}$, where $\mathbb{N}^\n{I}$ is the tensor of Eq. \eqref{Eq.Piece_tensor} of the reflected piece in the first quadrant, and a piece whose arc crosses a coordinate axis is split at the axis \cite{Nielsen_2026}. The tensor has been compared with a finite element computation by Nielsen and Bj{\o}rk \cite{Nielsen_2026}, and it is implemented in the open source framework MagTense \cite{MagTense}.

The demagnetization vector of the circular piece has not been reported. The tensor of Nielsen and Bj{\o}rk \cite{Nielsen_2026} was obtained directly from the field integrals, so that the potential does not follow from that derivation.

\subsubsection{Circular piece, demagnetization factors}
Neither the magnetometric nor the fluxmetric factors of the circular piece have been calculated. As for the tile of Sec. \ref{Sec.Tile}, the magnetometric factors follow from a numerical volume average of Eq. \eqref{Eq.Piece_tensor}.

\subsection{Ring (hollow cylinder) and cylindrical shell}
\label{Sec.Ring}
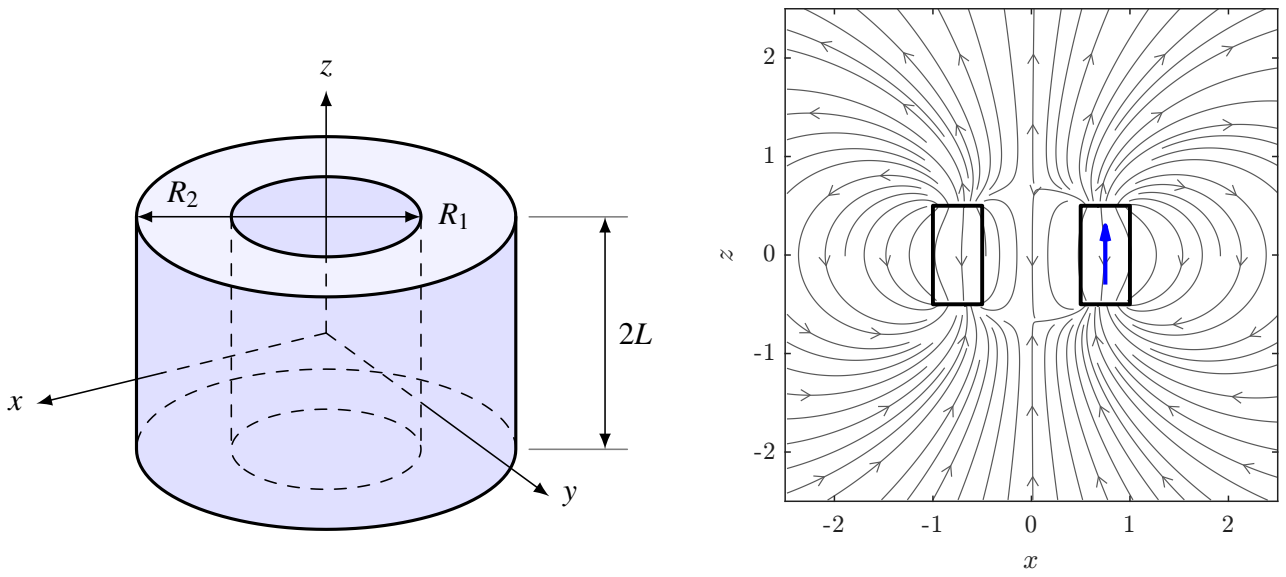
\begin{figure}[!ht]
\centering
\begin{minipage}[c]{0.52\linewidth}\centering
\begin{lrbox}{\geobox}
\begin{tikzpicture}[>=latex,font=\footnotesize,line cap=round,line join=round,
  x={(-0.866cm,-0.211cm)},y={(0.500cm,-0.366cm)},z={(0cm,0.906cm)}]
\def\rgRa{0.85}                                      
\def\rgRb{1.70}                                      
\def\rgL{1.15}                                       
\def\silA{150}                                       
\def\silB{-30}                                       
\pgfmathsetmacro{\rgzv}{\rgL-\rgRa*tan(25)}          
\coordinate (O) at (0,0,0);
\coordinate (T) at (0,0,\rgL);                       
\fill[blue!12] plot[domain=\silB:\silA,samples=61,variable=\t] ({\rgRb*cos(\t)},{\rgRb*sin(\t)},{-\rgL})
  -- plot[domain=\silA:\silB,samples=61,variable=\t] ({\rgRb*cos(\t)},{\rgRb*sin(\t)},{\rgL}) -- cycle;
\fill[blue!5] plot[domain=0:360,samples=121,variable=\t] ({\rgRb*cos(\t)},{\rgRb*sin(\t)},{\rgL}) -- cycle;
\fill[blue!12] plot[domain=0:360,samples=121,variable=\t] ({\rgRa*cos(\t)},{\rgRa*sin(\t)},{\rgL}) -- cycle;
\draw[dashed] plot[domain=0:360,samples=121,variable=\t] ({\rgRa*cos(\t)},{\rgRa*sin(\t)},{-\rgL}) -- cycle;
\draw[dashed] ({\rgRa*cos(\silA)},{\rgRa*sin(\silA)},{\rgL}) -- ({\rgRa*cos(\silA)},{\rgRa*sin(\silA)},{-\rgL});
\draw[dashed] ({\rgRa*cos(\silB)},{\rgRa*sin(\silB)},{\rgL}) -- ({\rgRa*cos(\silB)},{\rgRa*sin(\silB)},{-\rgL});
\draw[dashed] plot[domain=\silA:{\silB+360},samples=61,variable=\t] ({\rgRb*cos(\t)},{\rgRb*sin(\t)},{-\rgL});
\draw[dashed] (O) -- (\rgRb,0,0);
\draw[dashed] (O) -- (0,\rgRb,0);
\draw[dashed] (O) -- (0,0,\rgzv);
\draw[->] (\rgRb,0,0) -- ({\rgRb+1.30},0,0) node[left]{$x$};
\draw[->] (0,\rgRb,0) -- (0,{\rgRb+2.3},0) node[right]{$y$};
\draw[->] (0,0,\rgzv) -- (0,0,{\rgL+1.25}) node[above]{$z$};
\draw[thick] plot[domain=0:360,samples=121,variable=\t] ({\rgRb*cos(\t)},{\rgRb*sin(\t)},{\rgL}) -- cycle;
\draw[thick] plot[domain=0:360,samples=121,variable=\t] ({\rgRa*cos(\t)},{\rgRa*sin(\t)},{\rgL}) -- cycle;
\draw[thick] ({\rgRb*cos(\silA)},{\rgRb*sin(\silA)},{\rgL}) -- ({\rgRb*cos(\silA)},{\rgRb*sin(\silA)},{-\rgL})
  -- plot[domain=\silA:\silB,samples=61,variable=\t] ({\rgRb*cos(\t)},{\rgRb*sin(\t)},{-\rgL})
  -- ({\rgRb*cos(\silB)},{\rgRb*sin(\silB)},{\rgL});
\draw[->] (T) -- ({\rgRa*cos(\silA)},{\rgRa*sin(\silA)},\rgL) node[right=1pt]{$R_1$};
\draw[->] (T) -- ({\rgRb*cos(\silB)},{\rgRb*sin(\silB)},\rgL) node[pos=0.75,above=-1pt]{$R_2$};
\draw[gray] ({-0.866*(\rgRb+0.12)},{0.5*(\rgRb+0.12)},\rgL) -- ({-0.866*(\rgRb+1.0)},{0.5*(\rgRb+1.0)},\rgL);
\draw[gray] ({-0.866*(\rgRb+0.12)},{0.5*(\rgRb+0.12)},{-\rgL}) -- ({-0.866*(\rgRb+1.0)},{0.5*(\rgRb+1.0)},{-\rgL});
\draw[<->] ({-0.866*(\rgRb+0.8)},{0.5*(\rgRb+0.8)},{-\rgL}) -- ({-0.866*(\rgRb+0.8)},{0.5*(\rgRb+0.8)},\rgL) node[midway,right]{$2L$};
\end{tikzpicture}
\end{lrbox}\fitbox
\end{minipage}\hfill
\begin{minipage}[c]{0.44\linewidth}\centering
\includegraphics[width=\linewidth]{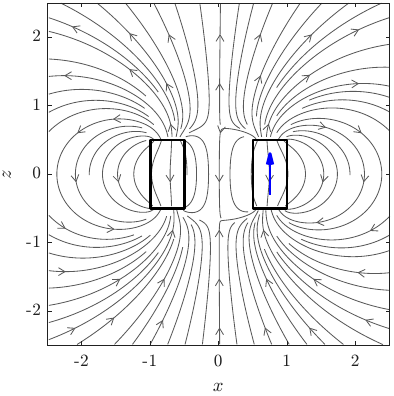}
\end{minipage}
\caption{Left, the ring or hollow cylinder of Sec. \ref{Sec.Ring} with inner radius $R_1$, outer radius $R_2$ and length $2L$. Hidden edges are dashed. Right, field lines of $\mathbf{H}$ in the $xz$-plane for $R_1/R_2=1/2$ and $L/R_2=1/2$ with an axial magnetization.}
\label{Fig.Ring}
\end{figure}


Consider a ring, i.e. a hollow cylinder, with outer radius $R_2$, inner radius $R_1=\gamma R_2$ and half-length $L$, with the aspect ratio $\tau=L/R_2$. This geometry is shown in Fig. \ref{Fig.Ring}.

A uniformly magnetized ring is the superposition of a solid cylinder of radius $R_2$ with magnetization $\mathbf{M}$ and a coaxial solid cylinder of radius $R_1$ and the same length with magnetization $-\mathbf{M}$, so that its point demagnetization tensor is the difference of two cylinder tensors \cite{Nguyen_2018},
\begin{eqnarray}
\mathbb{N}_\n{ring}(\rho,\varphi,z) = \mathbb{N}_\n{cyl}(\rho,\varphi,z;R_2)-\mathbb{N}_\n{cyl}(\rho,\varphi,z;R_1)
\label{Eq.Ring_tensor}
\end{eqnarray}
where $\mathbb{N}_\n{cyl}(\rho,\varphi,z;R)$ is the tensor of Eq. \eqref{Eq.Cyl_tensor} for a cylinder of radius $R$ and half-length $L$. The field $\mathbf{H}=-\mathbb{N}_\n{ring}\mathbf{M}$ then holds in the ring, in the bore and outside. 

Field expressions for the individual charged faces of the ring, the annular end faces and the cylindrical bands, have been given by Ravaud et al. \cite{Ravaud_2008}, with improved real forms by Babic and Akyel \cite{Babic_2008} and real closed forms of the charged disk and band in the appendix of Chen et al. \cite{Chen_1991}. For a uniform magnetization they are not needed, but they are the starting point for a radially magnetized ring, which is not uniformly magnetized and is therefore not described by a demagnetization tensor, see Sec. \ref{Sec.Halbach}. Fields of axially magnetized multipole rings with poles of alternating sign are given by Ausserlechner \cite{Ausserlechner_2012}, in closed form in the limit of a disk with vanishing inner and infinite outer radius. 

\subsubsection{Ring, demagnetization factors}
\label{Sec.Ring_D}
While superposition holds for the field and for the demagnetization vector, it does not for the magnetometric tensor, since the volume average over the ring also contains the field of each cylinder averaged over the volume of the other. The magnetometric factor of the ring of Fig. \ref{Fig.Ring}, i.e. of the hollow cylinder whose cross section in a plane through its axis is a rectangle of width $R_2-R_1$ and height $2L$, was derived by Beleggia, Vokoun and De Graef \cite{Beleggia_2009} using the Fourier approach \cite{Beleggia_2003,Tandon_2004}, starting from the shape amplitude of the ring,
\begin{eqnarray}
\mathcal{D}(k,k_z) = \frac{4\pi}{kk_z}\left[R_2J_1(kR_2)-R_1J_1(kR_1)\right]\sin(Lk_z)
\end{eqnarray}
which gives the axial factor as a single integral
\begin{eqnarray}
D_z(\gamma,\tau) &=& \frac{1}{\tau(1-\gamma^2)}\int_0^\infty\frac{dq}{q^2}\left(1-e^{-2q\tau}\right)\nonumber\\
&&\times\left[J_1(q)-\gamma J_1(\gamma q)\right]^2
\label{Eq.Ring_Dz_integral}
\end{eqnarray}
with $D_x=D_y=(1-D_z)/2$. The integral can be evaluated in closed form in terms of complete elliptic integrals. With the parameters
\begin{eqnarray}
m_1 = \frac{1}{1+\tau^2},\qquad m_2=\frac{\gamma^2}{\gamma^2+\tau^2},\qquad m_3=\gamma^2\nonumber\\
m_4=\frac{4\gamma}{(1+\gamma)^2+4\tau^2},\qquad n=\frac{4\gamma}{(1+\gamma)^2}
\end{eqnarray}
and the coefficients
\begin{eqnarray}
a_0 &=& 1+\gamma^3,\qquad a_1=(1-\tau^2)\sqrt{1+\tau^2},\nonumber\\
a_2 &=& \tau^2\sqrt{1+\tau^2}\nonumber\\
a_3 &=& (\gamma^2-\tau^2)\sqrt{\gamma^2+\tau^2},\qquad a_4=\tau^2\sqrt{\gamma^2+\tau^2}\nonumber\\
a_5 &=& 1+\gamma^2,\qquad a_6=1-\gamma^2,\nonumber\\
b_3 &=& \frac{3\tau^2(1-\gamma)^2}{\sqrt{(1+\gamma)^2+4\tau^2}}\nonumber\\
b_1 &=& \frac{1}{2}\left(1+\gamma^2-2\tau^2\right)\sqrt{(1+\gamma)^2+4\tau^2}\nonumber\\
b_2 &=& \frac{4\tau^2(2\tau^2+\gamma^2+1)-(1-\gamma^2)^2}{2\sqrt{(1+\gamma)^2+4\tau^2}}
\end{eqnarray}
the axial magnetometric factor of the ring is
\begin{eqnarray}
D_z(\gamma,\tau) &=& 1+\frac{4}{3\pi\tau(1-\gamma^2)}\left[a_0-a_1E(m_1)-a_2K(m_1)\right.\nonumber\\
&&-a_3E(m_2)-a_4K(m_2)-a_5E(m_3)+a_6K(m_3)\nonumber\\
&&\left.+b_1E(m_4)+b_2K(m_4)-b_3\Pi(n|m_4)\right]
\label{Eq.Ring_Dz_closed}
\end{eqnarray}
This is Eq. 11 of Beleggia et al. \cite{Beleggia_2009} with the symbols of their Table 1, where $\gamma$, $m_i$ and $n$ are denoted $\sigma$, $k_i$ and $h$. It reduces to the cylinder result, Eq. \eqref{Eq.Cyl_magnetometric}, for $\gamma\rightarrow0$ and we have verified it numerically against Eq. \eqref{Eq.Ring_Dz_integral}. Beleggia et al. \cite{Beleggia_2009} also give $D_z$ as a rapidly converging series of Legendre polynomials in powers of $\gamma$. 

\subsubsection{Ring, linear material}
For a finite hollow cylinder with non-zero susceptibility only numerical factors are available \cite{Parq_2017}, but the simple estimate $D_z^\n{hollow}\approx(1-\gamma^2)D_z^\n{solid}$ holds to within 10\% for $\gamma\leq0.7$, $2\leq\tau\leq20$ and $-0.5\leq\chi\leq100$ \cite{Parq_2017}.

\subsection{Torus}
\label{Sec.Torus}
\begin{figure}[!ht]
\centering
\begin{minipage}[c]{0.52\linewidth}\centering
\begin{lrbox}{\geobox}
\begin{tikzpicture}[>=latex,font=\footnotesize,line cap=round,line join=round,
  x={(-0.866cm,-0.211cm)},y={(0.500cm,-0.366cm)},z={(0cm,0.906cm)}]
\def\torR{2.0}                                       
\def\tora{0.70}                                      
\tikzset{declare function={
  wsil(\u)=atan(-cos(\u-60)/tan(25));
  torx(\u,\w)=(\torR+\tora*cos(\w))*cos(\u);
  tory(\u,\w)=(\torR+\tora*cos(\w))*sin(\u);
  torz(\w)=\tora*sin(\w);}}
\def\dimh{2.15}                                      
\fill[blue!12,even odd rule]
  plot[domain=0:360,samples=145,variable=\u] ({torx(\u,wsil(\u))},{tory(\u,wsil(\u))},{torz(wsil(\u))}) -- cycle
  plot[domain=21.80:98.20,samples=40,variable=\u] ({torx(\u,wsil(\u)+180)},{tory(\u,wsil(\u)+180)},{torz(wsil(\u)+180)})
  -- plot[domain=201.80:278.20,samples=40,variable=\u] ({torx(\u,wsil(\u)+180)},{tory(\u,wsil(\u)+180)},{torz(wsil(\u)+180)}) -- cycle;
\foreach \u/\wend in {15/123.40,45/115.77,75/115.77,105/123.40,135/149.90,165/183.50,
                      195/222.90,225/244.23,255/244.23,285/222.90,315/183.50,345/149.90}
  \draw[blue!30!gray!80,very thin] plot[domain={wsil(\u)}:\wend,samples=40,variable=\w] ({torx(\u,\w)},{tory(\u,\w)},{torz(\w)});
\draw[dashed] plot[domain=0:360,samples=145,variable=\u] ({\torR*cos(\u)},{\torR*sin(\u)},0) -- cycle;
\draw[thick] plot[domain=0:360,samples=145,variable=\u] ({torx(\u,wsil(\u))},{tory(\u,wsil(\u))},{torz(wsil(\u))}) -- cycle;
\draw[thick] plot[domain=-9.46:129.46,samples=73,variable=\u] ({torx(\u,wsil(\u)+180)},{tory(\u,wsil(\u)+180)},{torz(wsil(\u)+180)});
\draw[thick] plot[domain=201.80:278.20,samples=40,variable=\u] ({torx(\u,wsil(\u)+180)},{tory(\u,wsil(\u)+180)},{torz(wsil(\u)+180)});
\draw (0,0,0) -- (0.549,0,0);
\draw[dashed] (0.549,0,0) -- ({\torR+\tora},0,0);
\draw[->] ({\torR+\tora},0,0) -- (3.65,0,0) node[left]{$x$};
\draw (0,0,0) -- (0,0.383,0);
\draw[dashed] (0,0.383,0) -- (0,{\torR+\tora},0);
\draw[->] (0,{\torR+\tora},0) -- (0,4.0,0) node[right]{$y$};
\draw[->] (0,0,0) -- (0,0,{\dimh+0.85}) node[above]{$z$};
\draw[gray] ({-0.866*\torR},{0.5*\torR},1.32) -- ({-0.866*\torR},{0.5*\torR},{\dimh+0.2});
\draw[gray] ({-0.866*(\torR+\tora)},{0.5*(\torR+\tora)},0.12) -- ({-0.866*(\torR+\tora)},{0.5*(\torR+\tora)},{\dimh+0.2});
\draw[<->] (0,0,\dimh) -- ({-0.866*\torR},{0.5*\torR},\dimh) node[midway,above]{$R$};
\draw[<->] ({-0.866*\torR},{0.5*\torR},\dimh) -- ({-0.866*(\torR+\tora)},{0.5*(\torR+\tora)},\dimh) node[midway,above]{$a$};
\end{tikzpicture}
\end{lrbox}\fitbox
\end{minipage}\hfill
\begin{minipage}[c]{0.44\linewidth}\centering
\includegraphics[width=\linewidth]{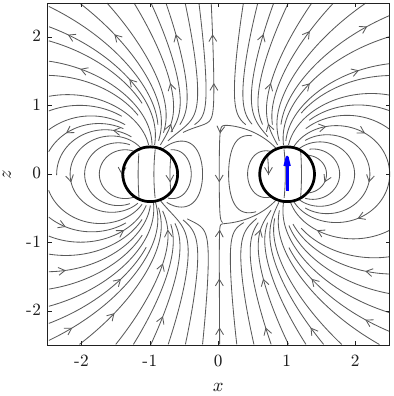}
\end{minipage}
\caption{Left, the ring torus of Sec. \ref{Sec.Torus} with major radius $R$, minor radius $a$ and its symmetry axis along $z$. The dashed line is the circle through the centres of the tube, and the thin lines are meridians of the tube. Right, field lines of $\mathbf{H}$ in the $xz$-plane from Eq. \eqref{Eq.Torus_vector} for $a=0.4R$ magnetized along $z$.}
\label{Fig.Torus}
\end{figure}
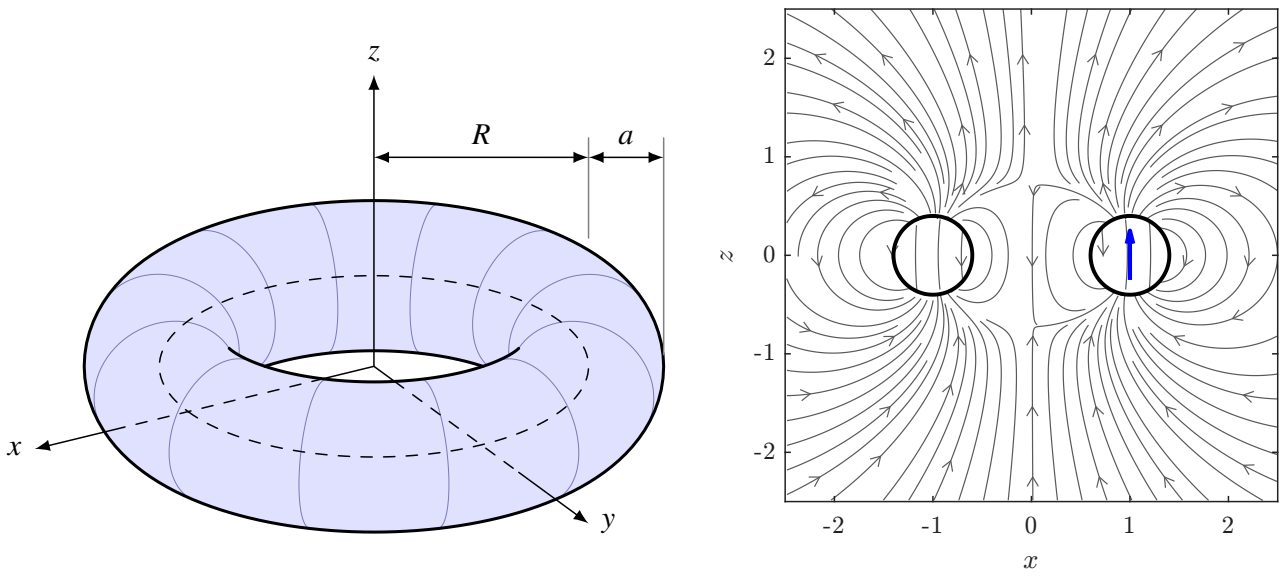

Consider a ring torus with its symmetry axis along $z$, major radius $R$, which is the distance from the axis to the centre of the tube, and minor radius $a<R$, the radius of the tube, with the aspect ratio $\alpha=a/R$. The geometry is shown in Fig. \ref{Fig.Torus}. This geometry was considered by Beleggia, De Graef and Millev \cite{Beleggia_2009b} in the toroidal coordinates $(\eta,\theta,\psi)$, with $\psi$ the azimuth and
\begin{eqnarray}
\rho &=& \frac{c\sinh\eta}{\cosh\eta-\cos\theta}\qquad z=\frac{c\sin\theta}{\cosh\eta-\cos\theta}\nonumber\\
c &=& \sqrt{R^2-a^2}~.
\label{Eq.Torus_coordinates}
\end{eqnarray}
The inverse relations are
\begin{eqnarray*}
\cosh\eta &=& \frac{\rho^2+z^2+c^2}{\sqrt{[(\rho+c)^2+z^2][(\rho-c)^2+z^2]}}\\
\tan\theta &=& \frac{2cz}{\rho^2+z^2-c^2}~.
\end{eqnarray*}
The surface of the torus is $\cosh\eta=1/\alpha$, the material is the region $\cosh\eta>1/\alpha$, and the hole and the outside both have $\cosh\eta<1/\alpha$.

The demagnetization vector is a series of toroidal functions, the Legendre functions $P_{n-1/2}$ and $Q_{n-1/2}$ of half-integer degree. With $x_0=1/\alpha$ and $\Delta=\cosh\eta-\cos\theta$ it is
{\setlength{\arraycolsep}{3pt}\begin{eqnarray}
\Psi_z &=& R\sqrt{\Delta}\sum_{n=1}^{\infty}D_n\sin n\theta\nonumber\\
&&\times\left\{\begin{array}{ll} P_{n-\frac12}(x_0)\,Q_{n-\frac12}(\cosh\eta) & \cosh\eta\geq x_0\\[4pt] Q_{n-\frac12}(x_0)\,P_{n-\frac12}(\cosh\eta) & \cosh\eta\leq x_0\end{array}\right.\nonumber\\
\Psi_x+\mathrm{i}\Psi_y &=& R\,\mathrm{e}^{\mathrm{i}\psi}\sqrt{\Delta}\sum_{n=0}^{\infty}E_n\cos n\theta\nonumber\\
&&\times\left\{\begin{array}{ll} P^1_{n-\frac12}(x_0)\,Q^1_{n-\frac12}(\cosh\eta) & \cosh\eta\geq x_0\\[4pt] Q^1_{n-\frac12}(x_0)\,P^1_{n-\frac12}(\cosh\eta) & \cosh\eta\leq x_0\end{array}\right.\nonumber\\
D_n &=& \frac{4\sqrt2\,n(2n+1)}{3\pi}\frac{\sqrt{1-\alpha^2}}{\alpha}\left[Q_{n-\frac12}(x_0)\right.\nonumber\\
&&\left.-\alpha\,Q_{n+\frac12}(x_0)\right]\nonumber\\
E_n &=& \frac{4\sqrt2\,\varepsilon_n}{3\pi}\frac{1-\alpha^2}{\alpha}\nonumber\\
&&\times\left[Q_{n-\frac12}(x_0)+\frac{Q^1_{n-\frac12}(x_0)}{2\sqrt{1-\alpha^2}\,(n^2-\frac14)}\right]
\label{Eq.Torus_vector}
\end{eqnarray}}
where $\varepsilon_0=1$ and $\varepsilon_n=2$ for $n\geq1$, and the associated functions are $P^1_\nu(x)=\sqrt{x^2-1}\,dP_\nu/dx$ and $Q^1_\nu(x)=-\sqrt{x^2-1}\,dQ_\nu/dx$. Here $Q^1_{n-\frac12}$ is positive for all $n$ and $P^1_{n-\frac12}$ for $n\geq1$, while $P^1_{-\frac12}$ is negative. The functions of lowest degree are
\begin{eqnarray}
P_{-\frac12}(\cosh\eta) &=& \frac{2}{\pi}\mathrm{e}^{-\eta/2}K(1-\mathrm{e}^{-2\eta})\nonumber\\
P_{\frac12}(\cosh\eta) &=& \frac{2}{\pi}\mathrm{e}^{\eta/2}E(1-\mathrm{e}^{-2\eta})\nonumber\\
Q_{-\frac12}(\cosh\eta) &=& 2\mathrm{e}^{-\eta/2}K(\mathrm{e}^{-2\eta})\nonumber\\
Q_{\frac12}(\cosh\eta) &=& 2\mathrm{e}^{\eta/2}\left[K(\mathrm{e}^{-2\eta})-E(\mathrm{e}^{-2\eta})\right]
\label{Eq.Torus_seeds}
\end{eqnarray}
and those of higher degree follow from the recurrence $(n+\frac12)F_{n+\frac12}=2nxF_{n-\frac12}-(n-\frac12)F_{n-\frac32}$, which is stable upward for $P$ and downward for $Q$, while the derivatives follow from $(x^2-1)F_\nu'=(\nu+1)(F_{\nu+1}-xF_\nu)$. The terms decay geometrically with $n$, so that few terms are needed for a thin torus and a few hundred for $\alpha$ close to one. The point tensor follows as $N_{ij}=\partial\Psi_j/\partial r_i$. The axial component $\Psi_z$ is given by Beleggia et al. \cite{Beleggia_2009b}, where Eq. 2.12 holds with the positive $Q^1_\nu$ defined above, while the transverse components are derived in the present work with the same expansion of the inverse distance. We have verified the tensor obtained from Eq. \eqref{Eq.Torus_vector} against a direct integration of the surface charge at points in the material, in the hole and outside, with deviations below $10^{-10}$. At the centre of the hole the tensor is diagonal with the closed form \cite{Beleggia_2009b}
\begin{eqnarray}
N_{zz}(0) &=& \frac{1}{3}\left[(1-\alpha)(1+2\alpha^2)K\left(\frac{4\alpha}{(1+\alpha)^2}\right)\right.\nonumber\\
&&\left.-(1+\alpha)(1-2\alpha^2)E\left(\frac{4\alpha}{(1+\alpha)^2}\right)\right]
\label{Eq.Torus_centre}
\end{eqnarray}
and $N_{xx}(0)=N_{yy}(0)=-N_{zz}(0)/2$.

\subsubsection{Torus, demagnetization factors}
The magnetometric tensor is diagonal with $D_x=D_y=(1-D_z)/2$, and the axial factor is \cite{Beleggia_2009b}
\begin{eqnarray}
D_z &=& \frac{32(1-\alpha^2)^{3/2}}{9\pi^2\alpha^4}\sum_{n=1}^\infty n^2(2n+1)^2P_{n-\frac12}(x_0)Q_{n-\frac12}(x_0)\nonumber\\
&&\times\left[Q_{n-\frac12}(x_0)-\alpha Q_{n+\frac12}(x_0)\right]^2
\label{Eq.Torus_Dz}
\end{eqnarray}
which is Eq. 2.26 of Beleggia et al. \cite{Beleggia_2009b} written without the associated function. For a thin torus it reduces to
\begin{eqnarray}
D_z = \frac{1}{2}+\frac{\alpha^2}{16}\left[\ln\frac{8}{\alpha}-2\right]+O(\alpha^4\ln\alpha)
\label{Eq.Torus_thin}
\end{eqnarray}
which we derive here and which agrees with Eq. \eqref{Eq.Torus_Dz} to $1.3\times10^{-9}$ for $\alpha=0.01$. The axial factor stays close to $1/2$ for all ring tori. It rises to a maximum of $0.5097$ at $\alpha=0.508$, returns to $1/2$ at $\alpha=0.827$ and reaches $0.4860$ for the horn torus, $\alpha=1$, so that two tori of different aspect ratio can have the same factors \cite{Beleggia_2009b}. We have verified Eq. \eqref{Eq.Torus_Dz} against the volume average of the point tensor to $10^{-11}$. For $\alpha>1$ the torus intersects itself, and Beleggia et al. \cite{Beleggia_2009b} give the factors of the outer apple-shaped and the inner lemon-shaped body as double integrals of complete elliptic integrals. The prefactors of these integrals, Eqs. 3.19 and 3.25 of that reference, are a factor of two too small, and the polynomial fits of Table 2 there do not reproduce the apple and lemon factors, e.g. for $R/a=0.5$ we find $D_z=0.4207$ for the apple and $0.2191$ for the lemon, against $0.4377$ and $0.2685$ from the fits. Several intermediate expressions of Beleggia et al. \cite{Beleggia_2009b}, Eqs. 2.16 to 2.18, 2.22, 2.23 and 2.25, also carry sign errors, and the second line of Eq. 2.25 lacks a factor $1/\pi$. These errors cancel or do not affect Eq. \eqref{Eq.Torus_Dz}.

\subsection{Cone, truncated cone and conical sector}
\label{Sec.Cone}
\begin{figure}[!ht]
\centering
\begin{minipage}[c]{0.52\linewidth}\centering
\begin{lrbox}{\geobox}
\begin{tikzpicture}[>=latex,font=\footnotesize,line cap=round,line join=round,
  x={(-0.866cm,-0.211cm)},y={(0.500cm,-0.366cm)},z={(0cm,0.906cm)}]
\def\conetheta{28}                                   
\def\coneell{4.0}                                    
\pgfmathsetmacro{\coneL}{\coneell*cos(\conetheta)}   
\pgfmathsetmacro{\coneR}{\coneell*sin(\conetheta)}   
\pgfmathsetmacro{\silA}{60+acos(tan(\conetheta)*tan(25))}   
\pgfmathsetmacro{\silB}{60-acos(tan(\conetheta)*tan(25))}   
\draw[->] (0,0,0) -- (3.3,0,0) node[left]{$x$};
\draw[->] (0,0,0) -- (0,4.2,0) node[right]{$y$};
\fill[blue!12] (0,0,0) -- plot[domain=\silB:\silA,samples=60,variable=\t] ({\coneR*cos(\t)},{\coneR*sin(\t)},{\coneL}) -- cycle;
\filldraw[thick,fill=blue!5] plot[domain=0:360,samples=121,variable=\t] ({\coneR*cos(\t)},{\coneR*sin(\t)},{\coneL}) -- cycle;
\draw[thick] ({\coneR*cos(\silA)},{\coneR*sin(\silA)},{\coneL}) -- (0,0,0) -- ({\coneR*cos(\silB)},{\coneR*sin(\silB)},{\coneL});
\draw[dashed] (0,0,0) -- (0,0,\coneL);
\draw[->] (0,0,\coneL) -- (0,0,{\coneL+1.3}) node[above]{$z$};
\draw[->] (0,0,\coneL) -- ({\coneR*cos(\silB)},{\coneR*sin(\silB)},\coneL) node[midway,above]{$R_\n{b}$};
\draw[gray] ({-0.866*\coneR},{0.5*\coneR},\coneL) -- ({-0.866*(\coneR+1.0)},{0.5*(\coneR+1.0)},\coneL);
\draw[gray] (0,0,0) -- ({-0.866*(\coneR+1.0)},{0.5*(\coneR+1.0)},0);
\draw[<->] ({-0.866*(\coneR+0.8)},{0.5*(\coneR+0.8)},0) -- ({-0.866*(\coneR+0.8)},{0.5*(\coneR+0.8)},\coneL) node[midway,right]{$L$};
\draw plot[domain=0:\conetheta,samples=20,variable=\t] ({1.5*sin(\t)*cos(\silA)},{1.5*sin(\t)*sin(\silA)},{1.5*cos(\t)});
\node at ({1.82*sin(0.5*\conetheta)*cos(\silA)},{1.82*sin(0.5*\conetheta)*sin(\silA)},{1.82*cos(0.5*\conetheta)}) {$\theta$};
\node[left] at ({0.55*\coneR*cos(\silB)},{0.55*\coneR*sin(\silB)},{0.55*\coneL}) {$\ell$};
\end{tikzpicture}
\end{lrbox}\fitbox
\end{minipage}\hfill
\begin{minipage}[c]{0.44\linewidth}\centering
\includegraphics[width=\linewidth]{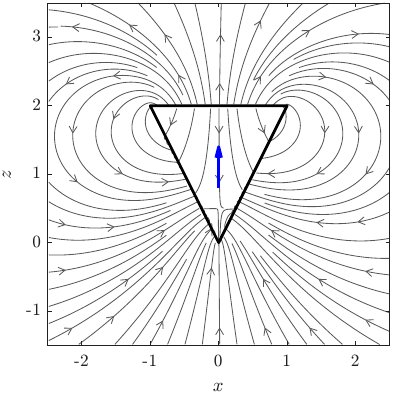}
\end{minipage}
\caption{Left, the solid cone of Sec. \ref{Sec.Cone} with its apex at the origin, axis along $z$, height $L$, base radius $R_\n{b}$, half-opening angle $\theta$ and slant length $\ell=\sqrt{L^2+R_\n{b}^2}$. Right, field lines of $\mathbf{H}$ in the $xz$-plane from Eq. \eqref{Eq.Cone_tensor} for $R_\n{b}=1$ and $L=2$ with an axial magnetization.}
\label{Fig.Cone}
\end{figure}
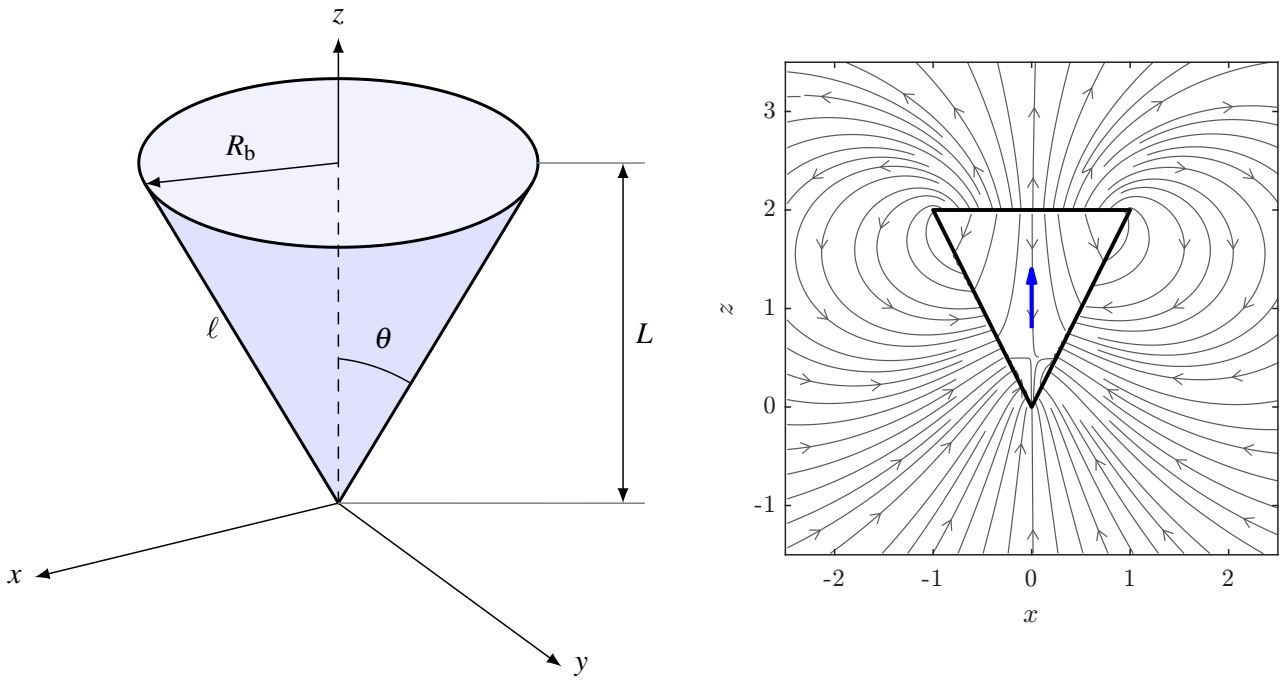


Consider a solid circular cone with its apex at the origin and its axis along $z$, with height $L$ and base radius $R_\n{b}$, so that the base is the disk $\rho\leq R_\n{b}$ in the plane $z=L$. The geometry is shown in Fig. \ref{Fig.Cone}. The expressions below are most compact in terms of the half-opening angle $\theta$ and the slant length $\ell$ of the lateral surface,
\begin{eqnarray}
\theta = \atan\frac{R_\n{b}}{L}\qquad\qquad \ell=\sqrt{L^2+R_\n{b}^2}
\label{Eq.Cone_geometry}
\end{eqnarray}
so that $L=\ell\cos\theta$ and $R_\n{b}=\ell\sin\theta$. For an axial magnetization $\mathbf{M}=M\hat{\mathbf{z}}$ the base carries the charge $\sigma=M$ and the lateral surface the charge $\sigma=-M\sin\theta$, while for a transverse magnetization $\mathbf{M}=M\hat{\mathbf{x}}$ only the lateral surface is charged, with $\sigma=M\cos\theta\cos\varphi'$.

Nguyen \cite{Nguyen_2020a,Nguyen_2020b} derived the three field components for both magnetization directions, and hence for an arbitrary uniform magnetization, at any point inside and outside the cone. There the integral over the slant coordinate of the lateral surface is carried out analytically, but the remaining integral over the azimuth of the source point was left for numerical evaluation, so that the field is given in closed form on the axis only. Hart et al. \cite{Hart_2020} expanded the inverse distance in toroidal harmonics and obtained the potential and the field of the axially magnetized truncated cone as series of Gauss and Appell hypergeometric functions, again with closed forms on the axis only. Smith et al. \cite{Smith_2021} computed the field of a conical sheet of uniform azimuthal current, which is the equivalent surface current $M\cos\theta$ of the axially magnetized truncated cone, and obtained the field off the axis as integrals of toroidal functions or as series of Appell hypergeometric functions. The azimuthal integral was recently carried out by Bj{\o}rk \cite{Bjoerk_2026_cone}, which gives all nine elements of the point demagnetization tensor and the three components of the demagnetization vector, at any point inside or outside the cone, in terms of elementary functions, complete elliptic integrals of the first, second and third kind and a single scalar function of the field point, $I_0$, which cannot be reduced to elliptic integrals and is given as a one-dimensional integral. These expressions are given below.

The field point is described by its cylindrical coordinates $(\rho,\varphi,z)$ and by its distance $c=\sqrt{\rho^2+z^2}$ from the apex. With the shorthands
\begin{eqnarray}
A &=& \rho\sin\theta\qquad\qquad B=z\cos\theta\nonumber\\
\varrho_\pm &=& \sqrt{(\rho\pm R_\n{b})^2+(z-L)^2}\nonumber\\
m &=& \frac{4\rho R_\n{b}}{\varrho_+^2}\nonumber\\
g_\pm &=& c\pm B\mp A\qquad\qquad n_\pm=\mp\frac{2A}{g_\pm}\nonumber\\
e_\pm &=& |c\cos\theta\pm z|\nonumber\\
h_\pm &=& A^2-B(B\pm c)\nonumber\\
k_\pm &=& (c\pm B)^2(c\mp B)\pm A^2B
\label{Eq.Cone_shorthands}
\end{eqnarray}
where $\varrho_+$ and $\varrho_-$ are the distances from the field point to the far and the near point of the rim of the base, and with the complete elliptic integrals $K=K(m)$, $E=E(m)$ and $\Pi_\pm=\Pi(n_\pm|m)$ of Eq. \eqref{Eq.elliptic_complete}, the lateral surface contributes through the four functions \cite{Bjoerk_2026_cone}
\begin{eqnarray}
\mathcal{A} &=& \frac{\pi}{A}\left[\frac{c-B}{e_-}-\frac{c+B}{e_+}\right]\nonumber\\
&&-\frac{2}{A\varrho_+}\left[\frac{(c-B)(c-\ell)}{g_-}\Pi_-\right.\nonumber\\
&&\left.-\frac{(c+B)(c+\ell)}{g_+}\Pi_++2\ell K\right]\nonumber\\
\mathcal{B} &=& \frac{\pi}{A}\left[\frac{h_-}{e_-}+\frac{h_+}{e_+}\right]\nonumber\\
&&-\frac{2}{A\varrho_+}\left[\frac{h_-(c-\ell)}{g_-}\Pi_-+\frac{h_+(c+\ell)}{g_+}\Pi_+\right]\nonumber\\
&&-\frac{4\ell}{Am\varrho_+}\left[(2-m)A+mB\right]K+\frac{8\ell}{m\varrho_+}E\nonumber\\
\mathcal{C} &=& \frac{\pi}{A^2}\left[\frac{k_-}{e_-}-\frac{k_+}{e_+}\right]\nonumber\\
&&-\frac{2}{A^2\varrho_+}\left[\frac{k_-(c-\ell)}{g_-}\Pi_--\frac{k_+(c+\ell)}{g_+}\Pi_+\right]\nonumber\\
&&-\frac{4}{A^2m^2\varrho_+}\left[8A^2\ell-2m\left(Ac^2+4A^2\ell-AB\ell\right)\right.\nonumber\\
&&\left.+m^2\left(Ac^2+2A^2\ell-AB\ell+(c^2-B^2)\ell\right)\right]K\nonumber\\
&&+\frac{8}{Am^2\varrho_+}\left[4A\ell-m\left(c^2+(2A-B)\ell\right)\right]E\nonumber\\
\mathcal{D} &=& \pi c\left[\frac{1}{e_-}-\frac{1}{e_+}\right]\nonumber\\
&&-\frac{2c}{\varrho_+}\left[\frac{c-\ell}{g_-}\Pi_--\frac{c+\ell}{g_+}\Pi_+\right]-\frac{8\ell}{\varrho_+}K
\label{Eq.Cone_functions}
\end{eqnarray}
and through the function
\begin{eqnarray}
I_0 &=& \int_0^{2\pi}\ln\frac{c+\Delta+\ell}{c+\Delta-\ell}\,d\psi\nonumber\\
\Delta &=& \sqrt{\rho^2+R_\n{b}^2-2\rho R_\n{b}\cos\psi+(z-L)^2}
\label{Eq.Cone_I0}
\end{eqnarray}
where $\Delta$ is the distance from the field point to the point of the rim of the base at the relative azimuth $\psi$. Up to a factor of $1/4\pi$ the function $I_0$ is the potential of a uniformly charged straight line from the apex to the rim, integrated over all azimuths. It is positive everywhere, its integrand is smooth except for field points on the lateral surface, where it has an integrable logarithmic singularity at one azimuth, and on the axis it reduces to $I_0=2\pi\ln[(\ell-z\cos\theta+\rho_1)/(|z|-z\cos\theta)]$ with $\rho_1$ defined below. With the three combinations
\begin{eqnarray}
\mathcal{P} &=& \rho\mathcal{A}-\sin\theta\,\mathcal{C}\nonumber\\
\mathcal{Q} &=& z\mathcal{A}-\cos\theta\,\mathcal{B}\nonumber\\
\mathcal{R} &=& \rho\mathcal{A}-\sin\theta\left(\mathcal{D}+I_0\right)
\label{Eq.Cone_combinations}
\end{eqnarray}
the point demagnetization tensor of the cone is \cite{Bjoerk_2026_cone}
\begin{equation}
\begin{split}
&\mathbb{N} = \Theta(\mathbf{r})\left[\begin{array}{ccc}0&0&0\\ 0&0&0\\ 0&0&1\end{array}\right]-\frac{\sin\theta\cos\theta}{8\pi}\\
&\quad\times\left[\begin{array}{ccc}
\mathcal{R}+\mathcal{P}\cos2\varphi & \mathcal{P}\sin2\varphi & 2\mathcal{Q}\cos\varphi\\[4pt]
\mathcal{P}\sin2\varphi & \mathcal{R}-\mathcal{P}\cos2\varphi & 2\mathcal{Q}\sin\varphi\\[4pt]
2\mathcal{Q}\cos\varphi & 2\mathcal{Q}\sin\varphi & -2\mathcal{R}
\end{array}\right]
\end{split}
\label{Eq.Cone_tensor}
\end{equation}
where $\Theta(\mathbf{r})$ is one inside the cone and zero outside. The first two columns are the field of the transversely magnetized cone. The third column, the field of the axially magnetized cone, follows from the symmetry and the trace of the tensor, so that the charge on the base does not have to be integrated separately. The function $I_0$ enters only through $\mathcal{R}$, i.e. as a traceless term proportional to $I_0\,\mathrm{diag}(1,1,-2)$, and all other parts of the tensor are closed-form expressions.

The demagnetization vector of Eq. \eqref{Eq.demag_vector} is given by the same elliptic integrals and by three further functions of the lateral surface \cite{Bjoerk_2026_cone}
\begin{eqnarray}
\mathcal{U} &=& \frac{4\varrho_+}{3m}\left[2(1-m)K+(m-2)E\right]\nonumber\\
\mathcal{V} &=& \frac{\pi}{A^2}\left[2c-e_--e_+\right]\nonumber\\
&&+\frac{2}{A^2\varrho_+}\left[(c-B-A)(c-\ell)\Pi_-\right.\nonumber\\
&&\left.+(c+B+A)(c+\ell)\Pi_+\right]\nonumber\\
&&-\frac{4}{A^2m\varrho_+}\left[m\left(c^2+(A+B)\ell\right)-2A\ell\right]K\nonumber\\
&&-\frac{8\ell}{Am\varrho_+}E\nonumber\\
\mathcal{W} &=& \frac{\pi}{A^3}\left[(c+B)e_+-(c-B)e_--4Bc\right]\nonumber\\
&&+\frac{2}{A^3\varrho_+}\left[(c-B)(c-B-A)(c-\ell)\Pi_-\right.\nonumber\\
&&\left.-(c+B)(c+B+A)(c+\ell)\Pi_+\right]\nonumber\\
&&-\frac{4}{3A^3m^2\varrho_+}\left[-8A^2\ell+2m\left(3Ac^2+4A^2\ell+3AB\ell\right)\right.\nonumber\\
&&\left.-3m^2\left(Ac^2+2Bc^2+AB\ell+B^2\ell+c^2\ell\right)\right]K\nonumber\\
&&+\frac{8}{3A^2m^2\varrho_+}\left[m\left(3c^2+(2A+3B)\ell\right)\right.\nonumber\\
&&\left.-4A\ell\vphantom{\left(3c^2\right)}\right]E
\label{Eq.Cone_vector_functions}
\end{eqnarray}
together with the potential of the uniformly charged base. With the distance from the field point to the centre of the base and two further elliptic integrals
\begin{eqnarray}
\varrho_0 &=& \sqrt{\rho^2+(z-L)^2}\nonumber\\
\Pi_\n{b}^\pm &=& \Pi\left(\frac{2\rho}{\rho\pm\varrho_0}\,\Big|\,m\right)
\end{eqnarray}
the vector is
\begin{eqnarray}
\boldsymbol{\Psi} &=& \frac{1}{4\pi}\left[\begin{array}{c}
\sin\theta\cos\theta\,\mathcal{T}\cos\varphi\\[4pt]
\sin\theta\cos\theta\,\mathcal{T}\sin\varphi\\[4pt]
\mathcal{T}_\n{b}-\sin^2\theta\left(4\varrho_+E-2\pi c+BI_0+A^2\mathcal{V}\right)
\end{array}\right]\nonumber\\
\mathcal{T} &=& \mathcal{U}+AB\,\mathcal{V}+\frac{A^2}{2}\mathcal{W}+\frac{A}{2}I_0\nonumber\\
\mathcal{T}_\n{b} &=& 2\varrho_+E+\frac{2(R_\n{b}^2-\varrho_0^2)}{\varrho_+}K-2\pi|z-L|\nonumber\\
&&+\frac{2}{\varrho_+}\left[(\varrho_0-R_\n{b})(\varrho_0-\rho)\Pi_\n{b}^+\right.\nonumber\\
&&\left.+(\varrho_0+R_\n{b})(\varrho_0+\rho)\Pi_\n{b}^-\right]
\label{Eq.Cone_vector}
\end{eqnarray}
where $\mathcal{T}_\n{b}/4\pi$ is the potential of the base, a uniformly charged disk. The gradient of Eq. \eqref{Eq.Cone_vector} reproduces the tensor of Eq. \eqref{Eq.Cone_tensor}.

The individual terms of Eqs. \eqref{Eq.Cone_functions} and \eqref{Eq.Cone_vector_functions} contain inverse powers of $A$ and $m$, which both vanish on the axis, and they are singular on the cone that continues the lateral surface beyond the base, where $e_-=0$ and $n_-=1$, and on its mirror image below the apex, where $e_+=g_+=0$. The field is regular at all these points, so that the singular terms cancel, and the expressions must be replaced by their limits there. In the plane of the base the characteristics of $\Pi_\n{b}^+$ and $\Pi_\n{b}^-$ tend to $1$ and to $-\infty$, and both terms of the last bracket of $\mathcal{T}_\n{b}$ must likewise be replaced by their limits, which are zero.

On the axis of the cone the tensor is diagonal and elementary. Introducing the distance $\rho_1=\sqrt{R_\n{b}^2+(L-z)^2}$ from the point $(0,0,z)$ to the rim of the base, the axial element is
\begin{eqnarray}
N_{\n{axis},zz}(z) &=& \frac{1}{2}\left[\n{sgn}(L-z)-\frac{L-z}{\rho_1}\right] \nonumber\\
&&+\frac{\sin^2\theta}{2}\left[\frac{2L-z}{\rho_1}+\n{sgn}(z)\right.\nonumber\\
&&\left.-\cos\theta\ln\frac{\ell-z\cos\theta+\rho_1}{|z|-z\cos\theta}\right]
\label{Eq.Cone_axis_axial}
\end{eqnarray}
where the first bracket is the contribution of the charged base and the second that of the lateral surface, and the transverse element is
\begin{eqnarray}
N_{\n{axis},xx}(z) &=& \frac{\cos\theta}{4}\left[\sin^2\theta\ln\frac{\ell-z\cos\theta+\rho_1}{|z|-z\cos\theta}\right.\nonumber\\
&&+\frac{\ell(2\cos^2\theta-1)-z\cos\theta}{\rho_1}\nonumber\\
&&\left.+\cos\theta\,\n{sgn}(z)\vphantom{\frac{\ell}{|z|}}\right]
\label{Eq.Cone_axis_transverse}
\end{eqnarray}
with $N_{\n{axis},yy}(z)=N_{\n{axis},xx}(z)$ and vanishing off-diagonal elements. These expressions are obtained by direct integration of the surface charges along the axis. They are equivalent to Eqs. 12 and 14 of Nguyen \cite{Nguyen_2020a} and Eqs. 14 and 17 of Nguyen \cite{Nguyen_2020b}, they are the limit $\rho\rightarrow0$ of Eq. \eqref{Eq.Cone_tensor}. The field diverges logarithmically at the apex, $z\rightarrow0$. At the centre of the base, $z=L$, Eq. \eqref{Eq.Cone_axis_axial} gives $N_{zz}=\frac{1}{2}+\frac{\sin^2\theta}{2}\left[\cot\theta+1-\cos\theta\ln\frac{\sin\theta(1+\sin\theta)}{\cos\theta(1-\cos\theta)}\right]$, which tends to $1/2$ for a needle-like cone, $\theta\rightarrow0$, and to $1$ for a flat disk, $\theta\rightarrow\pi/2$.


A truncated cone with the slant lengths $\ell_1<\ell_2$ is the difference of two cones with the same apex and the same half-opening angle, and an annular cone, i.e. a cone with a coaxial conical bore, is the difference of two cones with the same apex, the same height and different half-opening angles, so that their tensors and vectors follow from Eqs. \eqref{Eq.Cone_tensor} and \eqref{Eq.Cone_vector} by subtraction. A conical sector, i.e. a cone cut by two planes through the axis, requires incomplete elliptic integrals and has not been given in closed form. For an axial magnetization its field follows from the single-integral expressions of Nguyen \cite{Nguyen_2020a} with the azimuthal integral restricted to the sector, while for a transverse magnetization the restricted integral of Nguyen \cite{Nguyen_2020b} must be supplemented by the field of the two charged plane cut faces. A paraboloid with axial magnetization has been treated with the same charge model, with the field left as double integrals over the surface \cite{Nguyen_2025}.


\subsubsection{Cone, demagnetization factors}
The magnetometric tensor of the cone is diagonal with $D_x=D_y=(1-D_z)/2$, and as the shape of the cone is set by a single parameter it depends on the half-opening angle alone. The axial factor was obtained in closed form by Bj{\o}rk \cite{Bjoerk_2026_cone} from the mutual energy of the charges on the lateral surface as
\begin{eqnarray}
D_z &=& \sin^2\theta+\frac{2\cos\theta}{\pi}\left(\sin\theta+\theta\cos\theta\right)\nonumber\\
&&-\cos\theta\sin^2\theta\left[\ln\cot\frac{\theta}{2}+\frac{4}{\pi}\mathrm{Ti}_2\left(\tan\frac{\theta}{2}\right)\right]
\label{Eq.Cone_D}
\end{eqnarray}
where $\mathrm{Ti}_2(x)=\int_0^x\atan(t)/t\,dt$ is the inverse tangent integral \cite{Lewin_1981}, which takes the value of Catalan's constant, $G=0.915966$, at $x=1$. For a needle-like cone, $\theta\rightarrow0$, the factor vanishes as $D_z\simeq\frac{4}{\pi}\theta+\theta^2\left(1-\ln\frac{2}{\theta}\right)$, i.e. linearly in $R_\n{b}/L$, and for a flat cone, $\theta\rightarrow\pi/2$, it tends to one as $1-D_z\simeq\frac{2}{\pi}(2G-1)\left(\frac{\pi}{2}-\theta\right)$. The cone is magnetostatically isotropic, $\mathbb{D}=\mathbb{I}/3$, for $\theta=22.59^\circ$, i.e. for a ratio of height to base diameter of $L/2R_\n{b}=1.2019$, which may be compared with $0.9065$ for the cylinder, and for a cone whose height equals its base radius, $\theta=\pi/4$, the factor is $D_z=0.5736$. 

For related shapes only numerical or series results are available. The shape amplitude of a cone truncated by a spherical cap has been given as a Legendre series \cite{Tandon_2004}, the axial magnetometric factor of a bi-cone, i.e. two cones joined at their bases, as a double integral involving the complete elliptic integral of the first kind \cite{Phatak_2011}, with the bi-cone being magnetostatically isotropic for a height-to-radius ratio of $1.2986$, quoted as $1.29871$ by Phatak et al. \cite{Phatak_2011}, and effective factors of pyramids and cones with $\chi=-1$ have been computed numerically \cite{Prozorov_2018}.

\subsection{Hemisphere, spherical cap and spherical sector}
\label{Sec.Hemisphere}
\begin{figure}[!ht]
\centering
\begin{lrbox}{\geobox}
\begin{tikzpicture}[>=latex,font=\footnotesize,line cap=round,line join=round,
  x={(-0.866cm,-0.211cm)},y={(0.500cm,-0.366cm)},z={(0cm,0.906cm)}]
\def\hsR{1.30}                                       
\def\hsth{40}                                        
\def\hsarc{0.50}                                     
\pgfmathsetmacro{\phis}{acos(tan(\hsth)*tan(25))}    
\pgfmathsetmacro{\phir}{acos(-tan(25)/tan(\hsth))}   
\pgfmathsetmacro{\alc}{asin(cos(\hsth)/cos(25))}     
\pgfmathsetmacro{\zvis}{\hsR*(cos(\hsth)-sin(\hsth)*tan(25))}
\pgfmathsetmacro{\txz}{min(\hsth,atan(tan(25)/cos(60)))}
\pgfmathsetmacro{\tyz}{min(\hsth,atan(tan(25)/sin(60)))}
\pgfmathsetmacro{\rimr}{\hsR*sin(\hsth)}             
\pgfmathsetmacro{\rimz}{\hsR*cos(\hsth)}
\draw[gray,thin] (0,0,0) circle[radius=\hsR cm];
\fill[blue!12] (0,0,0) -- plot[domain={60+\phis}:{60+\phir},samples=30,variable=\t] ({\rimr*cos(\t)},{\rimr*sin(\t)},\rimz)
  arc[start angle=\alc,end angle={180-\alc},radius=\hsR cm]
  -- plot[domain={60-\phir}:{60-\phis},samples=30,variable=\t] ({\rimr*cos(\t)},{\rimr*sin(\t)},\rimz) -- cycle;
\draw[blue!30!gray!80,very thin] plot[domain={-\txz}:\hsth,samples=41,variable=\t] ({\hsR*sin(\t)},0,{\hsR*cos(\t)});
\draw[blue!30!gray!80,very thin] plot[domain={-\tyz}:\hsth,samples=41,variable=\t] (0,{\hsR*sin(\t)},{\hsR*cos(\t)});
\draw[dashed] plot[domain={60+\phir}:{420-\phir},samples=41,variable=\t] ({\rimr*cos(\t)},{\rimr*sin(\t)},\rimz);
\draw[thick] (0,0,0) -- plot[domain={60+\phis}:{60+\phir},samples=30,variable=\t] ({\rimr*cos(\t)},{\rimr*sin(\t)},\rimz)
  arc[start angle=\alc,end angle={180-\alc},radius=\hsR cm]
  -- plot[domain={60-\phir}:{60-\phis},samples=30,variable=\t] ({\rimr*cos(\t)},{\rimr*sin(\t)},\rimz) -- cycle;
\draw[thick] plot[domain={60-\phis}:{60+\phis},samples=61,variable=\t] ({\rimr*cos(\t)},{\rimr*sin(\t)},\rimz);
\draw[->] (0,0,0) -- (2.00,0,0) node[left]{$x$};
\draw[->] (0,0,0) -- (0,2.65,0) node[right]{$y$};
\draw[dashed] (0,0,0) -- (0,0,\hsR);
\draw[->] (0,0,\hsR) -- (0,0,2.25) node[above]{$z$};
\draw plot[domain=0:\hsth,samples=20,variable=\t] ({\hsarc*sin(\t)*cos(60+\phis)},{\hsarc*sin(\t)*sin(60+\phis)},{\hsarc*cos(\t)});
\node[right] at ({\hsarc*sin(\hsth)*cos(60+\phis)},{\hsarc*sin(\hsth)*sin(60+\phis)},{\hsarc*cos(\hsth)}) {$\theta_0$};
\draw[->] (0,0,0) -- (-103:\hsR cm) node[pos=0.55,right=-1pt]{$R$};
\node[anchor=base] at (0cm,-1.90cm) {sector};
\begin{scope}[shift={(4.0cm,0cm)}]
\draw[gray,thin] (0,0,0) circle[radius=\hsR cm];
\draw[densely dashed,gray] ({\rimr*cos(60+\phis)},{\rimr*sin(60+\phis)},\rimz) -- (0,0,0) -- ({\rimr*cos(60-\phis)},{\rimr*sin(60-\phis)},\rimz);
\fill[blue!12] plot[domain={60-\phir}:{60+\phir},samples=91,variable=\t] ({\rimr*cos(\t)},{\rimr*sin(\t)},\rimz)
  arc[start angle=\alc,end angle={180-\alc},radius=\hsR cm] -- cycle;
\draw[blue!30!gray!80,very thin] plot[domain={-\txz}:\hsth,samples=41,variable=\t] ({\hsR*sin(\t)},0,{\hsR*cos(\t)});
\draw[blue!30!gray!80,very thin] plot[domain={-\tyz}:\hsth,samples=41,variable=\t] (0,{\hsR*sin(\t)},{\hsR*cos(\t)});
\draw[dashed] plot[domain={60+\phir}:{420-\phir},samples=41,variable=\t] ({\rimr*cos(\t)},{\rimr*sin(\t)},\rimz);
\draw[thick] plot[domain={60-\phir}:{60+\phir},samples=91,variable=\t] ({\rimr*cos(\t)},{\rimr*sin(\t)},\rimz)
  arc[start angle=\alc,end angle={180-\alc},radius=\hsR cm] -- cycle;
\draw[->] (0,0,0) -- (2.00,0,0) node[left]{$x$};
\draw[->] (0,0,0) -- (0,2.65,0) node[right]{$y$};
\draw (0,0,0) -- (0,0,\zvis);
\draw[dashed] (0,0,\zvis) -- (0,0,\hsR);
\draw[->] (0,0,\hsR) -- (0,0,2.25) node[above]{$z$};
\draw plot[domain=0:\hsth,samples=20,variable=\t] ({\hsarc*sin(\t)*cos(60+\phis)},{\hsarc*sin(\t)*sin(60+\phis)},{\hsarc*cos(\t)});
\node[right] at ({\hsarc*sin(\hsth)*cos(60+\phis)},{\hsarc*sin(\hsth)*sin(60+\phis)},{\hsarc*cos(\hsth)}) {$\theta_0$};
\draw[gray] ({-0.866*\rimr},{0.5*\rimr},\rimz) -- ({-0.866*(\rimr+0.35)},{0.5*(\rimr+0.35)},\rimz)
  node[right,black]{$z=R\cos\theta_0$};
\node[anchor=base] at (0cm,-1.90cm) {cap};
\end{scope}
\begin{scope}[shift={(8.2cm,0cm)}]
\draw[gray,thin] (0,0,0) circle[radius=\hsR cm];
\fill[blue!12] plot[domain=-30:150,samples=61,variable=\t] ({\hsR*cos(\t)},{\hsR*sin(\t)},0)
  arc[start angle=0,end angle=180,radius=\hsR cm] -- cycle;
\draw[blue!30!gray!80,very thin] plot[domain={-atan(tan(25)/cos(60))}:90,samples=61,variable=\t] ({\hsR*sin(\t)},0,{\hsR*cos(\t)});
\draw[blue!30!gray!80,very thin] plot[domain={-atan(tan(25)/sin(60))}:90,samples=61,variable=\t] (0,{\hsR*sin(\t)},{\hsR*cos(\t)});
\draw[dashed] plot[domain=150:330,samples=61,variable=\t] ({\hsR*cos(\t)},{\hsR*sin(\t)},0);
\draw[thick] plot[domain=-30:150,samples=61,variable=\t] ({\hsR*cos(\t)},{\hsR*sin(\t)},0)
  arc[start angle=0,end angle=180,radius=\hsR cm] -- cycle;
\draw[dashed] (0,0,0) -- (\hsR,0,0);
\draw[dashed] (0,0,0) -- (0,\hsR,0);
\draw[dashed] (0,0,0) -- (0,0,\hsR);
\draw[->] (\hsR,0,0) -- (2.00,0,0) node[left]{$x$};
\draw[->] (0,\hsR,0) -- (0,2.65,0) node[right]{$y$};
\draw[->] (0,0,\hsR) -- (0,0,2.25) node[above]{$z$};
\node[anchor=base] at (0cm,-1.90cm) {hemisphere, $\theta_0=\pi/2$};
\end{scope}
\end{tikzpicture}
\end{lrbox}\fitbox\\[6pt]
\hspace*{\fill}\includegraphics[width=0.31\linewidth]{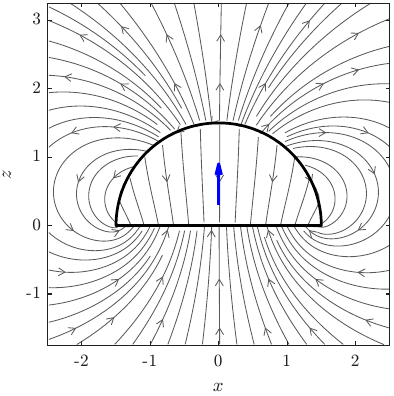}\hspace*{\fill}\includegraphics[width=0.31\linewidth]{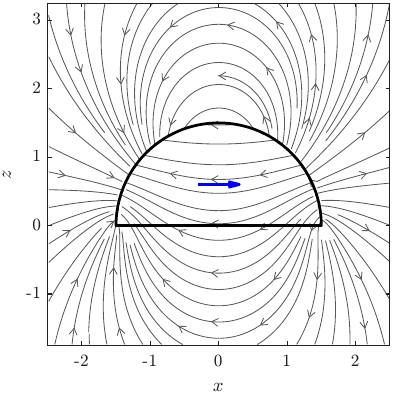}\hspace*{\fill}\includegraphics[width=0.31\linewidth]{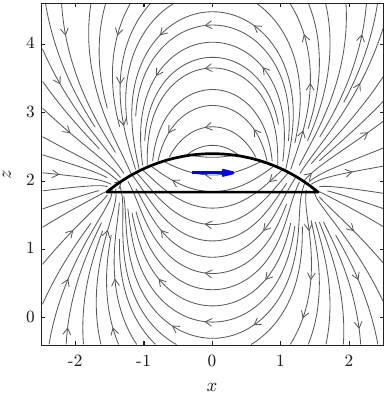}\hspace*{\fill}
\caption{Top, the bodies of Sec. \ref{Sec.Hemisphere}, all cut from a sphere of radius $R$ whose outline is shown in grey. Left, the spherical sector bounded by the cone of half-opening angle $\theta_0$. Middle, the spherical cap above the plane $z=R\cos\theta_0$. Right, the hemisphere, which is the common case $\theta_0=\pi/2$, with its flat face in the plane $z=0$. Bottom, field lines of $\mathbf{H}$ in the $xz$-plane from the demagnetization vectors of Eqs. \eqref{Eq.Hemisphere_potential_axial} to \eqref{Eq.Cap_potential}, left for the hemisphere magnetized along $z$, middle for the hemisphere magnetized along $x$ and right for the cap with $\theta_0=40^\circ$ magnetized along $x$.}
\label{Fig.Hemisphere}
\end{figure}
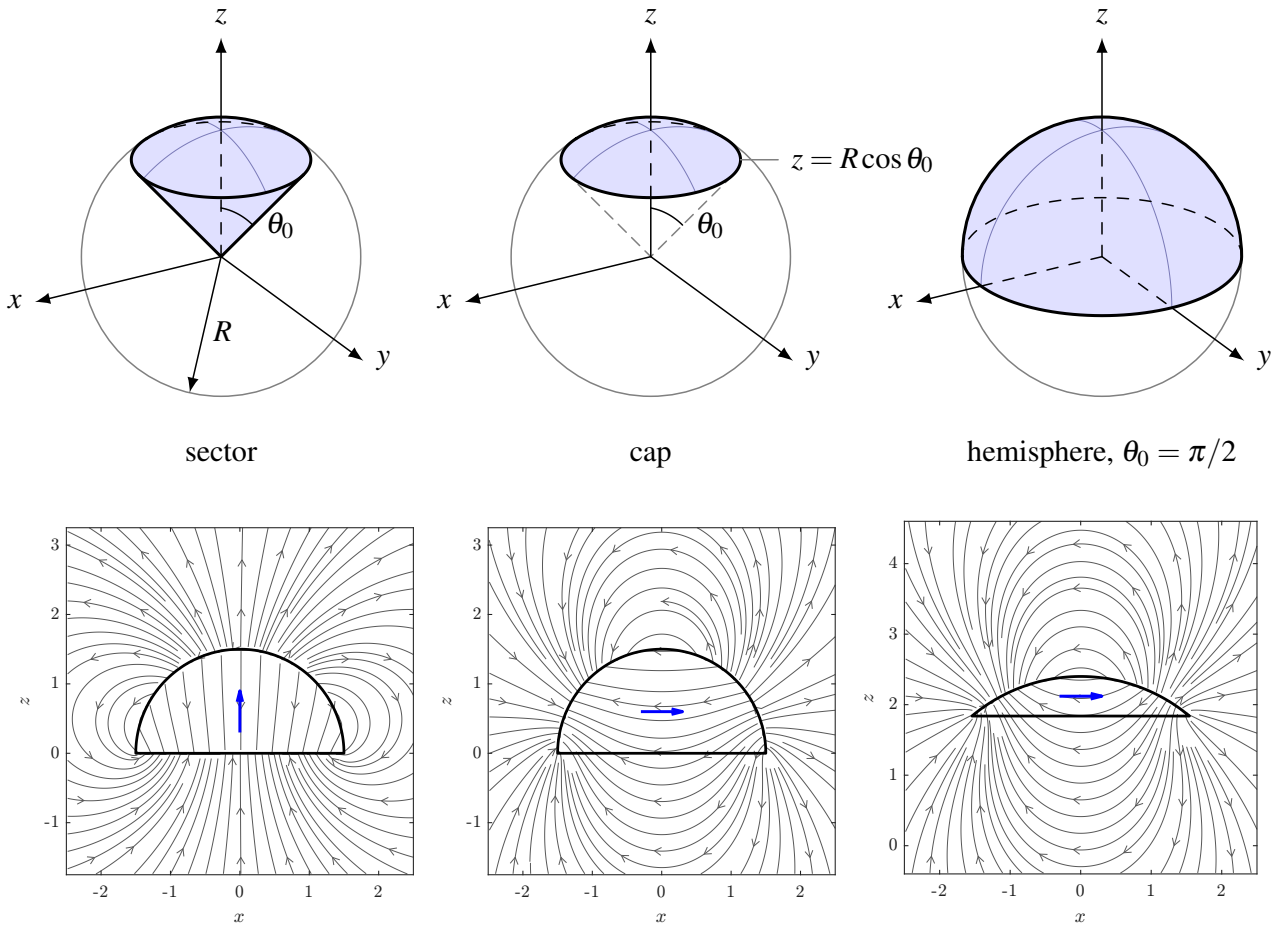
Bodies bounded by a spherical surface and a plane or a cone were treated by Durhuus et al. \cite{Durhuus_2025} using the Fourier approach combined with the magnetic charge formulation. Consider a sphere of radius $R$ centred at the origin. The spherical sector is the intersection of the sphere with the cone of half-opening angle $\theta_0$ about the $z$-axis with its apex at the centre, the spherical cap is the part of the sphere above the plane $z=R\cos\theta_0$, i.e. for $\theta_0\leq\pi/2$ the sector without its conical part, and the hemisphere, $\theta_0=\pi/2$, is the special case common to both, with its flat face in the plane $z=0$ and the dome along $+z$. The three bodies are shown in Fig. \ref{Fig.Hemisphere}.

\subsubsection{Hemisphere and spherical cap, demagnetization vector}
The demagnetization vector of the axially magnetized hemisphere, $\mathbf{M}=M\hat{\mathbf{z}}$, is the sum of a dipole term and a series of even Legendre polynomials, $\Psi_z=\Psi_z^\n{d}+\Psi_z^\n{h}$, with \cite{Durhuus_2025}
\begin{eqnarray}
\Psi_z^\n{d} &=& \frac{R^3z}{6}\left\{\begin{array}{ll}R^{-3} & r\leq R\\ r^{-3} & r\geq R\end{array}\right. \nonumber\\
\Psi_z^\n{h}(r\geq R) &=& -\frac{R^3}{2}\sum_{\ell=1}^\infty(-1)^\ell\alpha_\ell\frac{\ell}{\ell+1}P_{2\ell}(\cos\theta)\frac{R^{2\ell-1}}{r^{2\ell+1}} \nonumber\\
\Psi_z^\n{h}(r\leq R) &=& -\frac{r}{2}\sum_{\ell=1}^\infty(-1)^\ell\alpha_\ell\left[\frac{\ell}{\ell+1}P_{2\ell}(\cos\theta)\right.\nonumber\\
&&-\frac{2\ell-1}{2\ell-3}P_{2\ell-2}(\cos\theta)\nonumber\\
&&\times\left.\left(1-\frac{r^{2\ell-3}}{R^{2\ell-3}}\right)\vphantom{\frac{\ell}{\ell+1}}\right]
\label{Eq.Hemisphere_potential_axial}
\end{eqnarray}
where the dipole term contains the moment $2\pi R^3M/3$ of the hemisphere and $\alpha_\ell=(2\ell-3)!!/(2\ell)!!$. For an in-plane magnetization, $\mathbf{M}=M\hat{\mathbf{x}}$, the component $\Psi_x$ is given, with $\varrho=r/R$ and $\beta_\ell=(-1)^\ell\alpha_\ell/(\ell+1)$, by \cite{Durhuus_2025}
\begin{eqnarray}
\Psi_x(\varrho\leq1) &=& \frac{R}{6}\left[\varrho\cos\varphi\sin\theta\vphantom{\sum_{\ell=1}^\infty}\right.\nonumber\\
&&\left.+\frac{3}{2}\cos\varphi\sum_{\ell=1}^\infty\beta_\ell\varrho^{2\ell}P^1_{2\ell}(\cos\theta)\right] \nonumber\\
\Psi_x(\varrho\geq1) &=& \frac{R}{6}\left[\frac{\cos\varphi\sin\theta}{\varrho^2}\vphantom{\sum_{\ell=1}^\infty}\right.\nonumber\\
&&\left.+\frac{3}{2}\cos\varphi\sum_{\ell=1}^\infty\beta_\ell\frac{P^1_{2\ell}(\cos\theta)}{\varrho^{2\ell+1}}\right]
\label{Eq.Hemisphere_potential_inplane}
\end{eqnarray}
where $P^1_\ell(x)=-\sqrt{1-x^2}\,dP_\ell/dx$ are the associated Legendre functions of order one, which include the Condon--Shortley phase so that $P^1_1(\cos\theta)=-\sin\theta$. The field follows from $\mathbf{H}=-\nabla\phi$.

For the spherical cap magnetized in its plane the only charged surface is the curved top, $\sigma=M\sin\theta\cos\varphi$, and the demagnetization vector has the component
\begin{eqnarray}
\Psi_x = \frac{R^2}{2}\cos\varphi\sum_{\ell=1}^\infty\frac{r_<^\ell}{r_>^{\ell+1}}\gamma_\ell P^1_\ell(\cos\theta)
\label{Eq.Cap_potential}
\end{eqnarray}
with $r_<=\min(r,R)$, $r_>=\max(r,R)$, $\gamma_1=(3\cos\theta_0-2-\cos^3\theta_0)/6$ and, for $\ell\geq2$,
\begin{eqnarray}
\gamma_\ell &=& \frac{1}{2\ell+1}\left[\frac{P_\ell(\cos\theta_0)-P_{\ell-2}(\cos\theta_0)}{2\ell-1}\right.\nonumber\\
&&\left.-\frac{P_{\ell+2}(\cos\theta_0)-P_\ell(\cos\theta_0)}{2\ell+3}\right]~.
\end{eqnarray}
For the hemisphere, $\theta_0=\pi/2$, the coefficients are $\gamma_1=-1/3$, $\gamma_{2\ell+1}=0$ for $\ell\geq1$ and $\gamma_{2\ell}=\beta_\ell/2$, so that Eq. \eqref{Eq.Cap_potential} reduces to Eq. \eqref{Eq.Hemisphere_potential_inplane} \cite{Durhuus_2025}.

\subsubsection{Spherical cap and sector, demagnetization factors}
By symmetry the magnetometric tensor is diagonal with $D_x=D_y=(1-D_z)/2$ for all three shapes.
For the hemisphere the factors are obtained in closed form \cite{Durhuus_2025},
\begin{eqnarray}
D_z &=& 1-\frac{14}{9\pi}=0.50485\nonumber\\
D_x=D_y &=& \frac{7}{9\pi}=0.24757
\label{Eq.Hemisphere_factors}
\end{eqnarray}
i.e. the hemisphere is harder to magnetize along its symmetry axis than a sphere, as expected for a shape that is flatter in that direction.
The in-plane magnetometric factor of the cap is then \cite{Durhuus_2025}
\begin{eqnarray}
D_x^\n{cap} = \frac{3}{2(1-\cos\theta_0)^2(2+\cos\theta_0)}\sum_{\ell=1}^\infty\ell(\ell+1)\gamma_\ell^2
\label{Eq.Cap_factor}
\end{eqnarray}
and the axial factor of the spherical sector is
\begin{eqnarray}
D_z^\n{sector} &=& \frac{1}{4(1-\cos\theta_0)}\sum_{n=0}^\infty\left[p_n-\frac{2n}{n+3}q_n\right] \nonumber\\
p_n &=& a_n^2\frac{2(2n^2+2n-1)}{(2n-1)(2n+1)(2n+3)}\nonumber\\
q_n &=& a_na_{n+2}\frac{2(n+1)(n+2)}{(2n+1)(2n+3)(2n+5)}
\label{Eq.Sector_factor}
\end{eqnarray}
with $a_n=P_{n-1}(\cos\theta_0)-P_{n+1}(\cos\theta_0)$ and $a_0=1-\cos\theta_0$. Both series converge, but slowly for the sector. At $\theta_0=\pi/2$ both reproduce the hemisphere values of Eq. \eqref{Eq.Hemisphere_factors}, and at $\theta_0=\pi$ the sphere. Evaluated from Eq. \eqref{Eq.Sector_factor}, the axial factor of the sector is non-monotonic in the opening angle, with a maximum of about $0.54$ near $\theta_0\approx68^\circ$, and the sector is magnetostatically isotropic for $\theta_0\approx24^\circ$. We find in the present work that the sector is isotropic a second time, at $\theta_0=156.29^\circ$, and that for larger opening angles its axial factor lies slightly below $1/3$, with a minimum of $0.33165$ at $\theta_0=164.7^\circ$, before it returns to $1/3$ at $\theta_0=\pi$. We remark that the text of Sec. 5 of Durhuus et al. \cite{Durhuus_2025} gives $0.58$ at about $70^\circ$ for the maximum, a value that neither its Eq. 45, which is Eq. \eqref{Eq.Sector_factor}, nor the curve of its Fig. 4 reaches, and that its series for the axial factor of the hemisphere, Eq. 43 with the coefficients of Eqs. B.5 and B.6, sums to $0.4799$ as printed and to the value of Eq. \eqref{Eq.Hemisphere_factors} when the coefficients $c_\ell$ are multiplied by two. For small opening angles the sector approaches a thin rod and the cap a flat plate \cite{Durhuus_2025}.

\section{Averaged demagnetization tensor between two bodies}
\label{Sec.TwoBody}
The volume-averaged tensor $\mathbb{N}_V$ of Eq. \eqref{Eq.average_demag_tensor} between a generating and a receiving body is the quantity needed for the magnetostatic interaction between uniformly magnetized bodies, e.g. in micromagnetic simulations and in the design of permanent magnet assemblies. Beleggia and De Graef \cite{Beleggia_2005b} showed that this tensor can be written for arbitrary shapes in a form that separates the shape information from the dipolar interaction, and gave closed-form results for spheres and cubes. The corresponding results for cylinders and cylindrical shells follow from the Fourier approach of Sec. \ref{Sec.Fourier} \cite{Beleggia_2009,Vokoun_2009}.

\subsection{General formulation}
Consider two uniformly magnetized bodies with shape functions $\Theta_1(\mathbf{r})$ and $\Theta_2(\mathbf{r})$, volumes $V_1$ and $V_2$, magnetizations $M_1\hat{\mathbf{m}}_1$ and $M_2\hat{\mathbf{m}}_2$, whose centres are displaced by $\mathbf{q}$. The interaction energy is a convolution of the cross-correlation of the two shapes, $C(\mathbf{r})=\Theta_1\star\Theta_2$, which is the volume common to the two bodies when displaced by $\mathbf{r}$, with the dipolar tensor \cite{Beleggia_2005b}
\begin{eqnarray}
\mathbb{G}^\n{dip}(\mathbf{r}) = \frac{1}{4\pi r^5}\left(r^2\,\mathbb{I}-3\,\mathbf{r}\mathbf{r}^T\right)
\label{Eq.TwoBody_dipolar}
\end{eqnarray}
where $\mathbb{I}$ is the identity and $\mathbf{r}\mathbf{r}^T$ the outer product of the position vector with itself,
so that, in the dimensionless convention of Eq. \eqref{Eq.average_demag_tensor} in which $\langle\mathbf{H}\rangle_{V_2}=-\mathbb{N}_V\mathbf{M}_1$,
\begin{eqnarray}
E(\mathbf{q}) &=& \mu_0V_2\,\mathbf{M}_2\cdot\mathbb{N}_V(\mathbf{q})\cdot\mathbf{M}_1\nonumber\\
\mathbb{N}_V(\mathbf{q}) &=& \frac{1}{V_2}\,C(\mathbf{q})\otimes\mathbb{G}^\n{dip}(\mathbf{q})
\label{Eq.TwoBody_general}
\end{eqnarray}
where $\otimes$ denotes convolution. In Fourier space the convolution is a product, giving Eq. \eqref{Eq.NV_fourier}, and for a point dipole, $C=V_1V_2\delta(\mathbf{r})$, Eq. \eqref{Eq.TwoBody_general} reduces to the ordinary dipole--dipole energy of the moments $V_iM_i$. For two bodies of identical shape $\mathbb{N}_V(0)=\mathbb{D}$ is the magnetometric tensor of the body, and the trace of $\mathbb{N}_V$ equals the overlap fraction, cf. Sec. \ref{Sec.Properties}. The practical advantage of Eq. \eqref{Eq.TwoBody_general} is that the six-fold integration over the two volumes is replaced by a three-fold integration over the region where the cross-correlation is non-zero, and for simple shapes the cross-correlation is elementary. For a prism with sides $2a$, $2b$, $2c$, a cylinder of radius $R$ and height $t$, and a sphere of radius $R$, the auto-correlations are \cite{Beleggia_2005b}
\begin{eqnarray}
C^\n{prism}(\mathbf{r}) &=& (2a-|x|)(2b-|y|)(2c-|z|)\nonumber\\
&&\qquad |x|<2a,\ |y|<2b,\ |z|<2c \nonumber\\
C^\n{cyl}(\rho,z) &=& \frac{2V}{\pi}\left(1-\frac{|z|}{t}\right)\biggl[\n{acos}\frac{\rho}{2R}\nonumber\\
&&-\frac{\rho}{2R}\sqrt{1-\frac{\rho^2}{4R^2}}\biggr]\nonumber\\
&&\qquad |z|<t,\ \rho<2R \nonumber\\
C^\n{sphere}(r) &=& \frac{V}{16}\left(\frac{r}{R}-2\right)^2\left(\frac{r}{R}+4\right)\nonumber\\
&&\qquad r<2R
\label{Eq.TwoBody_autocorr}
\end{eqnarray}
and zero otherwise. In Eq. 15 of Beleggia and De Graef \cite{Beleggia_2005b} the range of the sphere expression is printed as $0<\rho<2$, where $0<\rho<2R$ is meant. For general shapes the tensor is evaluated numerically from the shape amplitudes with fast Fourier transforms \cite{Beleggia_2005b}.

\subsection{Two spheres}
For two spheres of radius $R$ at a centre distance $q>2R$ the averaged tensor is exactly the volume of the generating sphere times the dipolar tensor, $\mathbb{N}_V(\mathbf{q})=V\mathbb{G}^\n{dip}(\mathbf{q})$, for any direction of the vector $\mathbf{q}$ from the centre of the generating sphere to the centre of the receiving sphere \cite{Beleggia_2005b}. It is thus the outside tensor of a single sphere, Eq. \eqref{Eq.Sphere_outside}, evaluated at the centre of the receiving sphere. With the $z$-axis chosen along the line through the two centres, $\mathbf{q}=q\hat{\mathbf{z}}$, it takes the diagonal form
\begin{eqnarray}
\mathbb{N}_V(q\hat{\mathbf{z}}) = \frac{R^3}{3q^3}\left[\begin{array}{ccc} 1 & 0 & 0\\ 0 & 1 & 0\\ 0 & 0 & -2\end{array}\right]
\label{Eq.TwoBody_spheres}
\end{eqnarray}
and the interaction energy is that of two point dipoles of moment $\mu_i=M_iV$ for any separation at which the spheres do not overlap. This is the two-body counterpart of the fact that the field outside a uniformly magnetized sphere is a pure dipole field, Sec. \ref{Sec.Sphere}, which also makes it evident, since the field of sphere 1 is a dipole field everywhere in sphere 2, and the average of a harmonic function over a sphere equals its value at the centre. Beleggia and De Graef \cite{Beleggia_2005b} write the result as an effective volume $V_\n{eff}=2VN_{V}$, which multiplies the energy density $\mu_0M_1M_2/2$ and which for the transverse component is $8\pi R^6/[9(2R+d)^3]$ with $d$ the gap between the spheres.

\subsection{Two rectangular prisms}
\label{Sec.Prism_average}
The mutual energy of two rectangular prisms with parallel edges that are magnetized along the same edge, which is proportional to a diagonal element of the averaged tensor, was given in closed form for prisms of different sizes at an arbitrary offset by Akoun and Yonnet \cite{Akoun_1984}, in terms of a function that is the $F_1$ given below. The energy of their Eq. 2 is printed with the sign opposite to that of the interaction energy, while the forces of their Eqs. 3 to 5 have the correct sign. The field of a rectangular prism averaged over a receiving rectangular prism, with all elements of the tensor, was derived for an array of rectangular blocks, i.e. where the generating and receiving prism have the same dimensions \cite{Newell_1993}, a situation often occurring in discretized micromagnetic simulations. The result was obtained by directly integrating the demagnetizing tensor, Eqs. \eqref{Eq.RectangularPrismDiagonal} and \eqref{Eq.RectangularPrismOffDiagonal}, throughout the volume of the receiving rectangular prism. This result was later extended by Fukushima et al. \cite{Fukushima_1998}, who calculated the average demagnetization tensor also for cases where the receiving rectangular prism has a different size than that of the generating tile, as this only requires a change in the integration limits.


Here we provide the general solution with arbitrary sizes of the generating and receiving rectangular prisms. We assume that the receiving rectangular prism has dimensions $(2d,2e,2f)$ and volume $V$ and is located at coordinates $(x,y,z)$. Introducing the variables $X$, $Y$ and $Z$ for the differences between the coordinates of a corner of the receiving prism and of a face of the generating prism, which take the values given by the integration limits in the expressions for $N_{V,xx}$ and $N_{V,xy}$ below, and defining the distance as
\begin{equation}
    \varrho = \sqrt{X^2+Y^2+Z^2}
\end{equation}
the solution to the triple integral for $N_{V,xx}$ over the receiving rectangular prism is
\begin{eqnarray}
    F_1(X,Y,Z) &=& XYZ\atan\left(\frac{YZ}{X\varrho}\right) \nonumber \\
    &&+\frac{1}{2}Y(Z^2-X^2)\ln(\varrho-Y) \nonumber \\
    &&+ \frac{1}{2}Z(Y^2-X^2)\ln(\varrho-Z) \nonumber \\
    &&+ \frac{1}{6}(Y^2+Z^2-2X^2)\varrho
\label{Eq.Prism_average_F1}
\end{eqnarray}
To calculate the average demagnetization tensor, this needs to be evaluated for each face of the source tile over the receiving prism. A triple integral evaluation of a function $K$ with integration limits $(X_b, X_a, Y_b, Y_a, Z_b, Z_a)$ can in general be written as
\begin{eqnarray}
& & G(K, X_b, X_a, Y_b, Y_a, Z_b, Z_a) \nonumber \\
               &=& K(X_b,Y_b,Z_b) - K(X_a,Y_b,Z_b) \nonumber \\
               & & - K(X_b,Y_a,Z_b) + K(X_a,Y_a,Z_b) \nonumber \\
               & & - K(X_b,Y_b,Z_a) + K(X_a,Y_b,Z_a) \nonumber \\
               & & + K(X_b,Y_a,Z_a) - K(X_a,Y_a,Z_a) \label{Eq.Gint}
\end{eqnarray}
such that the final $N_{V,xx}$-component of the demagnetization tensor is given as
\begin{eqnarray}
N_{V,xx}&=&-\frac{1}{4\pi V}\sum_{i=0}^1\sum_{j=0}^1\sum_{k=0}^1 (-1)^{i+j+k}\, G\big(F_1, \nonumber \\
&&\quad(x+d)-(-1)^ia,\,(x-d)-(-1)^ia, \nonumber \\
&&\quad(y+e)-(-1)^jb,\,(y-e)-(-1)^jb, \nonumber \\
&&\quad(z+f)-(-1)^kc,\,(z-f)-(-1)^kc\big)
\label{Eq.Prism_average_Nxx}
\end{eqnarray}
The other components, $N_{V,yy}$ and $N_{V,zz}$, are given by a permutation of the coordinates.

The off-diagonal components of the averaged demagnetization tensor are given by
\begin{eqnarray}
    F_2(X,Y,Z) &=& -XYZ\ln(\varrho+Z) \nonumber \\
         && +\frac{1}{6}Y(Y^2-3Z^2)\ln(\varrho+X) \nonumber \\
         && +\frac{1}{6}X(X^2-3Z^2)\ln(\varrho+Y) + \frac{1}{3}XY\varrho \nonumber \\
         && +\frac{1}{2}X^2Z\atan\left(\frac{YZ}{X\varrho}\right) \nonumber \\
         && +\frac{1}{2}Y^2Z\atan\left(\frac{XZ}{Y\varrho}\right) \nonumber \\
         && +\frac{1}{6}Z^3\atan\left(\frac{XY}{Z\varrho}\right)
\label{Eq.Prism_average_F2}
\end{eqnarray}
which needs to be evaluated over the receiving rectangular prism through the integral limits through the function $G$ defined in Eq. \eqref{Eq.Gint}.

The final $N_{V,xy}$-component of the demagnetization tensor is given as
\begin{eqnarray}
N_{V,xy}&=&-\frac{1}{4\pi V}\sum_{i=0}^1\sum_{j=0}^1\sum_{k=0}^1 (-1)^{i+j+k}\, G\big(F_2, \nonumber \\
&&\quad(-1)^ia-(x+d),\,(-1)^ia-(x-d), \nonumber \\
&&\quad(-1)^jb-(y+e),\,(-1)^jb-(y-e), \nonumber \\
&&\quad(-1)^kc-(z+f),\,(-1)^kc-(z-f)\big)
\label{Eq.Prism_average_Nxy}
\end{eqnarray}
Compared to Eq. \eqref{Eq.Prism_average_Nxx}, all arguments of $G$ change sign. The other components, $N_{V,xz}$ and $N_{V,yz}$, are given by a permutation of the coordinates.

For two identical cubes the tensor above applies directly, and Beleggia and De Graef \cite{Beleggia_2005b} give its diagonal elements in a compact form in terms of a single auxiliary function of the displacement scaled by the cube edge, which contains 135 terms when written out and whose prefactor $1/(32\pi a^3)$, with $2a$ the cube edge, refers to the tensor field $\mathbb{N}_V/V_1$. Rhodes and Rowlands \cite{Rhodes_1954} had earlier given the energies of rectangular blocks divided into domains by plane boundaries parallel to one face, from which the interaction of blocks stacked along one axis follows, and Schabes and Aharoni \cite{Schabes_1987} calculated analytically the magnetostatic interaction energy of a three-dimensional array of uniformly magnetized cubes, finding that the error of replacing two touching cubes by point dipoles is $18\%$ in the interaction energy and drops to $2.4\%$ and $0.5\%$ for the second and third neighbours. The field of $n$ prisms side by side in a row with alternating magnetization perpendicular to the row has been given by Gou et al. \cite{Xiaofang_2004}.

Closed-form forces between two cuboids, obtained from the surface-charge integrals, are given for parallel magnetizations by Akoun and Yonnet \cite{Akoun_1984} and for orthogonal magnetizations by Janssen et al. \cite{Janssen_2008}.

\subsection{Two polyhedra and the tetrahedron--tetrahedron tensor}
For polyhedra the averaged tensor reduces exactly to integrals over pairs of faces. The scalar potential of a uniformly magnetized body is continuous everywhere, so the divergence theorem can be applied to the field over the receiving body even when the two bodies touch or coincide, and the tensor becomes a double surface integral of the Coulomb kernel over a face of the generating body and a face of the receiving body, weighted by the two outward normals. For two tetrahedra with faces $F_{t,a}$ and $F_{s,b}$, outward normals $\mathbf{n}_{t,a}$ and $\mathbf{n}_{s,b}$ and receiving volume $V_t$, Haahr, Insinga and Bj{\o}rk \cite{Haahr_2026} obtain
\begin{eqnarray}
\mathbb{N}_{ts} &=& \frac{1}{4\pi V_t}\sum_{a=1}^{4}\sum_{b=1}^{4} I_{ab}\,\mathbf{n}_{t,a}\mathbf{n}_{s,b}^{T}\nonumber\\
I_{ab} &=& \int_{F_{t,a}}\int_{F_{s,b}}\frac{dS_y\,dS_x}{|\mathbf{x}-\mathbf{y}|}
\label{Eq.TwoBody_tetrahedra}
\end{eqnarray}
so that the interaction of two tetrahedra, and with the faces of a prism split into triangles also that of a prism and a tetrahedron, is a sum of sixteen triangle--triangle single-layer integrals, with the closed-form analytical equations for $I_{ab}$ given by Haahr et al. \cite{Haahr_2026} and not reproduced here for brevity. The same formula holds for separated, touching and coincident tetrahedra. The tensor is symmetric, satisfies the reciprocity $V_t\mathbb{N}_{ts}=V_s\mathbb{N}_{st}^{T}$ and has trace equal to the fraction of the receiving volume that overlaps the generating body, i.e. zero for disjoint and one for coincident bodies, in agreement with Sec. \ref{Sec.Properties}. The energy of a piecewise uniform magnetization is then exactly $E=\frac{\mu_0}{2}\sum_{t,s}V_t\,\mathbf{M}_t\cdot\mathbb{N}_{ts}\mathbf{M}_s$ and the averaged field in each tile is its gradient. The closed form of the face integrals loses all digits in double precision for nearly parallel faces and for distant pairs, where the sixteen terms cancel, so a Gauss rule is needed for well-separated pairs \cite{Haahr_2026}.

\subsection{Two coaxial cylinders and a cylinder in a shell}
\label{Sec.Cylinder_twobody}
For two coaxial cylinders of the type treated in Sec. \ref{Sec.Cylinder}, with equal radius $R$ and heights $t_1=2R\tau_1$ and $t_2=2R\tau_2$ with axial magnetizations $M_1$ and $M_2$, the interaction energy is obtained from the shape amplitude of the cylinder as a single integral \cite{Vokoun_2009,Beleggia_2009}
\begin{eqnarray}
E &=& -2\pi\mu_0M_1M_2R^3J_\n{d}(\tau_1,\tau_2,\zeta)\nonumber\\
J_\n{d} &=& 2\int_0^\infty\frac{J_1^2(q)}{q^2}\sinh(q\tau_1)\sinh(q\tau_2)e^{-q\zeta}\,dq
\label{Eq.TwoBody_cylinders}
\end{eqnarray}
where $\zeta=Z/R$ is the scaled distance between the centres, and the axial force between the cylinders is $F_z=-\partial E/\partial Z$. The integral, of Lipschitz--Hankel type, can be expressed in complete elliptic integrals, and the force is \cite{Vokoun_2009}
\begin{eqnarray}
F_z &=& -\pi\mu_0M_1M_2R^2\sum_{i,j=\pm1}ij\,A(\zeta+i\tau_1+j\tau_2) \nonumber\\
A(\omega) &=& \frac{\omega\sqrt{4+\omega^2}}{2\pi}E(m)-\frac{(4+\omega^2)\,\omega}{2\pi\sqrt{4+\omega^2}}K(m)\nonumber\\
&&+\frac{1}{2}
\label{Eq.TwoBody_cylinder_force}
\end{eqnarray}
with the parameter $m=4/(4+\omega^2)$, which we have verified against the integral form of Eq. \eqref{Eq.TwoBody_cylinders}, and which is negative, i.e. attractive, for parallel magnetizations. For two identical cylinders of aspect ratio $\tau$ in contact the force is
\begin{eqnarray}
F_0 &=& -4\mu_0M^2R^2\tau\biggl[\frac{E(l_1)-K(l_1)}{\sqrt{l_1}}\nonumber\\
&&-\frac{E(l_2)-K(l_2)}{\sqrt{l_2}}\biggr]
\label{Eq.TwoBody_contact}
\end{eqnarray}
with the parameters $l_1=1/(1+4\tau^2)$ and $l_2=1/(1+\tau^2)$, whose magnitude per unit volume tends to $(2\ln2/\pi)\mu_0M^2/R$ for thin disks, $\tau\rightarrow0$ \cite{Vokoun_2009}. Measured forces between NdFeB cylinders agree with Eq. \eqref{Eq.TwoBody_cylinder_force} to within a few percent except at contact \cite{Vokoun_2009}. The laterally displaced case and arrays of cylinders are treated in the same reference, and the force and stiffness between coaxial axially magnetized ring magnets and the mutual inductance of thin coils are given in terms of elliptic integrals by Ravaud et al. \cite{Ravaud_2010}. For a cylinder of radius $R_1=\gamma R_2$ inside a coaxial cylindrical shell of outer radius $R_2$ and the same height, the dipolar coupling integral is given in closed form in terms of the magnetometric factors of the cylinder and the ring of Sec. \ref{Sec.Ring} \cite{Beleggia_2009}.

\subsection{Bodies of different shape}
\label{Sec.TwoBody_mixed}
All closed-form results above concern pairs of bodies of the same shape, with the exceptions of the cylinder in a coaxial shell and of the mixed polyhedral pairs that follow from Eq. \eqref{Eq.TwoBody_tetrahedra} by dividing the faces of any two polyhedra into triangles. Two general results extend the list considerably. Both follow from the Hessian form of the point tensor in Eq. \eqref{Eq.N_surface_integral}, which gives the tensor of a generating body $V_1$ averaged over a receiving body $V_2$ as
\begin{eqnarray}
\mathbb{N}_V^{(1\rightarrow2)} &=& \frac{1}{V_2}\int_{V_2}\mathbb{N}^{(1)}(\mathbf{r})\,d^3r\nonumber\\
&=& -\frac{1}{4\pi V_2}\int_{V_2}\int_{V_1}\nabla\nabla\frac{1}{|\mathbf{r}-\mathbf{r}'|}\,d^3r'\,d^3r
\label{Eq.TwoBody_double}
\end{eqnarray}
where $\mathbb{N}^{(1)}$ is the point tensor of the generating body. Since the double integral is symmetric in the two bodies, the reciprocity relation
\begin{eqnarray}
V_2\,\mathbb{N}_V^{(1\rightarrow2)}=V_1\,\mathbb{N}_V^{(2\rightarrow1)}
\label{Eq.TwoBody_reciprocity}
\end{eqnarray}
holds for any two bodies, so that only one of the two averaged tensors of a pair needs to be known.

Outside the generating body every element of the point tensor is a harmonic function,
\begin{eqnarray}
\nabla^2N^{(1)}_{ij}(\mathbf{r}) &=& -\frac{1}{4\pi}\frac{\partial^2}{\partial r_i\partial r_j}\int_{V_1}\nabla^2\frac{1}{|\mathbf{r}-\mathbf{r}'|}\,d^3r'\nonumber\\
&=& 0\qquad\mathbf{r}\notin V_1
\label{Eq.TwoBody_harmonic}
\end{eqnarray}
since the Laplacian of $1/|\mathbf{r}-\mathbf{r}'|$ vanishes for $\mathbf{r}\neq\mathbf{r}'$. By the mean value theorem for harmonic functions the average of $\mathbb{N}^{(1)}$ over any sphere that does not overlap the generating body is its value at the centre $\mathbf{r}_c$ of the sphere,
\begin{eqnarray}
\mathbb{N}_V^{(1\rightarrow S)}=\frac{3}{4\pi R^3}\int_{|\mathbf{r}-\mathbf{r}_c|<R}\mathbb{N}^{(1)}(\mathbf{r})\,d^3r=\mathbb{N}^{(1)}(\mathbf{r}_c)
\label{Eq.TwoBody_sphere_receiving}
\end{eqnarray}
independently of the radius $R$. The tensor of any body averaged over a sphere is thus the point tensor of that body at the centre of the sphere, so that every point tensor of this review is at the same time an averaged tensor. The converse follows from the reciprocity relation, or directly from the dipole form of the external field of the sphere, Eq. \eqref{Eq.Sphere_outside}, which is $\mathbb{N}^{(S)}(\mathbf{r})=V_S\,\mathbb{G}^\n{dip}(\mathbf{r}-\mathbf{r}_c)$ with $\mathbb{G}^\n{dip}=-\frac{1}{4\pi}\nabla\nabla(1/r)$ the dipolar tensor of Sec. \ref{Sec.TwoBody}, since the integral of the dipolar tensor over the receiving body is again a Hessian of the Newtonian potential, now of the receiving body,
\begin{eqnarray}
\mathbb{N}_V^{(S\rightarrow2)} &=& \frac{V_S}{V_2}\int_{V_2}\mathbb{G}^\n{dip}(\mathbf{r}-\mathbf{r}_c)\,d^3r\nonumber\\
&=& -\frac{V_S}{4\pi V_2}\nabla_c\nabla_c\int_{V_2}\frac{d^3r}{|\mathbf{r}_c-\mathbf{r}|}\nonumber\\
&=& \frac{V_S}{V_2}\,\mathbb{N}^{(2)}(\mathbf{r}_c)
\label{Eq.TwoBody_sphere_generating}
\end{eqnarray}
for a sphere outside the receiving body. For two spheres both relations reduce to Eq. \eqref{Eq.TwoBody_spheres}. We have verified Eqs. \eqref{Eq.TwoBody_sphere_receiving} and \eqref{Eq.TwoBody_sphere_generating} for a rectangular prism and a sphere by numerical volume integration of the prism point tensor over the sphere and of the sphere tensor over the prism, both of which agree with the point tensor of the prism at the sphere centre to $10^{-7}$. The two relations are elementary consequences of the mean value theorem and of reciprocity.

For pairs of bodies of different shape that are neither polyhedra nor spheres, e.g. a prism and a cylinder, no closed form is known. Equation \eqref{Eq.TwoBody_double} then reduces the problem to a single numerical volume integral of a known point tensor over the receiving body, which by Eq. \eqref{Eq.TwoBody_reciprocity} may be taken as the body with the simpler shape, or equivalently to the Fourier integral of Eq. \eqref{Eq.NV_fourier} over the product of two known shape amplitudes \cite{Beleggia_2005b}. For distant bodies the dipole approximation $\mathbb{N}_V\approx V_1\mathbb{G}^\n{dip}(\mathbf{q})$, with the second-moment correction of Haahr et al. \cite{Haahr_2026}, applies to any pair.

\section{Special geometries}
\subsection{Halbach cylinder}
\label{Sec.Halbach}
The Halbach cylinder is a cylindrical magnet system that generates a homogeneous magnetic field in the cylinder bore. This system has been used for nuclear magnetic resonance equipment \cite{Moresi_2003,Appelt_2006}, magnetic refrigeration devices \cite{Tura_2007,Bjoerk_2010b} and medical applications \cite{Sarwar_2012}. In a continuous Halbach cylinder the remanence is given in the cylindrical components $(B_\rho,B_\varphi,B_z)$ as \cite{Halbach_1980}
\begin{eqnarray}
\mathbf{B}_\n{rem} = B_\n{rem}\left[\begin{array}{c}\cos p\varphi\\ \sin p\varphi\\ 0\end{array}\right]
\label{Eq.Halbach}
\end{eqnarray}
where $p$ is the number of pole pairs. For an infinitely long Halbach cylinder with inner radius $R_1$ and outer radius $R_2$ and a vanishing susceptibility of the magnet, $\chi=0$, the field is known in closed form everywhere \cite{Bjoerk_2010a}. For $p\geq2$ it is confined to the bore and to the magnet itself and vanishes outside the cylinder. In the cylindrical components $(H_\rho,H_\varphi,H_z)$ and with $M=B_\n{rem}/\mu_0$ it is
\begin{eqnarray}
\mathbf{H}_\n{bore} &=& M\frac{p}{p-1}\left[1-\left(\frac{R_1}{R_2}\right)^{p-1}\right]\left(\frac{\rho}{R_1}\right)^{p-1}\nonumber\\
&&\left[\begin{array}{c}\cos p\varphi\\ -\sin p\varphi\\ 0\end{array}\right]\nonumber\\
\mathbf{H}_\n{magnet} &=& \frac{M}{p-1}\left[\begin{array}{c}\left[1-p\left(\rho/R_2\right)^{p-1}\right]\cos p\varphi\\[4pt] -p\left[1-\left(\rho/R_2\right)^{p-1}\right]\sin p\varphi\\[4pt] 0\end{array}\right]\nonumber\\
\mathbf{H}_\n{out} &=& 0
\label{Eq.Halbach_bore}
\end{eqnarray}
so that the bore field is a pure $2p$-pole \cite{Halbach_1980,Atallah_1997,Peng_2003,Xia_2004,Abele_1993}. For $p=1$ the field also vanishes outside the cylinder, and
\begin{eqnarray}
\mathbf{H}_\n{bore} &=& M\ln\frac{R_2}{R_1}\left[\begin{array}{c}\cos\varphi\\ -\sin\varphi\\ 0\end{array}\right]\nonumber\\
\mathbf{H}_\n{magnet} &=& M\left[\begin{array}{c}\left[\ln(R_2/\rho)-1\right]\cos\varphi\\[4pt] -\ln(R_2/\rho)\sin\varphi\\[4pt] 0\end{array}\right]
\label{Eq.Halbach_p1}
\end{eqnarray}
i.e. the bore field is uniform, along $x$ and of magnitude $M\ln(R_2/R_1)$. For negative $p$ the field vanishes in the bore instead, and a field with $2|p|$ poles is produced outside the cylinder \cite{Peng_2003,Bjoerk_2010a},
\begin{eqnarray}
\mathbf{H}_\n{bore} &=& 0\nonumber\\
\mathbf{H}_\n{magnet} &=& \frac{M}{p-1}\left[\begin{array}{c}\left[1-p\left(\rho/R_1\right)^{p-1}\right]\cos p\varphi\\[4pt] -p\left[1-\left(\rho/R_1\right)^{p-1}\right]\sin p\varphi\\[4pt] 0\end{array}\right]\nonumber\\
\mathbf{H}_\n{out} &=& M\frac{p}{p-1}\left[1-\left(\frac{R_1}{R_2}\right)^{1-p}\right]\left(\frac{R_2}{\rho}\right)^{1-p}\nonumber\\
&&\left[\begin{array}{c}\cos p\varphi\\ -\sin p\varphi\\ 0\end{array}\right]\qquad p\leq-1
\label{Eq.Halbach_outward}
\end{eqnarray}
and the uniformly magnetized ring of Sec. \ref{Sec.2D_circle} is the case $p=-1$. We have verified Eqs. \eqref{Eq.Halbach_bore} to \eqref{Eq.Halbach_outward} against a direct numerical integration of the surface and volume charges of the magnet. The corresponding expressions for a finite susceptibility $\chi$, also for a Halbach cylinder that encloses or is enclosed by an iron yoke, are given by Bj{\o}rk et al. and by Xia et al. \cite{Bjoerk_2010a,Xia_2004}. In the paper of Xia et al. \cite{Xia_2004} the bore field of the Halbach cylinder in air, Eqs. 78 to 81, is printed with the sign opposite to that of Eqs. 73 to 77 of the same reference, of which it is the limit without an iron core in the bore, and Eqs. 76 and 77 agree with Eq. \eqref{Eq.Halbach_bore} in that limit. The field of a Halbach cylinder of finite length is not available in closed form, but the field on the axis of a finite cylinder with the related solenoidal magnetization $B_\n{rem}\propto1/r^2$, and the leading octupole correction to the bore field, are given by Abele \cite{Abele_1993}.

A ring with inner radius $R_1$, outer radius $R_2$ and the radial magnetization $\mathbf{M}=M\hat{\boldsymbol{\rho}}$ of constant magnitude is the case $p=0$ of the Halbach magnetization of Eq. \eqref{Eq.Halbach}.

\subsection{Periodic array of rectangular prisms}
\label{Sec.PeriodicPrisms}
In micromagnetic and magnetostatic simulations with periodic boundary conditions the field is that of an infinite array of identical copies of the computational domain. For a one-dimensional array of rectangular prisms with half side lengths $a$, $b$ and $c$, repeated with the period $A\geq2a$ along $x$, the point tensor of a prism together with all its copies is
\begin{eqnarray}
\mathbb{N}^\n{PBC}(\mathbf{r}) = \sum_{l=-\infty}^{\infty}\mathbb{N}(\mathbf{r}-lA\hat{\mathbf{x}})
\label{Eq.Periodic_sum}
\end{eqnarray}
with $\mathbb{N}$ the prism tensor of Eqs. \eqref{Eq.RectangularPrismDiagonal} and \eqref{Eq.RectangularPrismOffDiagonal}. Durhuus et al. \cite{Durhuus_2026} evaluate the $2n+1$ nearest terms exactly and sum the remaining copies analytically. For a copy whose distance from the field point is large compared with its cross section, the prism acts as a line of dipoles of length $2a$, and an expansion of its tensor to leading order in $b$ and $c$ gives
\begin{eqnarray}
\mathbb{N}(\mathbf{r}) &\approx& \frac{bc}{2\pi}\,\n{sgn}(x)\left[\frac{1}{(a+x)^2}-\frac{1}{(a-x)^2}\right]\nonumber\\
&&\left[\begin{array}{ccc} 2 & 0 & 0\\ 0 & -1 & 0\\ 0 & 0 & -1\end{array}\right]~.
\end{eqnarray}
The sums of these terms over $l>n$ and $l<-n$ are trigamma functions, $\psi_1(u)=\sum_{k=0}^{\infty}(u+k)^{-2}$, so that for a field point $\mathbf{r}=(x,y,z)$ in the central cell, $|x|\leq A/2$,
{\setlength{\arraycolsep}{3pt}\begin{eqnarray}
&&\mathbb{N}^\n{PBC}(\mathbf{r})\nonumber\\
&\approx& \sum_{l=-n}^{n}\mathbb{N}(\mathbf{r}-lA\hat{\mathbf{x}})\nonumber\\
&&+\frac{bc}{2\pi A^2}\sum_{p_a=\pm1}\sum_{p_x=\pm1}p_a\,\psi_1\!\left(\frac{p_aa+p_xx}{A}+n+1\right)\nonumber\\
&&\left[\begin{array}{ccc} 2 & 0 & 0\\ 0 & -1 & 0\\ 0 & 0 & -1\end{array}\right]~.
\label{Eq.Periodic_remainder}
\end{eqnarray}}
The neglected terms are of relative order $(b^2+c^2+y^2+z^2)/(nA)^2$, except for the off-diagonal elements $N_{xy}$ and $N_{xz}$ of the distant copies, which Eq. \eqref{Eq.Periodic_remainder} sets to zero and which are of relative order $xy/(nA)^2$ and $xz/(nA)^2$, and supplementing the exact sum with the analytical remainder reduces the number of copies needed for a given accuracy by nearly an order of magnitude \cite{Durhuus_2026}. Durhuus et al. \cite{Durhuus_2026} write the far-field tensor and the remainder with the prefactor $bc/\pi$ and the matrix $\frac{1}{2}\mathrm{diag}(2,-1,-1)$, which is the same as given here. We remark that in that reference the bracket in the first line of Eq. 33 has the opposite sign of the second line, which is the correct one, that Eq. 11 defines the polygamma function through $\ln x!$ where $\ln\Gamma(x)$ is meant, and that the far-field element $N_{xy}$ given before Eq. 30 is printed with $z$ in place of $y$ and with the opposite sign. We have verified Eq. \eqref{Eq.Periodic_remainder} against a direct summation of Eq. \eqref{Eq.Periodic_sum} with the exact prism tensor, with which it agrees, for a prism with $a=0.3A$, $b=0.1A$ and $c=0.08A$, to $10^{-8}$ for $n=10$ on the axis of the array and to $10^{-7}$ at points up to a distance of about $A/4$ from the axis. When the prisms touch, $A=2a$, the array is an infinitely long rectangle, and the lattice sum reproduces the tensor of the rectangle of Eq. \eqref{Eq.2D_rectangle_tensor}, as it must.

\section{Discussion}
Table \ref{Tab.Summary} lists, for each geometry treated in this review, where the point tensor, the magnetometric tensor and the averaged tensor between two bodies are given.

As the demagnetization tensor is calculated as the field generated by the individual surfaces of the uniformly magnetized object, once the field of a uniquely shaped surface has been determined, this can be used with appropriate rotations in another object containing the same type of surface. The field generated by a circular surface, a full or partial cylindrical surface, a rectangular surface and a triangular surface are all known, as is the field generated by spherical, spheroid and ellipsoidal surfaces. The latter surfaces constitute closed geometrical shapes, but the former surfaces can be assembled together to create e.g. a tetrahedron from four triangular surfaces or a square pyramid from four triangles and one rectangle. In this way the demagnetization tensor of more complex geometrical objects can easily be constructed.

The bodies for which the point demagnetization tensor is known in closed form are the sphere, the ellipsoid, the rectangular prism, the triangle and hence any polyhedron, the finite cylinder, the cylindrical tile and the circular piece, and with them the hollow sphere and the ring, which follow by subtraction, and the two-dimensional circle, ellipse and rectangle. For the cone the tensor and the demagnetization vector are known in closed form up to a single scalar function, which is a one-dimensional integral, and the magnetometric tensor is known in closed form, Sec. \ref{Sec.Cone}. For the hemisphere and the spherical cap the demagnetization vector is known as a series of Legendre functions, for the cap with the magnetization in its plane, and the magnetometric factors are known in closed form for the hemisphere and as series for the cap and the spherical sector, Sec. \ref{Sec.Hemisphere}. For the torus the demagnetization vector, and hence the point tensor, and the magnetometric factors are known as series of toroidal functions, Sec. \ref{Sec.Torus}. Polyhedra with many faces, e.g. pentagonal or hexagonal prisms, are assembled from triangles through a triangulation of their faces, Sec. \ref{Sec.Triangle}.

\begin{table*}[!t]
\caption{Analytical results reviewed, by geometry. $\mathbb{N}$ is the point tensor, $\mathbb{D}$ the magnetometric tensor and $\mathbb{N}_V$ the tensor averaged over a second body. Entries give the equations of this review, a reference for results available only in the literature, and a dash where no analytical result exists.}
\label{Tab.Summary}
\centering\footnotesize
\setlength{\tabcolsep}{3pt}
\begin{tabular}{>{\raggedright\arraybackslash}p{4.2cm}>{\raggedright\arraybackslash}p{3.8cm}>{\raggedright\arraybackslash}p{4.4cm}>{\raggedright\arraybackslash}p{4.0cm}}
\hline
Geometry & $\mathbb{N}(\mathbf{r})$ & $\mathbb{D}$ & $\mathbb{N}_V(\mathbf{r})$ \\
\hline
Circle, 2D & Eq. \eqref{Eq.2D_cylinder_tensor} & Eq. \eqref{Eq.2D_cylinder_D} & -- \\
Hollow cylinder, 2D & Eq. \eqref{Eq.2D_hollow_tensor} & Eq. \eqref{Eq.2D_cylinder_D} & -- \\
Bar, 2D & Eq. \eqref{Eq.2D_rectangle_tensor} & Eq. \eqref{Eq.2D_rectangle_factors} & -- \\
Ellipse, 2D & Eqs. \eqref{Eq.2D_ellipse}, \eqref{Eq.2D_ellipse_real} & Eq. \eqref{Eq.2D_ellipse_D} & -- \\
Sphere & Eqs. \eqref{Eq.Sphere_outside}, \eqref{Eq.Sphere_inside} & Eq. \eqref{Eq.Sphere_D} & Eq. \eqref{Eq.TwoBody_spheres} \\
Hollow sphere & Eq. \eqref{Eq.HollowSphere_tensor} & Eq. \eqref{Eq.Sphere_D} & -- \\
Spheroids & Eqs. \eqref{Eq.Spheroid_oblate}, \eqref{Eq.Spheroid_prolate} & Eqs. \eqref{Eq.Spheroid_oblate_factor}, \eqref{Eq.Spheroid_prolate_factor}, \eqref{Eq.Spheroid_D} & -- \\
Ellipsoid & Eq. \eqref{Eq.Ellipsoid_tensor} & Eqs. \eqref{Eq.Ellipsoid_D}, \eqref{Eq.Ellipsoid_factors} & -- \\
Tetrahedron, polyhedra & Eqs. \eqref{Eq.Triangle_tensor}, \eqref{Eq.Triangle_geometric}, \eqref{Eq.Triangle_global} & $\mathbb{I}/3$ for regular solids, otherwise numerical & Eq. \eqref{Eq.TwoBody_tetrahedra} \\
Equilateral triangular prism & via Eq. \eqref{Eq.Triangle_tensor} & numerical & -- \\
Rectangular prism & Eqs. \eqref{Eq.RectangularPrismDiagonal}, \eqref{Eq.RectangularPrismOffDiagonal} & Eqs. \eqref{Eq.Aharoni_Dz}, \eqref{Eq.Rhodes_Dz}, \eqref{Eq.Aharoni_square} & Eqs. \eqref{Eq.Prism_average_Nxx}, \eqref{Eq.Prism_average_Nxy} \\
Finite cylinder & Eqs. \eqref{Eq.Cyl_tensor}, \eqref{Eq.Cyl_vector} & Eq. \eqref{Eq.Cyl_magnetometric} & coaxial, Eq. \eqref{Eq.TwoBody_cylinders} \\
Elliptic cylinder, finite & single integral \cite{Nguyen_2019} & Eq. \eqref{Eq.EllipticCylinder_series} & -- \\
Cylindrical tile & Eqs. \eqref{Eq.Tile_tensor}, \eqref{Eq.Tile_vector} & -- & -- \\
Circular piece & Eq. \eqref{Eq.Piece_tensor} & -- & -- \\
Ring, hollow cylinder & Eq. \eqref{Eq.Ring_tensor} & Eq. \eqref{Eq.Ring_Dz_closed} & cylinder in shell, closed form \cite{Beleggia_2009} \\
Torus & Eq. \eqref{Eq.Torus_vector} & Eqs. \eqref{Eq.Torus_Dz}, \eqref{Eq.Torus_thin} & -- \\
Cone & Eqs. \eqref{Eq.Cone_tensor}, \eqref{Eq.Cone_vector} & Eq. \eqref{Eq.Cone_D} & -- \\
Hemisphere, spherical cap & Eqs. \eqref{Eq.Hemisphere_potential_axial}, \eqref{Eq.Cap_potential} & Eqs. \eqref{Eq.Hemisphere_factors}, \eqref{Eq.Cap_factor} & -- \\
Spherical sector & -- & Eq. \eqref{Eq.Sector_factor} & -- \\
Halbach cylinder & Eqs. \eqref{Eq.Halbach_bore} to \eqref{Eq.Halbach_outward} & -- & -- \\
\hline
\end{tabular}
\end{table*}

\begin{table*}[!t]
\caption{Conditions under which the 3D bodies of this review are magnetostatically isotropic, $\mathbb{D}=\mathbb{I}/3$, in the parameters of the corresponding sections. For the regular prisms $\tau=c/a$ is the ratio of the height $2c$ to the edge $2a$ of the cross section, for the cylinder $\tau=L/R$ and for the ring $\tau=L/R_2$, the ratio of the length $2L$ to the outer diameter. The cone has the half-opening angle $\theta$, the bi-cone the base radius $R_\n{b}$ and its apexes at $z=\pm L$, and the spherical sector the opening angle $\theta_0$.}
\label{Tab.Isotropic}
\centering\footnotesize
\setlength{\tabcolsep}{3pt}
\begin{tabular}{>{\raggedright\arraybackslash}p{4.9cm}>{\raggedright\arraybackslash}p{7.2cm}>{\raggedright\arraybackslash}p{4.6cm}}
\hline
Body & Isotropic for & Reference \\
\hline
Sphere, hollow sphere & all radii & Eq. \eqref{Eq.Sphere_D} \\
Ellipsoid, spheroid & only the sphere & \\
Regular polyhedra & all sizes, by symmetry & \cite{Moskowitz_1966} \\
Equilateral triangular prism & $\tau=0.6252$ & this work, \cite{Sakurai_2007} \\
Square and rectangular prism & only the cube, $\tau=1$ & \cite{Sakurai_2007} \\
Regular pentagonal prism & $\tau=1.3287$ & \cite{Sakurai_2007} \\
Regular hexagonal prism & $\tau=1.6405$ & \cite{Sakurai_2007} \\
Finite cylinder & $\tau=0.9065$ & \cite{Tandon_2004,Sakurai_2007} \\
Elliptic cylinder, $\epsilon>0$ & never, as $D_x<D_y$ & \cite{Beleggia_2005} \\
Ring, $\gamma=R_1/R_2$ & $\tau=0.8069$, $0.5719$, $0.2820$ and $0.1108$ for $\gamma=0.25$, $0.5$, $0.75$ and $0.9$, and $\tau/(1-\gamma)=1.1010$ for $\gamma\rightarrow1$ & this work \\
Torus & never, $0.486<D_z<0.510$ & this work \\
Cone & $\theta=22.59^\circ$ & \cite{Bjoerk_2026_cone} \\
Bi-cone & $L/R_\n{b}=1.2986$ & \cite{Phatak_2011} \\
Hemisphere, spherical cap & never, $D_z>1/3$ & this work \\
Spherical sector & $\theta_0=23.7^\circ$ and $\theta_0=156.29^\circ$ & \cite{Durhuus_2025}, this work \\
\hline
\end{tabular}
\end{table*}

Table \ref{Tab.Isotropic} lists when the bodies of this review are magnetostatically isotropic, $\mathbb{D}=\mathbb{I}/3$, and thus have no shape anisotropy. Bodies with more than one rotation axis of order three or higher are isotropic for any size by the second theorem of Sec. \ref{Sec.Symmetry}, while a body with a single such axis has one free factor, which equals $1/3$ only for particular aspect ratios or never. Bodies whose symmetry axes are only twofold, such as the ellipsoid and the rectangular prism, have three different factors and are isotropic only in the symmetric limit. The isotropic length of the ring decreases as the bore widens. For a thin wall the ring is locally an infinitely long bar of rectangular cross section, and it is isotropic when its length is $2.2019$ times the wall thickness $R_2-R_1$, the ratio for which Eq. \eqref{Eq.2D_rectangle_factors} gives a factor of $1/3$ along the axis. The torus is never isotropic, as its axial factor lies between $0.486$ for $\alpha\rightarrow1$ and a maximum of $0.510$ near $\alpha=0.5$, and tends to $1/2$ for a thin torus. Neither is the spherical cap, whose axial factor stays above $1/3$ for every opening angle below $\pi$. The isotropic lengths of the ring and the bounds for the torus and the cap are derived in the present work.

The accuracy of the analytical demagnetization tensors must also be considered. For the tensor between two rectangular prisms of Sec. \ref{Sec.Prism_average}, which is the one used in finite difference micromagnetic codes, Chernyshenko and Fangohr \cite{Chernyshenko_2015} showed that the numerical evaluation of the analytical expression loses accuracy with the distance between the prisms because of cancellation between its terms. For two cubes in double precision the relative error is about $10^{-4}$ at a separation of 100 edge lengths and exceeds one beyond about 300 edge lengths, so that no digit is then correct. They compared it with the asymptotic expansion used at large distances and with a direct numerical integration, which is the most accurate of the three at intermediate distances. Bj{\o}rk and d'Aquino \cite{Bjoerk_2023_accuracy} compared the point demagnetization tensors of the prism, the tetrahedron and the cylindrical tile with the dipole field, which they must approach far from the body. The median relative deviation is smallest at distances of 100 to 200 tile radii, below $10^{-7}$ for the prism and the tetrahedron and about $10^{-5}$ for the tile. Farther away it grows again, because the contributions of opposite faces cancel, but it stays below $10^{-2}$ at $10^4$ tile radii for all three bodies, also in single precision.

The results of this review concern a single homogeneous body. A powder or a composite of magnetic particles is usually described by an effective demagnetization factor that combines the factor $D_\n{p}$ of the individual particle with the factor $D_\n{s}$ of the shape of the whole sample. For a packing fraction $f$ of the particles the mean-field result is $N=D_\n{p}+f(D_\n{s}-D_\n{p})$, with $D_\n{p}=1/3$ for spherical particles \cite{Breit_1922,Bleaney_1941,Skomski_2007}, and this relation has been tested numerically for randomly packed spheres and spheroids \cite{Bjoerk_2013_powder,bjork_demagnetization_2019}. For a packing of long cylinders the corresponding result was obtained by Sandgaard et al. \cite{Sandgaard_2023} in the context of magnetic resonance imaging of nerve fibres. For infinitely long, weakly and uniformly magnetized cylinders with volume fraction $f$ and random positions, the component along the magnetization of the mean field in the medium between the cylinders, taken within a spherical Lorentz cavity, is $-\mathbb{N}\mathbf{M}$ with the traceless tensor $\mathbb{N}=\frac{f}{2}\left(\mathbb{T}-\mathbb{I}/3\right)$, where $\mathbb{T}=\langle\hat{\mathbf{n}}\hat{\mathbf{n}}^T\rangle$ is the average over the directions $\hat{\mathbf{n}}$ of the cylinder axes. This is $f$ times the difference between the Lorentz factor $\mathbb{I}/3$ and the orientation average of the tensor of the infinitely long cylinder of Sec. \ref{Sec.2D_circle}. It is exactly linear in $f$, it vanishes for an isotropic distribution of the axes, and for parallel cylinders it agrees with the earlier results of Kiselev and of Ruh and Kiselev \cite{Kiselev_2019,Ruh_2019}.

\section{Conclusion}
In this review we have presented the known analytical magnetic field expressions for various geometries using the demagnetization tensor notation. We present the demagnetization tensor for the 2D geometries of the circle, ellipse and rectangle, and the 3D geometries of the sphere, spheroid, ellipse, tetrahedron, polyhedron, rectangular prism, cylinder, elliptic cylinder, cylindrical tile, circular piece, ring, torus, cone, hemisphere and spherical cap. For all these we also reviewed the demagnetization factors, as well as expressions for the magnetic field for linear material properties. Finally, we also considered the averaged demagnetization tensor between two bodies of various shapes. We validated all presented analytical expressions numerically.

\section*{Data and code availability}
All analytical expressions and files for plotting the various field plots in this work are available from Ref. \cite{Data_2026}. Additionally, most analytical demagnetization tensor expressions are implemented in the open source micromagnetic and magnetostatic framework MagTense \cite{bjork2021magtense, MagTense} or in Magpylib \cite{Magpylib_2020}. 

\section*{Declaration of generative AI and AI-assisted technologies\\ in the manuscript preparation process}
During the preparation of this work the author used Anthropic Claude, model Fable 5.2, for the following tasks: reformulating equations from the original references to a consistent format used throughout this review, implementing the analytical expressions in Matlab and validating these against a direct numerical integration of the demagnetization tensor/vector, drawing illustrations, and assisting in writing tasks. We note that the author found all references to the literature. After using this model, the author reviewed and edited the content as needed and takes full responsibility for the content of the published article.

\section*{Acknowledgements}
This work was supported by the Carlsberg Foundation Semper Ardens Advance project CF24-0920 entitled ``Novel magnets through interdisciplinarity and nanocomposites'' and the Independent Research Fund Denmark grant ``The next generation permanent magnet for the green transition'', 4307-00105B.

\bibliographystyle{elsarticle-harv}

\end{document}